\documentclass[11pt,a4paper]{article}
\usepackage{fullpage}
\usepackage[T1]{fontenc}
\usepackage{lmodern}
\usepackage{microtype}
\usepackage{authblk}

\usepackage[export]{adjustbox}
\usepackage[font=small, labelfont=bf, skip=4pt]{caption}

\usepackage[american]{babel}

\usepackage{natbib}
\usepackage{mathtools}
\usepackage{booktabs}
\usepackage{tikz}

\usepackage{amssymb}
\usepackage{graphicx}
\usepackage{xcolor}

\usepackage[colorlinks, linkcolor=blue!50!black, citecolor=blue!50!black, urlcolor=blue!50!black]{hyperref}

\usepackage{amsfonts,amsthm}
\usepackage{comment}
\usepackage{multirow}

\newcommand{\lvar}[3]{l_{#1#2}^{#3}}
\newcommand{\zvar}[3]{z_{#1#2}^{#3}}
\newcommand{\xdir}[2]{x_{#1#2}^{\rightarrow}}
\newcommand{\xbidir}[2]{x_{#1#2}^{\leftrightarrow}}

\newcommand{\wvar}[2]{\eta_{#1}^{#2}}
\newcommand{\vvar}[2]{\nu_{#1}^{#2}}
\newcommand{\mvar}[2]{\lambda_{#1}^{#2}}
\newcommand{\vmid}{g}
\newcommand{\condlim}{\kappa}
\newcommand{\sumidx}{r}
\newcommand{\lentag}{R}
\newcommand{\Gstar}{G^\star}

\newtheorem{thm}{Theorem}[section]
\newtheorem{lem}[thm]{Lemma}
\newtheorem{proposition}[thm]{Proposition}
\newtheorem{corollary}[thm]{Corollary}

\theoremstyle{definition}
\newtheorem{definition}[thm]{Definition}
\newtheorem{example}[thm]{Example}

\theoremstyle{remark}

\newcommand{\stS}{\mathsf s}
\newcommand{\hd}{\mathsf h}
\newcommand{\tl}{\mathsf t}
\providecommand{\muFCI}{$\mu$-FCI}
\providecommand{\SEP}{\mathrm{SEP}}
\providecommand{\SHD}{\mathrm{SHD}}
\providecommand{\muGLIP}{$\mu$-GLIP}

\title{Exact Learning of Time Series Graphs via Integer Programming}

\author[1]{S\o{}ren Wengel Mogensen}
\author[1]{Lucas Kook}
\affil[1]{Center for Statistics, Department of Finance, Copenhagen Business School, Copenhagen, Denmark}
\date{}

\begin{document}
\maketitle

\begin{abstract}

Graphs whose nodes are the components of a multivariate time series and whose
edges encode conditional Granger causality summarize the dependence structure of
a dynamical system on as many nodes as there are processes, regardless of the
number of lags. Such graphs are directed mixed graphs (DMGs), whose
bidirected edges represent latent processes, and their conditional Granger
noncausalities are characterized by $\mu$-separation. Existing constraint-based learning algorithms decide edges by
individual tests, so a single test error can propagate. We learn the graph whose
$\mu$-separation model agrees best with all tests of conditional Granger
noncausality jointly, by an integer-programming encoding of $\mu$-separation
that extends the min-length encoding of GLIP and certifies global optimality. A
second encoding based on reachability and cutting planes solves the same
problem. Additional
constraints make the optimal graph the greatest element of its Markov
equivalence class, so the search runs over equivalence classes. The method can
be combined with any test of conditional independence, and when all tests up to a given conditioning-set
size are used, the size of the integer program grows at most quadratically in their number. In experiments with corrupted oracles, simulated
persistent time series and air-quality data, it is markedly more robust to
missed dependences than $\mu$-FCI and recovers the separation model better in
most simulated settings. On air-quality data, its graphs are less stable across time windows than those of $\mu$-FCI.

\end{abstract}

\section{Introduction}\label{sec:intro}

Which components of a multivariate time series drive which others is a central
question in many sciences, for instance in the Earth system sciences
\citep{runge2019inferring}. The classical notion is Granger causality
\citep{granger1969investigating}. A process $i$ is
\emph{Granger noncausal} for a process $j$ given a set $C$ of processes with
$i\notin C$ and $j\in C$ if the past of $i$ does not improve the prediction of
$j$ once the past of the processes in $C$ is known. In its strong form, this is the conditional
independence of the present of $j$ and the past of $i$ given the past of the
processes in $C$. Tests of conditional Granger noncausality are therefore
conditional independence tests, which links them to graphical models. Such statements of conditional Granger noncausality
define graphical time series models whose nodes are the $d$ processes and whose
directed edges indicate dependence on the past of another process
\citep{eichler2007granger,eichler2012graphical}; in continuous time the
corresponding notion is local independence
\citep{schweder1970composable,Didelez:2008}. These \emph{summary graphs} have
one node per process, regardless of the
number of lags, and they can contain feedback loops. When some processes are not
observed, a directed graph on the observed processes no longer describes their
independence structure. Directed mixed graphs (DMGs), with bidirected edges for
the effect of latent processes, together with $\mu$-separation, an asymmetric
separation criterion, represent the marginal model \citep{Mogensen:2020};
related graphs describe processes driven by correlated noise
\citep{mogensen2022correlated}. DMGs with the same $\mu$-separations are
called Markov equivalent. Every Markov equivalence class has a greatest element,
a member that contains every edge of every other member \citep{Mogensen:2020}.
This element is a natural target when the graph is learned from tests of
conditional Granger noncausality.

\paragraph{Learning time series graphs} The most direct approach fits a VAR and
draws an edge wherever the autoregressive coefficients of one process in the
equation of another are nonzero, that is, it tests Granger noncausality of each
pair of processes given all other processes \citep{eichler2007granger}.
This relies on a linear parametric model, and with latent processes the full set
of processes is not an adequate conditioning set, so tests with smaller
conditioning sets are needed. Most
other methods learn a \emph{window graph} with one node per process and time
lag, using sequences of conditional independence tests, for example tsFCI,
SVAR-FCI, PCMCI, PCMCI+ and LPCMCI
\citep{entner2010tsfci,malinsky2018svarfci,runge2019pcmci,
runge2020pcmciplus,gerhardus2020lpcmci}, which adapt the PC and FCI algorithms
\citep{Spirtes1991,spirtes2000causation} to lagged variables; score-based
searches over window graphs also exist \citep{mansilla2026learning}. Other
methods assume a functional model, such as non-Gaussian structural VARs
\citep{hyvarinen2010varlingam}, restricted structural equation models
\citep{peters2013timino} or linear models fitted by continuous optimization
\citep{pamfil2020dynotears}; \citet{assaad2022survey} and
\citet{gong2024temporal} give surveys. A window graph requires a maximal lag
$\tau_{\max}$ and has $d(\tau_{\max}+1)$ nodes. For summary DMGs, \muFCI{}
\citep{mogensen2018causal} adapts the FCI algorithm to $\mu$-separation; under
faithfulness it learns the greatest element of the equivalence class from tests
of conditional Granger noncausality and summarizes the
class by a directed mixed equivalence graph, and \citet{manten2025asymmetric}
learn the greatest element of a related asymmetric independence model for
stochastic differential equations. The constraint-based methods decide edges by
individual tests, so a single wrong decision propagates. For
instance, a missed dependence removes an edge, and the later tests are chosen
given that removal. Such errors are unavoidable, since a conditional
independence test that has valid level over the whole null hypothesis has no
power against any alternative when the conditioning variables are continuous
\citep{shah2020hardness}, so assumptions that restrict the null are needed, and in time series serial
dependence reduces the information in the data and distorts tests that treat the
observations as independent \citep{bartlett1935timecorrelation}. In addition,
the test decisions are in general not the separation model of any graph, and how
conflicts are resolved depends on the order of the tests
\citep{colombo2014orderindependent}. Restricting the conditioning sets to small
sizes reduces the number of tests and identifies a coarser, weak equivalence
class \citep{spirtes2001anytime,kocaoglu2024characterization,mogensen2025weak};
we consider this case in an additional experiment (Appendix~\ref{app:e2-weak}).

\paragraph{Exact graph learning} Greedy score-based searches, such as GES
\citep{Meek1997,chickering2002optimal} for DAGs and searches over ancestral
graphs for latent-variable models \citep{hu2024fast,lagrange2025efficient},
need not find a global optimum. An alternative is to learn the graph whose separation model agrees best
with all test decisions jointly, and to solve this problem exactly. For
independent data, exact solutions of this problem have been obtained with SAT
and answer set programming
\citep{hyttinen2013discovering,hyttinen2014constraint,hyttinen2017core}, branch
and bound \citep{rantanen2018learning,rantanen2020discovering} and integer
programming \citep{eberhardt2025discovering}. Integer programming has also been
used under parametric assumptions, such as linear Gaussian models with latent
variables \citep{chen2021integer,dash2025integer}, and is, together with dynamic
programming, shortest-path search and constraint programming, well established
for learning Bayesian networks with decomposable scores
\citep{koivisto2004exact,silander2006simple,yuan2013shortest,
vanbeek2015constraint,jaakkola2010learning,studeny2014learning,
cussens2017bayesian,pmlr-v213-cussens23a,
kucukyavuz2023consistent,yang2025inexact,wienobst2025embracing}. For time
series, exact methods have mainly addressed subsampled data, where the
measurement rate is slower than the causal timescale \citep{plis2015rate}, using
constraint optimization and answer set programming
\citep{hyttinen2016subsampled,abavisani2025asp}. GLIP \citep{kook2026exact}
encodes exact graph learning as a
mixed-integer program whose variables track the lengths of shortest connecting
walks, so that the size of the program grows at most quadratically in the number of tests
rather than factorially as in \citet{eberhardt2025discovering}. GLIP covers
DAGs, ADMGs, DMGs and chain graphs under d-, m- and c-separation, but not
$\mu$-separation, and it returns an arbitrary member of an optimal equivalence
class.
\citet{kook2026reachability} give a second encoding of the same
problem. We give
both encodings for $\mu$-separation.

\paragraph{Contributions} We extend GLIP to time series graphs.

\begin{itemize}
  \item We encode $\mu$-separation in DMGs as integer constraints, building on
  GLIP's shortest-walk variables (Section~\ref{sec:encoding}). The resulting
  method, \muGLIP{}, finds a DMG on the $d$ processes whose $\mu$-separation
  model agrees best with a collection $\mathcal Q$ of tests of conditional
  Granger noncausality, one for each triple $(i,j,C)$ that is tested, and certifies global optimality; the numbers of its variables and constraints grow as $\Theta(d^2|\mathcal Q|)$, independently of the number of lags (Section~\ref{sec:size}).
  \item We also give a cut encoding of $\mu$-separation, following
  \citet{kook2026reachability}, and show that it solves the same graph learning problem
   (Appendix~\ref{app:cut}). On the
  corrupted oracles with five processes, it certifies all fits, including those
  the min-length encoding leaves uncertified.
  \item Additional constraints restrict the search to maximal DMGs, so the
  optimal graph is the greatest element of its Markov equivalence class and can
  be read off the solution directly. The search thus runs over equivalence
  classes rather than over graphs, and no equivalent graphs are considered
  twice.
  \item \muGLIP{} is agnostic to the test. It uses only the p-values or the
  decisions of the tests, which may come from parametric
  or nonparametric tests of Granger noncausality, such as a standard F-test or
  tests based on the generalized covariance measure for time series
  \citep{wiecksosa2025dynamic,shi2026conditional}, respectively.
  \item Background knowledge enters as hard constraints, such as known parental or
  ancestral relations, forbidden or required bidirected edges, and general
  linear constraints on the edge variables of the integer program. Since the
  knowledge concerns the true graph rather than the representative of its
  equivalence class, it is imposed on some member of the class; the solution is
  still the greatest element of an optimal admissible class
  (Section~\ref{sec:encoding}, Appendix~\ref{app:bk}).
  \item We compare \muGLIP{} with \muFCI{} and LPCMCI on oracles with controlled errors, simulated persistent time series and air-quality data (Section~\ref{sec:experiments}). \muGLIP{} is markedly more robust to missed dependences and less robust to spurious ones than \muFCI{}, recovers the separation model better in most simulated settings, and gives less stable graphs across time windows on the air-quality data.
\end{itemize}

\section{Time Series Graphs and Granger Causality}\label{sec:background}

Let $X_t=(X^1_t,\dots,X^d_t)$, $t\in\mathbb Z$, be a $d$-variate time series
and write $V=[d]$ for its processes. For $C\subseteq V$ let
$X^C_{<t}=\{X^k_s:k\in C,\ s<t\}$ denote the past of the processes in $C$.
For $i,j\in V$ and $C\subseteq V$ with $i\notin C$ and $j\in C$, process $i$
is \emph{Granger noncausal} for $j$ given $C$ if
\[
X^j_t \perp\!\!\!\perp X^i_{<t}\mid X^C_{<t}\qquad\text{for all } t,
\]
that is, the past of $i$ carries no information about the present of $j$
beyond the past of $C$, which contains the past of $j$ itself. In a linear
Gaussian VAR($p$) without latent processes, for instance, $i$ is Granger
noncausal for $j$ given $V\setminus\{i\}$ if and only if all lag coefficients
of $i$ in the equation of $j$ are zero \citep{eichler2007granger}. We index Granger noncausality
statements by the triples
\[
\mathbb T_d=\{(i,j,C):i,j\in V,\ C\subseteq V,\ i\notin C,\ j\in C\}
\]
and call a triple a \emph{query}; in the experiments a query is written as
$(i,j,Z)$ with $C=Z\cup\{j\}$ and $i,j\notin Z$. The statements are asymmetric; $i$ can be
Granger noncausal for $j$ given $Z\cup\{j\}$ while $j$ is not Granger noncausal for $i$
given $Z\cup\{i\}$.

\paragraph{Directed mixed graphs} We use \emph{time series graph} for any
graph that represents conditional Granger causality, \emph{summary graph} for
one with one node per process, and \emph{window
graph} for one with one node per random variable (combination of process and time point). Our summary graphs are \emph{directed mixed graphs} (DMGs). A
DMG $G$ on $V$ has directed edges
$i\to j$ and bidirected edges $i\leftrightarrow j$; directed cycles,
loops $i\to i$ and $i\leftrightarrow i$, and several edges between a
pair of variables are allowed, at most one of each kind ($i\to j$, $j\to i$ and $i\leftrightarrow j$). Loosely speaking,
a directed edge $i\to j$ means that the past of $i$ enters
the dynamics of $j$ directly, and a bidirected edge $i\leftrightarrow j$
represents a latent process that drives both. If, for instance, a latent
process $L$ has edges $L\to i$ and $L\to j$, then marginalizing over $L$
gives $i\leftrightarrow j$; marginalizing over a latent mediator in
$i\to L\to j$ gives $i\to j$ \citep{Mogensen:2020}. We
include the loops $i\to i$ and $i\leftrightarrow i$ for every $i\in V$
throughout; on the queries in $\mathbb T_d$, this does not change any separations
(Lemma~\ref{lem:loop-normalization}).

\paragraph{$\mu$-separation} A walk is a sequence of nodes and edges in
which nodes and edges may repeat, and an inner node is a \emph{collider}
if both adjacent edges have an arrowhead at it. A walk from $i$ to $j$ is
\emph{$\mu$-connecting} given $C$ if $i\notin C$, every noncollider is
outside $C$, every collider is an ancestor of $C$, and the last edge has an
arrowhead at $j$. If no such walk exists, $j$ is \emph{$\mu$-separated} from $i$ given $C$, written $i\perp_\mu j\mid C\ [G]$ \citep{Mogensen:2020}. $\mu$-separation generalizes the $\delta$-separation of \citet{Didelez:2008} from directed graphs to graphs with bidirected edges. The
condition on the last edge makes $\mu$-separation asymmetric, in line with
Granger noncausality. We call
\[
\mathcal I(G)=\{(i,j,C)\in\mathbb T_d:\ i\perp_\mu j\mid C\ [G]\}
\]
the \emph{separation model} of $G$. A time series is \emph{Markov} with respect to $G$ if,
for every query $(i,j,C)\in\mathbb T_d$, $i\perp_\mu j\mid C\ [G]$ implies
that $i$ is Granger noncausal for $j$ given $C$. It is \emph{faithful} with
respect to $G$ if the converse implication holds for every query in
$\mathbb T_d$. Together, the two properties say that the Granger noncausal
queries are exactly those in $\mathcal I(G)$. $\mu$-separation was introduced \citep{Mogensen:2020,mogensen2018causal} for local independence \citep{Didelez:2008}, the continuous-time analogue of Granger noncausality.
For discrete time series we take the Markov and faithfulness properties as the modeling assumption that underlies all methods compared in this paper, and Appendix~\ref{app:e2} examines how well finite-lag tests
reflect the separation model of the generating graph in our simulations. Faithfulness concerns the population; the exact methods do not take every test decision as correct but trade conflicting decisions off, so that a few wrong decisions need not change their output.

\paragraph{Markov equivalence and the greatest element} Two DMGs are
\emph{Markov equivalent} if they have the same $\mu$-separations
$i\perp_\mu j\mid C$ for all $i,j\in V$ and $C\subseteq V$. For DMGs with all
loops, these are determined by the separation model $\mathcal I(G)$
\citep[Section B of the supplementary material of][]{Mogensen:2020}, so two such DMGs are Markov equivalent if and only if
they have the same separation model. Tests of Granger noncausality can only identify
$\mathcal I(G)$, and therefore the graph $G$ is identified only up to its Markov equivalence
class. Even with oracle answers to all tests, the problem is
computationally hard, since deciding whether two DMGs are Markov equivalent is
coNP-complete \citep{mogensen2025weak}. Adding an edge never removes a connecting walk,
so separation models cannot grow as edges are added. For DMGs with $\mu$-separation,
every equivalence class has a \emph{greatest element}, a graph that contains
every other member of the class as a subgraph \citep{Mogensen:2020}. We call
a DMG \emph{maximal} if
no edge can be added without changing its separation model, and for $\mu$-separation DMGs the maximal graphs are exactly the greatest elements. The greatest
element is a canonical representative, and it
contains every edge of every graph that explains the same tests. Its
absent edges are absent in all equivalent graphs. For example, the greatest element of
the class of $i\leftrightarrow j$ (with loops) also contains $i\to j$ and
$j\to i$, since neither changes any separations.

\paragraph{Learning problem} Given tests of a collection
$\mathcal Q\subseteq\mathbb T_d$ of queries, each with a decision
$b_q\in\{0,1\}$ ($b_q=1$ if and only if the test does not reject Granger noncausality,
for instance $b_q=\mathbf 1\{p_q>\alpha\}$) and a weight $w_q>0$, we seek a
DMG whose separation model agrees best with all decisions jointly, and report
the greatest element of its class. When the decisions contain errors, they
need not be the separation model of any graph, and the optimum trades errors
off against each other rather than fixing edges by individual decisions one at a time, as constraint-based methods do. Section~\ref{sec:encoding}
encodes this problem as an integer program.

\section{Integer-Programming Encoding}\label{sec:encoding}

Our encoding builds on the min-length encoding of GLIP
\citep{kook2026exact}, which represents connection by the lengths of shortest
connecting walks for $d$-, $m$- and $c$-separation; we extend it to
$\mu$-separation and add constraints that restrict the search to greatest
elements. Appendix~\ref{app:cut} gives a second encoding of the same problem,
following the cut encoding of \citet{kook2026reachability}. Let $\mathfrak G_d$ denote the DMGs on $V=[d]$ with the loops $i\to i$ and
$i\leftrightarrow i$ at every vertex (Section~\ref{sec:background}). These
loops are fixed by the encoding, which sets their edge variables to one by
\eqref{tag:C4}--\eqref{tag:C5}. By Lemma~\ref{lem:loop-normalization},
adding them to an arbitrary DMG preserves every separation in $\mathbb T_d$,
so the convention does not change the best attainable objective value for the
tested queries, although it can change separations outside $\mathbb T_d$.

The encoding represents connection by the lengths of shortest connecting walks.
A walk is \emph{$\mu_c$-connecting} given $C$ if it is $\mu$-connecting and
every collider is in $C$. A
$\mu$-connecting walk from $i$ to $j$ given $C$ exists if and only if a $\mu_c$-connecting walk from $i$ to $j$ given $C$ does
(Lemma~\ref{lem:mu-muc} in the present paper, and \citealp[Proposition~3.3]{Mogensen:2020}). Let
$\mathbb C\subseteq2^V$ be the conditioning sets represented by the auxiliary
variables. For each $C\in\mathbb C$, length variables are defined for all ordered
pairs $i,j\in V$, not just tested pairs, including triples outside $\mathbb T_d$ with $i=j$,
$i\in C$ or $j\notin C$; the length recursion builds walks through such
triples, and the maximality constraints (J1)--(J2), introduced before Theorem~\ref{thm:IP}, use them. Set $\tilde d=d$ for $d<4$ and
$\tilde d=2d-3$ otherwise. For $G\in\mathfrak G_d$, let $\delta_G(i,j\mid C)$
be the length of a shortest $\mu_c$-connecting walk from $i$ to $j$ given $C$,
and set it to $\tilde d+1$ if no such walk exists. If a $\mu_c$-connecting walk from $i$ to $j$ given $C$
exists, then $\delta_G(i,j\mid C)\le\tilde d$ by Lemma~\ref{lem:ntilde}.

\paragraph{Graph optimization problem}
Consider tests of the queries in
$\mathcal Q\subseteq\mathbb T_d$ with decisions $b_q$ and weights $w_q>0$
(Section~\ref{sec:background}). With the separation indicator
$s_G(i,j,C)=\mathbf1\{i\perp_\mu j\mid C\ [G]\}$ and the loss $F(G)=\sum_{q\in\mathcal Q}w_q|s_G(q)-b_q|$,
the graph optimization problem is
\begin{equation}
 \min_{G\in\mathfrak G_d} F(G).
 \tag{GO}\label{eq:graph-opt}
\end{equation}

\paragraph{Integer-programming formulation}
Let $\mathbf x$ be a collection of variables consisting of one binary directed edge variable $\xdir{i}{j}$ for each
ordered pair $(i,j)$ and one binary bidirected edge variable $\xbidir{i}{j}$ for each
unordered pair $\{i,j\}$ (in both cases $i=j$ is allowed). Let $G_{\mathbf x}$ be the DMG they
encode. For all $i,j\in V$ and $C\in\mathbb C$, introduce a length variable
$l_{ij}^C\in\{1,\ldots,\tilde d+1\}$ and a connection indicator
$z_{ij}^C\in\{0,1\}$, and for $q\in\mathcal Q$ a deviation $\Delta_q\geq0$, which the constraints of \eqref{eq:IP} bound below by the
mismatch $|s_{G_{\mathbf x}}(q)-b_q|$ of query $q$; since $w_q>0$, it equals this
mismatch at every optimum. The collection $\mathbb C$ must contain the conditioning set of every
tested query. The
constraints are stated in full in Appendix~\ref{app:proofs}. The consistency
constraints \eqref{tag:C1}--\eqref{tag:C5} fix the loops and set $z_{ij}^C=1$
exactly when $l_{ij}^C\le\tilde d$, and $z_{ij}^C=0$ when $i\in C$. The length
recursion \eqref{tag:M1} sets each $l_{ij}^C$ with $i\notin C$ to the minimum of
the expressions (L1)--(L6); each is the length of a $\mu_c$-connecting walk
obtained by appending an edge to a shorter connecting walk, or by joining two
of them, and exceeds $\tilde d$ when the edge it uses is absent. With binary
selectors $\mathbf h$, which choose for each minimum in \eqref{tag:M1} an expression that attains it, solve
\begin{equation}\label{eq:IP}
\begin{aligned}
\text{(IP)}\qquad
\min_{\mathbf x,\mathbf z,\mathcal L,\boldsymbol\Delta,\mathbf h}\quad
 &\sum_{q\in\mathcal Q}w_q \Delta_q\\
\text{subject to}\quad
 &\eqref{tag:C1}\text{--}\eqref{tag:C5},\quad\eqref{tag:M1},\\
 &\Delta_q\geq1-z_{ij}^C-b_q,\\
 &\Delta_q\geq b_q-1+z_{ij}^C,\quad \Delta_q\geq0,
\end{aligned}
\end{equation}
for all $q=(i,j,C)\in\mathcal Q$,
together with the stated variable domains. The recursion \eqref{tag:M1} sets each length to the minimum of the
expressions (L1)--(L6), which are stated in Appendix~\ref{app:proofs}. Written
with the binary selectors $\mathbf h$ and the big-$M$ constant $K=3\tilde d$
\eqref{eq:minimum-linearization}, each minimum becomes a set of linear
constraints, so \eqref{eq:IP} is a linear mixed-integer program. Our
implementation instead passes the minima to the solver as general $\min$
constraints, which the solver linearizes itself; both have the same feasible
graphs and optimal value.

\begin{thm}[Correctness of the length encoding]\label{thm:lvar}
Fix an edge encoding $\mathbf x$ of $G_{\mathbf x}\in\mathfrak G_d$.
Let
\[
\mathcal L=\{l_{ij}^C:i,j\in V,\ C\in\mathbb C\},
\qquad l_{ij}^C\in\{1,\ldots,\tilde d+1\},
\]
and fix $l_{ij}^C=\tilde d+1$ whenever $i\in C$.
Then $\mathcal L$ satisfies \eqref{tag:M1} if and only if
\[
 l_{ij}^C=\delta_{G_{\mathbf x}}(i,j\mid C)
 \qquad(i,j\in V,\ C\in\mathbb C).
\]
In particular, the length vector is unique, and
\[
 l_{ij}^C=\tilde d+1
 \quad\Longleftrightarrow\quad
 i\perp_\mu j\mid C\ [G_{\mathbf x}].
\]
Under \eqref{tag:C1}--\eqref{tag:C3}, the connection indicators are
uniquely determined and $z_{ij}^C=1$ if and only if $l_{ij}^C\leq\tilde d$.
\end{thm}
The proof is given in Appendix~\ref{app:proof-lvar}.

To restrict the search to greatest elements of Markov equivalence classes,
represent all conditioning sets, $\mathbb C=2^V$, and additionally impose
(J1)--(J2), linearized with $K=3$: they set each edge variable to one exactly
when adding the edge to $G_{\mathbf x}$ would create no new $\mu$-connection,
which the connection indicators determine through the expressions (I1)--(I8).
The trivial set $C=V$ can be omitted (Appendix~\ref{app:proofs}). This full
auxiliary encoding does not require testing all queries in $\mathbb T_d$.

\begin{thm}[Correctness of the integer program]\label{thm:IP}
Suppose $\mathcal Q\subseteq\mathbb T_d$, $w_q>0$, and
$\mathbb C$ contains the conditioning set of every tested query.
Then \eqref{eq:IP} and \eqref{eq:graph-opt} have the same optimal
value. Every optimal IP solution encodes an optimal graph, and every
optimal graph in $\mathfrak G_d$ is encoded by an optimal IP solution, which consists of its edge indicators, lengths,
connection indicators, deviations and selectors.

If $\mathbb C=2^V$ and (J1)--(J2) are additionally imposed, the
optimal value is unchanged. Every feasible graph is then the greatest
element of its Markov equivalence class. Conversely,
for every equivalence class containing an optimal graph in
$\mathfrak G_d$, its greatest element is encoded by an optimal solution
of this augmented program.
\end{thm}
The proof is given in Appendix~\ref{app:proof-ip}. We solve \eqref{eq:IP} with a
standard solver, warm-started from a feasible graph such as the one learned by
\muFCI{}; every incumbent is a graph, and the solver's lower bound limits how far the incumbent's loss can exceed the optimum; a gap of zero certifies optimality.

\paragraph{Background knowledge} Background knowledge can be included in the
form of known parental or ancestral relations, forbidden or required
bidirected edges, or more general linear constraints on the edge variables of
the integer program, for instance a bound on the number of parents of a
process (Appendix~\ref{app:bk}). Such constraints are standard in
constraint-based and exact structure learning
\citep{meek1995background,hyttinen2014constraint,chen2016ancestral,andrews2020tiered}.
Edge constraints are bounds on the edge variables $\xdir{i}{j}$ and
$\xbidir{i}{j}$, and ancestral constraints add a few auxiliary variables per
constrained pair; they leave the encoding of $\mu$-separation unchanged.
Knowledge about the true graph need not hold in the greatest element of its
equivalence class. For example, a confounded pair $i\leftrightarrow j$ has the
directed edges $i\to j$ and $j\to i$ in its greatest element. \muGLIP{}
therefore imposes the knowledge on some member of the class. The maximality
constraints are dropped, and the greatest element of the optimal admissible
class is computed from the solution (Appendix~\ref{app:bk}).

\subsection{Size of the encoding}\label{sec:size}

Run times depend on the hardware, the solver and its settings, so we describe
scalability by the size of \muGLIP{}'s integer program, counted exactly from the
encoding (Appendix~\ref{app:size}). Besides the edge variables, the encoding has
a connection indicator and auxiliary variables for each ordered pair of
processes and each represented conditioning set. Its size is therefore
determined by the represented conditioning sets, all sets of size at most
$\condlim+1$ for tests with $|Z|\le\condlim$ (and all sets for the greatest element), rather than
by the number of tests. When, as in our experiments, $\mathcal Q$ contains all
queries with $|Z|\le\condlim$, the two largest families of auxiliary variables (sets of variables of one kind, Appendix~\ref{app:size}) have
exactly $d^2|\mathcal Q|$ members each, and the numbers of variables and constraints grow as $\Theta(d^2|\mathcal Q|)$. With full conditioning,
$|\mathcal Q|=d(d-1)2^{d-2}$, and the model grows as $\Theta(d^42^d)$, from 23
thousand variables for $d=5$ to 8.1 million for $d=10$. With $|Z|\le1$ (weak
learning), $|\mathcal Q|=d(d-1)^2$, and the model grows polynomially, as
$\Theta(d^5)$: 386 thousand variables for $d=10$ and 12.5 million for $d=20$.
For such collections of tests $d^2\le2|\mathcal Q|$, so the size of the encoding grows at most quadratically in the number of tests; how quickly such models are solved is a separate question.

\section{Experiments}\label{sec:experiments}

We compare \muGLIP{}, our integer-programming encoding of $\mu$-separation in
DMGs, which builds on GLIP \citep{kook2026exact}, with \muFCI{}, a variant of
FCI based on $\mu$-separation \citep{mogensen2018causal}, which also provides
\muGLIP{}'s starting solution. Both methods receive the same collection
$\mathcal Q$ of tests with full conditioning, $|Z|\le d-2$
(Appendix~\ref{app:setup}). We also compare against LPCMCI
\citep{gerhardus2020lpcmci}, which learns a lagged graph with latent processes
from its own single-lag partial-correlation tests; we convert its output into a
summary DMG by reading circle marks as tails and collapsing the lags, and score the greatest element of its equivalence class, as for \muGLIP{} and \muFCI{}. Its lagged (window) graph has one node per process and lag,
44 nodes for $d=4$ processes and ten lags,
whereas \muGLIP{} and \muFCI{} learn a graph on the $d$ processes. LPCMCI gets
the same time limit as \muGLIP{}, 300 seconds, and often does not finish; in the
simulations such runs are scored with the \muFCI{} graph of the same data. This
is the graph \muGLIP{} starts from and the one it would return if it could not
improve on it, so both methods share the same fallback. We report the separation
error $\SEP$, the share of $\mu$-separation queries on which the learned graph
and the true graph disagree, since the separation model is what the tests
identify, and in the appendix also the structural Hamming distance $\SHD$ to the
greatest element of the true graph's equivalence class. Simulation results are means over
50 random graphs per setting with $\pm1.96$ Monte Carlo standard errors;
definitions and computational details are given in Appendix~\ref{app:setup}. All
code to reproduce the results in this paper is available at \url{https://github.com/LucasKook/mu-glip/releases/tag/v1.0.0}. Section~\ref{sec:e1} uses oracles with controlled errors, Section~\ref{sec:e2} simulated time series and Section~\ref{sec:e3} air-quality data.

\subsection{Robustness to test errors}\label{sec:e1}

To separate the effect of erroneous independence decisions from finite-sample
estimation, we give both \muGLIP{} and \muFCI{} the oracle answers of the true
graph with a controlled share of errors. For $d\in\{3,4,5\}$ we draw 50 DMGs
(directed-edge probability 0.3; no bidirected edges, or bidirected-edge
probability 0.3 in a second design) and flip each eligible query's answer with
probability $r\in\{0,0.05,\dots,0.3\}$: separations only (\emph{type I} errors,
spurious dependences), dependences only (\emph{type II} errors, missed
dependences, as from low test power), or both (\emph{mixed}). A query is flipped
if its uniform draw $U_q$, fixed across rates, is below $r$, so a query flipped
at rate $r$ is also flipped at every larger rate. Both methods receive the same
corrupted set of tests. \muGLIP{} is certified optimal in 95\% of the fits; the
rest are $d=5$ fits at the time limit (Appendix~\ref{app:e1}), all of
which the cut encoding certifies, with nearly the same results.

\begin{figure}[t]\centering
\includegraphics[max width=\linewidth]{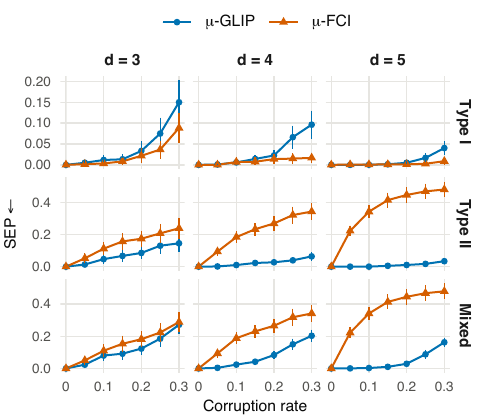}
\caption{Robustness to test errors, fully observed graphs: SEP of \muGLIP{} and
\muFCI{} against the corruption rate, by type of error (rows) and
dimension (columns); lower is better.}
\label{fig:e1-main}
\end{figure}

Without errors both methods recover every target exactly. Under type I errors
\muFCI{} is more robust, since it removes an edge only after a separation and is
insensitive to a spurious dependence, while \muGLIP{} may add an edge to explain
it (SEP 0.150 against 0.088 at $d=3$, $r=0.3$). Under type II errors, \muFCI{}'s
SEP rises steeply with $r$, whereas \muGLIP{}'s hardly changes, and the gap
widens with dimension (Figure~\ref{fig:e1-main}). At $r=0.3$ the SEP
is 0.145 against 0.238 for $d=3$, 0.064 against 0.342 for $d=4$ and 0.034
against 0.479 for $d=5$, where \muGLIP{} is better on all 50 graphs (SHD 0.8
against 6.1). In \muFCI{} a single missed dependence can remove an edge, while
\muGLIP{} fits all queries jointly and overrules an isolated wrong separation
that the other queries contradict. Under mixed errors \muGLIP{} is again better
for $d\ge4$ (SEP 0.163 against 0.479 at $d=5$) and comparable for $d=3$.
Partially observed graphs give the same pattern (Appendix~\ref{app:e1}).
\muGLIP{} is thus more robust when the dominant error is of type II, as with low
test power, the typical case in finite samples (Section~\ref{sec:e2}).

\subsection{Finite-sample recovery}\label{sec:e2}

We simulate persistent linear time series from random DMGs, using a VAR on the graph
augmented with one latent process per bidirected edge, with random coefficients
scaled to spectral radius $0.95$, for lag orders $p=1,\dots,4$ with each effect
spread equally over the $p$ lags (Appendix~\ref{app:e2}). For $d\in\{3,4,5\}$
and $n\in\{400,1600,6400\}$ we draw 50 graphs without and 50 with latent
processes (bidirected-edge probability $0.1$). Each query is an F-test of ten
lags at $\alpha=0.01$. Within the 300-second limit \muGLIP{} certifies an
optimum in 3,593 of its 3,600 fits, whereas LPCMCI finishes 2,776 of its 3,600
runs (93\%, 76\% and 62\% for $d=3,4,5$). Strong persistence is typical of the applications we have in mind, such as
air-quality and other environmental series. It also matters for the tests. In
such series the F-tests remain calibrated, whereas LPCMCI's single-lag
partial-correlation tests, which assume independent observations, reject too
frequently; in weakly persistent series they are close to ideal
(Appendix~\ref{app:e2-calibration}). The comparison with LPCMCI therefore
compares complete procedures, test and learner, whereas \muGLIP{} and \muFCI{}
share the tests and differ only in the learning step.
 For two independent AR(1) processes
the variance of the sample correlation grows without bound as both autoregressive coefficients approach one, so a test that treats the observations as independent
rejects too often (Appendix~\ref{app:ar-example}).

\begin{figure}[t]\centering
\includegraphics[max width=\linewidth]{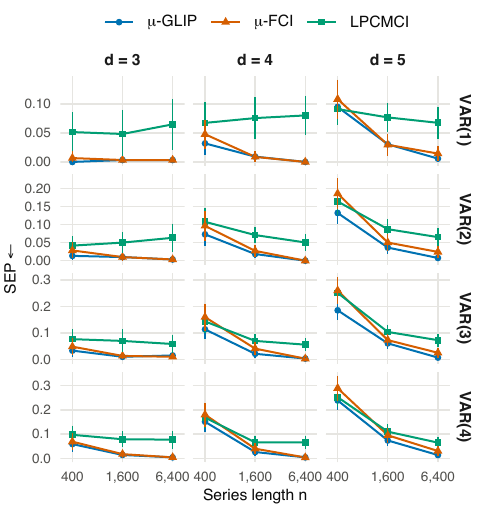}
\caption{Finite-sample recovery, fully observed graphs: SEP against the
series length by lag order (rows) and dimension (columns); lower is better.
LPCMCI timeouts are scored with the \muFCI{} graph.}\label{fig:e2-main}
\end{figure}

\muGLIP{} has a lower SEP than \muFCI{} in 56 of the 72 settings (lag order,
$d$, $n$ and design); in 9 the two tie, mostly settings where both are close to
exact, and in the other 7 \muFCI{} is lower by at most 0.005. The advantage of \muGLIP{}
grows with $d$ and with the lag order. For $d=5$ at $n=400$ the SEP is 0.095
against 0.109 under VAR(1) and 0.239 against 0.290 under VAR(4) for fully
observed graphs (Figure~\ref{fig:e2-main}), and 0.313 against 0.398 under VAR(3)
for partially observed graphs (Figure~\ref{fig:e2-sep-partial} in
Appendix~\ref{app:e2}). \muGLIP{} has the lowest SEP of the three methods, or
ties for it, in 60 settings. LPCMCI is lowest in 5, all with $d=5$ and
$n\le1600$ and mostly partially observed (0.178 against 0.240 for \muGLIP{}
under VAR(1), $n=400$); with more data its spurious dependences dominate, and in
fully observed graphs its SEP stays at 0.05--0.08 at $n=6400$, where \muGLIP{}
and \muFCI{} are close to exact. Results in SHD are similar
(Appendix~\ref{app:e2}). A pairwise Granger graph, which tests each pair
given the pasts of all other processes and assumes causal sufficiency, has a lower SEP than both for $n=400$ (equal in one setting), also with latent processes, since \muGLIP{}
weighs its many less powerful tests with small conditioning sets as much as the
few with full conditioning. With weights that are larger for smaller $p$-values, $w_q=-\log_2 p_q+0.1$,
\muGLIP{}'s SEP is below that of the Granger graph in six of the nine settings
with $d=5$. Since it ignores latent processes, however, its
structural error does not vanish with more data, and at $n=6400$ its SHD is the highest
of the three methods in six of nine settings (Appendix~\ref{app:e2-granger}).
When latent processes join several processes through bidirected edges and
there are few directed edges, the Granger graph is wrong in 78--94\% of the
simulated graphs even with oracle decisions. There \muGLIP{} has a lower SEP
than the Granger graph in every setting with $n\ge6400$, and with
$p$-value-dependent weights at every $n$ (Appendix~\ref{app:e2-granger}). With tests restricted to $|Z|\le1$ (weak learning,
$d=3,\dots,8$; without maximality constraints, since the restricted class need
not have a greatest element, Example~\ref{ex:weak-greatest}), \muGLIP{}'s SEP is lower than \muFCI{}'s in all settings with
$d\ge7$, by up to 0.10, whereas for $d\le5$ the two are close and \muFCI{}
recovers the restricted separations exactly more often
(Appendix~\ref{app:e2-weak}).

\subsection{Stability on air-quality data}\label{sec:e3}

For real data no ground-truth causal graph is available. However, when a long
time series is available and the underlying graph can be assumed constant over
time, it is sensible to study how reproducible the learned graphs are across
time windows (Appendix~\ref{app:e3-drift} shows a period in which it may not
hold). We use daily means of hourly air-quality measurements at the Tiantan
station in Beijing, March 2013 to February 2017 \citep{chen2017beijing}, and
learn a graph in each of 37 overlapping one-year windows starting one month
apart, with linear-regression F-tests on seven daily lags at $\alpha=0.01$ (48
queries for four processes); LPCMCI uses the same seven lags with a partial
correlation test. An edge is deemed \emph{stable} if it is present in at most
10\% or at least 90\% of the windows; between adjacent windows we record the
\emph{SEP change}, the share of the 48 queries whose separation differs, and
whether the graph is unchanged. With constant weights the \muGLIP{} loss is an integer
and several equivalence classes can be optimal; which one the solver returns
then depends on its search path. To make the comparison independent of the
solver, the sparsest optimal solution is chosen to break ties among equivalence
classes that score equally well. A small penalty per edge, which leaves the
optimal loss unchanged, selects the optimal class whose greatest element has the
fewest edges (the \emph{sparsest optimum}; Appendix~\ref{app:e3-ties}).

For PM$_{2.5}$, NO$_2$, temperature and wind speed, \muGLIP{}'s graphs are
about as dense as \muFCI{}'s (2.1 against 2.0 directed edges) but change more
often (33\% against 64\% unchanged adjacent pairs; SEP change 0.13 against
0.08). The two share frequent edges, such as wind speed $\to$ PM$_{2.5}$, and
\muFCI{}'s graph is optimal for \muGLIP{}'s objective in 57\% of the windows; in
9 of these 21 windows the sparsest optimum is an equally good graph with one
edge fewer. LPCMCI's graphs are denser, differ from both
and are the least stable (18\% unchanged).

\begin{figure}[t]\centering
\includegraphics[max width=\linewidth]{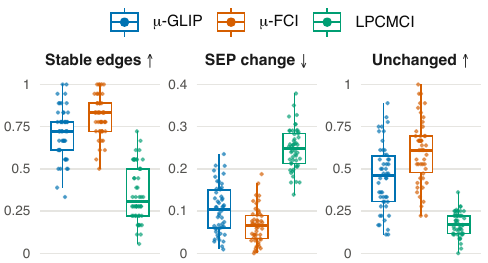}
\caption{Air-quality data: stability over 50 four-process subsets, one-year
windows. Per subset: share of stable edges, mean SEP change between adjacent
windows and share of unchanged adjacent graphs. Arrows show the direction of greater stability.}
\label{fig:e3-main}
\end{figure}

The ranking holds over 50 randomly drawn four-process subsets of nine pollution
and weather variables (Figure~\ref{fig:e3-main}). On average 81\% of \muFCI{}'s
edges are stable, against 74\% for \muGLIP{} and 36\% for LPCMCI, with SEP
changes of 0.066, 0.098 and 0.247; \muFCI{} changes less than \muGLIP{} in 41 of
the 50 subsets (three ties). In sensitivity analyses with two-year windows (all
subsets) and with log weights (PM$_{2.5}$, NO$_2$, temperature and wind speed only), the ordering of \muGLIP{} and
\muFCI{} does not change (Appendix~\ref{app:e3}). Appendix~\ref{app:bk}
illustrates background knowledge on these data, assuming that pollution does not
affect the weather; the assumption is debatable, and the analysis is only
illustrative.

\section{Discussion}\label{sec:discussion}

 By Theorems~\ref{thm:lvar}
and~\ref{thm:IP}, \muGLIP{} solves the graph optimization problem \eqref{eq:graph-opt} exactly, for any test of Granger noncausality, since the encoding uses only the decisions. If the decisions on
all queries in $\mathbb T_d$ agree with the separation model of the true graph,
as for an oracle or, asymptotically, for tests whose type~I and type~II error
probabilities both tend to zero, \muGLIP{} returns its greatest element $\Gstar$
(Corollary~\ref{cor:consistency}); \muFCI{}
is correct in this case as well \citep{mogensen2018causal}.
 With errors, the joint fit gives a
simple robustness guarantee (Proposition~\ref{prop:robust}). Let $E$ be the total weight of the incorrect
decisions and $D$ the smallest total weight of the queries in $\mathcal Q$ on
which the separation model of $\Gstar$ and that of another DMG differ, over all
DMGs whose separation models differ from that of $\Gstar$ on $\mathcal Q$. Then
$F(\Gstar)=E$, and by the triangle inequality every such DMG $G$ has
$F(G)\ge D-E$. If $E<D/2$, every optimal graph therefore agrees with $\Gstar$ on
all queries in $\mathcal Q$, and under full learning \muGLIP{} returns
$\Gstar$. The bound is a worst case. Two separation models can differ in a
single query, already for $d=3$, so $D$ can be as small as the weight of one
query. In the robustness experiment with $d\le4$, $D$ is one or two
queries for 171 of the 200 true graphs, so the bound covers only 59 of 2,737
corrupted sets of tests, yet \muGLIP{} recovers the separation model in 46\% of
the others (Appendix~\ref{app:robust}). Its robustness thus depends on which
decisions are wrong, not only on how many. \muFCI{} has no comparable guarantee, since a single wrong test can
remove an edge.

 On persistent time series, the advantage of \muGLIP{} over \muFCI{} grows
with the dimension and the lag order, that is, where an effect spread over more
lags makes F-tests with limited data miss dependences. This is the error type
under which \muGLIP{} was most robust in the corruption experiment. LPCMCI's
single-lag partial-correlation tests have more power for small samples but treat
the observations as independent; under persistence they reject too many true
independences, so its graphs contain spurious edges that more data do not
remove. Which test is preferable thus depends on the persistence of the data as
much as on the sample size. With tests restricted to $|Z|\le1$, the joint fit
pays off only for larger graphs, since for small $d$ there are few tests per pair of
processes to overrule an error, and fitting the tests more closely can reproduce
their errors.
 The same joint fit makes \muGLIP{}'s
graph respond to changes in tests that are close to the threshold, so its graphs
change more between overlapping windows than \muFCI{}'s, in 41 of 50 sets of
processes. Robustness to isolated test errors and reproducibility under
small changes of the data are thus different properties. LPCMCI, which tests
single lags rather than all lags of a process, gives denser graphs that differ
from both DMG learners and are the least stable. Without a ground-truth graph,
these results describe how the procedures behave over time, not which graphs are
correct.

\section{Limitations}\label{sec:limitations}

 The target is the separation model of the true graph,
which the tests identify if the time series is Markov and faithful with
respect to it. We assume both, and tests with finitely many lags only
approximate Granger noncausality given the full past. Consistency requires
consistent tests whose level tends to zero (Corollary~\ref{cor:consistency}). At a fixed level, as used here,
type~I errors remain for \muGLIP{} as for \muFCI{}, and the robustness bound of
Section~\ref{sec:discussion} applies only when few decisions are incorrect.
Certified optimality refers to the loss, not to the true graph. Under weak
learning the restricted equivalence class need not have a greatest element
(Example~\ref{ex:weak-greatest}), so
\muGLIP{} returns one member of an optimal class.

 The corrupted oracle flips queries independently and regardless of the strength of the dependence, whereas errors of real tests are correlated and more likely for weak dependences. The graphs are small ($d\le5$).
 We simulate linear Gaussian VARs with spectral radius
$0.95$, so other dynamics, nonlinearity and non-Gaussian noise are not
covered, apart from a small experiment with a nonlinear VAR and a
nonparametric test (Appendix~\ref{app:e2-gcm}). Full learning is limited to
$d\le5$, and in weak learning with $d\ge6$ most \muGLIP{} fits are not certified (Appendices~\ref{app:e2-weak} and~\ref{app:cut}). LPCMCI runs that time out are scored
with the \muFCI{} graph (Appendix~\ref{app:e2}). Our data are partly varsortable \citep{reisach2021varsort,reisach2023r2sort,lohse2025sortability}, which cannot help methods that use only the decisions of scale-invariant tests (Appendix~\ref{app:e2}).
 On the air-quality data, stability combines estimation variability with
genuine change, and overlapping windows allow only descriptive summaries. The
analysis covers one station, daily data, seven lags and four processes at a
time.

\bibliography{refs}

\begin{thebibliography}{74}
\providecommand{\natexlab}[1]{#1}
\providecommand{\url}[1]{\texttt{#1}}
\expandafter\ifx\csname urlstyle\endcsname\relax
  \providecommand{\doi}[1]{doi: #1}\else
  \providecommand{\doi}{doi: \begingroup \urlstyle{rm}\Url}\fi

\bibitem[Abavisani et~al.(2025)Abavisani, Solovyeva, Danks, Calhoun, and
  Plis]{abavisani2025asp}
M.~Abavisani, K.~Solovyeva, D.~Danks, V.~Calhoun, and S.~Plis.
\newblock Causal graph recovery in neuroimaging through answer set programming.
\newblock arXiv:2506.09286, 2025.

\bibitem[Andrews et~al.(2020)Andrews, Spirtes, and Cooper]{andrews2020tiered}
B.~Andrews, P.~Spirtes, and G.~F. Cooper.
\newblock On the completeness of causal discovery in the presence of latent
  confounding with tiered background knowledge.
\newblock In \emph{Proceedings of the 23rd International Conference on
  Artificial Intelligence and Statistics (AISTATS)}, volume 108 of
  \emph{Proceedings of Machine Learning Research}, pages 4002--4011, 2020.

\bibitem[Assaad et~al.(2022)Assaad, Devijver, and Gaussier]{assaad2022survey}
C.~K. Assaad, E.~Devijver, and E.~Gaussier.
\newblock Survey and evaluation of causal discovery methods for time series.
\newblock \emph{Journal of Artificial Intelligence Research}, 73:\penalty0
  767--819, 2022.

\bibitem[Bartlett(1935)]{bartlett1935timecorrelation}
M.~S. Bartlett.
\newblock Some aspects of the time-correlation problem in regard to tests of
  significance.
\newblock \emph{Journal of the Royal Statistical Society}, 98\penalty0
  (3):\penalty0 536--543, 05 1935.

\bibitem[Brockwell and Davis(2006)]{brockwellDavis2006}
P.~J. P.~J. Brockwell and R.~A. R.~A. Davis.
\newblock \emph{Time series : theory and methods}.
\newblock Springer, New York, 2006.

\bibitem[Chen et~al.(2016)Chen, Shen, Choi, and Darwiche]{chen2016ancestral}
E.~Y.-J. Chen, Y.~Shen, A.~Choi, and A.~Darwiche.
\newblock Learning {B}ayesian networks with ancestral constraints.
\newblock In \emph{Advances in Neural Information Processing Systems},
  volume~29, 2016.

\bibitem[Chen et~al.(2021)Chen, Dash, and Gao]{chen2021integer}
R.~Chen, S.~Dash, and T.~Gao.
\newblock Integer programming for causal structure learning in the presence of
  latent variables.
\newblock In \emph{International Conference on Machine Learning}, pages
  1550--1560. PMLR, 2021.

\bibitem[Chen(2017)]{chen2017beijing}
S.~Chen.
\newblock Beijing multi-site air quality.
\newblock UCI Machine Learning Repository, 2017.

\bibitem[Chickering(2002)]{chickering2002optimal}
D.~M. Chickering.
\newblock {Optimal Structure Identification with Greedy Search}.
\newblock \emph{Journal of Machine Learning Research}, 3\penalty0
  (Nov):\penalty0 507--554, 2002.

\bibitem[Colombo and Maathuis(2014)]{colombo2014orderindependent}
D.~Colombo and M.~H. Maathuis.
\newblock Order-independent constraint-based causal structure learning.
\newblock \emph{Journal of Machine Learning Research}, 15:\penalty0 3921--3962,
  2014.

\bibitem[Cussens(2023)]{pmlr-v213-cussens23a}
J.~Cussens.
\newblock Branch-price-and-cut for causal discovery.
\newblock In M.~{van der Schaar}, C.~Zhang, and D.~Janzing, editors,
  \emph{Proceedings of the Second Conference on Causal Learning and Reasoning},
  volume 213 of \emph{Proceedings of Machine Learning Research}, pages
  642--661. PMLR, 11--14 Apr 2023.

\bibitem[Cussens et~al.(2017)Cussens, Järvisalo, Korhonen, and
  Bartlett]{cussens2017bayesian}
J.~Cussens, M.~Järvisalo, J.~H. Korhonen, and M.~Bartlett.
\newblock {Bayesian network structure learning with integer programming:
  Polytopes, facets and complexity}.
\newblock \emph{Journal of Artificial Intelligence Research}, 58:\penalty0
  185--229, 2017.

\bibitem[Dash et~al.(2025)Dash, Goncalves, and Gao]{dash2025integer}
S.~Dash, J.~Goncalves, and T.~Gao.
\newblock Integer programming based methods and heuristics for causal graph
  learning.
\newblock In \emph{The 28th International Conference on Artificial Intelligence
  and Statistics}, 2025.

\bibitem[Didelez(2008)]{Didelez:2008}
V.~Didelez.
\newblock Graphical models for marked point processes based on local
  independence.
\newblock \emph{Journal of the Royal Statistical Society: Series B (Statistical
  Methodology)}, 70\penalty0 (1):\penalty0 245--264, 2008.

\bibitem[Ding et~al.(2016)Ding, Huang, Nie, Sun, Kerminen, Pet{\"a}j{\"a}, Su,
  Cheng, Yang, Wang, Chi, Wang, Virkkula, Guo, Yuan, Wang, Zhang, Wu, Song,
  Zhu, Zilitinkevich, Kulmala, and Fu]{ding2016enhanced}
A.~J. Ding, X.~Huang, W.~Nie, J.~N. Sun, V.-M. Kerminen, T.~Pet{\"a}j{\"a},
  H.~Su, Y.~F. Cheng, X.-Q. Yang, M.~H. Wang, X.~G. Chi, J.~P. Wang,
  A.~Virkkula, W.~D. Guo, J.~Yuan, S.~Y. Wang, R.~J. Zhang, Y.~F. Wu, Y.~Song,
  T.~Zhu, S.~Zilitinkevich, M.~Kulmala, and C.~B. Fu.
\newblock Enhanced haze pollution by black carbon in megacities in {C}hina.
\newblock \emph{Geophysical Research Letters}, 43\penalty0 (6):\penalty0
  2873--2879, 2016.

\bibitem[Eberhardt et~al.(2025)Eberhardt, Kaynar, and
  Siddiq]{eberhardt2025discovering}
F.~Eberhardt, N.~Kaynar, and A.~Siddiq.
\newblock Discovering causal models with optimization: Confounders, cycles, and
  instrument validity.
\newblock \emph{Management Science}, 71\penalty0 (4):\penalty0 3283--3302,
  2025.

\bibitem[Eichler(2007)]{eichler2007granger}
M.~Eichler.
\newblock Granger causality and path diagrams for multivariate time series.
\newblock \emph{Journal of Econometrics}, 137\penalty0 (2):\penalty0 334--353,
  2007.

\bibitem[Eichler(2012)]{eichler2012graphical}
M.~Eichler.
\newblock Graphical modelling of multivariate time series.
\newblock \emph{Probability Theory and Related Fields}, 153\penalty0
  (1--2):\penalty0 233--268, 2012.

\bibitem[Entner and Hoyer(2010)]{entner2010tsfci}
D.~Entner and P.~O. Hoyer.
\newblock On causal discovery from time series data using fci.
\newblock In P.~Myllym{\"a}ki, T.~Roos, and T.~Jaakkola, editors,
  \emph{Proceedings of the 5th European Workshop on Probabilistic Graphical
  Models}, pages 121--128, Finland, 2010. Helsinki Institute for Information
  Technology HIIT.
\newblock 5th European Workshop on Probabilistic Graphical Models ; Conference
  date: 13-09-2010 Through 15-09-2010.

\bibitem[Gerhardus and Runge(2020)]{gerhardus2020lpcmci}
A.~Gerhardus and J.~Runge.
\newblock High-recall causal discovery for autocorrelated time series with
  latent confounders.
\newblock In \emph{Advances in Neural Information Processing Systems},
  volume~33, pages 12615--12625, 2020.

\bibitem[Gong et~al.(2024)Gong, Zhang, Yao, Bi, Li, and Xu]{gong2024temporal}
C.~Gong, C.~Zhang, D.~Yao, J.~Bi, W.~Li, and Y.~Xu.
\newblock Causal discovery from temporal data: An overview and new
  perspectives.
\newblock \emph{ACM Computing Surveys}, 57\penalty0 (4):\penalty0 1--38, 2024.

\bibitem[Granger(1969)]{granger1969investigating}
C.~W.~J. Granger.
\newblock Investigating causal relations by econometric models and
  cross-spectral methods.
\newblock \emph{Econometrica}, 37\penalty0 (3):\penalty0 424--438, 1969.

\bibitem[{Gurobi Optimization, LLC}(2026)]{gurobi}
{Gurobi Optimization, LLC}.
\newblock \emph{Gurobi Optimizer Reference Manual, Version 14.0}, 2026.

\bibitem[Hu and Evans(2024)]{hu2024fast}
Z.~Hu and R.~Evans.
\newblock A fast score-based search algorithm for maximal ancestral graphs
  using entropy.
\newblock \emph{arXiv preprint arXiv:2402.04777}, 2024.

\bibitem[Hyttinen et~al.(2013)Hyttinen, Hoyer, Eberhardt, and
  Jarvisalo]{hyttinen2013discovering}
A.~Hyttinen, P.~O. Hoyer, F.~Eberhardt, and M.~Jarvisalo.
\newblock Discovering cyclic causal models with latent variables: A general
  sat-based procedure.
\newblock In \emph{Proceedings of the 29th Conference on Uncertainty in
  Artificial Intelligence (UAI)}, 2013.

\bibitem[Hyttinen et~al.(2014)Hyttinen, Eberhardt, and
  Järvisalo]{hyttinen2014constraint}
A.~Hyttinen, F.~Eberhardt, and M.~Järvisalo.
\newblock Constraint-based causal discovery: Conflict resolution with answer
  set programming.
\newblock In \emph{Proceedings of the 30th Conference on Uncertainty in
  Artificial Intelligence (UAI)}, 2014.

\bibitem[Hyttinen et~al.(2016)Hyttinen, Plis, J{\"a}rvisalo, Eberhardt, and
  Danks]{hyttinen2016subsampled}
A.~Hyttinen, S.~Plis, M.~J{\"a}rvisalo, F.~Eberhardt, and D.~Danks.
\newblock Causal discovery from subsampled time series data by constraint
  optimization.
\newblock In \emph{Proceedings of the Eighth International Conference on
  Probabilistic Graphical Models}, volume~52 of \emph{Proceedings of Machine
  Learning Research}, pages 216--227, 2016.

\bibitem[Hyttinen et~al.(2017)Hyttinen, Saikko, and
  Järvisalo]{hyttinen2017core}
A.~Hyttinen, P.~Saikko, and M.~Järvisalo.
\newblock A core-guided approach to learning optimal causal graphs.
\newblock In \emph{International Joint Conferences on Artificial Intelligence},
  pages 645--651. International Joint Conferences on Artificial Intelligence,
  2017.

\bibitem[Hyv{\"a}rinen et~al.(2010)Hyv{\"a}rinen, Zhang, Shimizu, and
  Hoyer]{hyvarinen2010varlingam}
A.~Hyv{\"a}rinen, K.~Zhang, S.~Shimizu, and P.~O. Hoyer.
\newblock Estimation of a structural vector autoregression model using
  non-{G}aussianity.
\newblock \emph{Journal of Machine Learning Research}, 11:\penalty0 1709--1731,
  2010.

\bibitem[Jaakkola et~al.(2010)Jaakkola, Sontag, Globerson, and
  Meila]{jaakkola2010learning}
T.~Jaakkola, D.~Sontag, A.~Globerson, and M.~Meila.
\newblock {Learning Bayesian Network Structure using LP Relaxations}.
\newblock In Y.~W. Teh and M.~Titterington, editors, \emph{Proceedings of the
  Thirteenth International Conference on Artificial Intelligence and
  Statistics}, volume~9 of \emph{Proceedings of Machine Learning Research},
  pages 358--365, Chia Laguna Resort, Sardinia, Italy, 13--15 May 2010. PMLR.

\bibitem[Kocaoglu(2023)]{kocaoglu2024characterization}
M.~Kocaoglu.
\newblock Characterization and learning of causal graphs with small
  conditioning sets.
\newblock In A.~Oh, T.~Naumann, A.~Globerson, K.~Saenko, M.~Hardt, and
  S.~Levine, editors, \emph{Advances in Neural Information Processing Systems},
  volume~36, pages 74140--74179. Curran Associates, Inc., 2023.

\bibitem[Koivisto and Sood(2004)]{koivisto2004exact}
M.~Koivisto and K.~Sood.
\newblock Exact {B}ayesian structure discovery in {B}ayesian networks.
\newblock \emph{Journal of Machine Learning Research}, 5:\penalty0 549--573,
  2004.

\bibitem[Kook and Mogensen(2026{\natexlab{a}})]{kook2026exact}
L.~Kook and S.~W. Mogensen.
\newblock Exact graph learning via integer programming.
\newblock arXiv:2601.20589, 2026{\natexlab{a}}.

\bibitem[Kook and Mogensen(2026{\natexlab{b}})]{kook2026reachability}
L.~Kook and S.~W. Mogensen.
\newblock Reachability and cutting planes for exact graph learning.
\newblock arXiv:2612.01523, 2026{\natexlab{b}}.

\bibitem[Kucukyavuz et~al.(2023)Kucukyavuz, Shojaie, Manzour, Wei, and
  Wu]{kucukyavuz2023consistent}
S.~Kucukyavuz, A.~Shojaie, H.~Manzour, L.~Wei, and H.-H. Wu.
\newblock {Consistent second-order conic integer programming for learning
  Bayesian networks}.
\newblock \emph{Journal of Machine Learning Research}, 24\penalty0
  (322):\penalty0 1--38, 2023.

\bibitem[Lagrange and Isambert(2025)]{lagrange2025efficient}
N.~Lagrange and H.~Isambert.
\newblock An efficient search-and-score algorithm for ancestral graphs using
  multivariate information scores for complex non-linear and categorical data.
\newblock In \emph{Proceedings of the 42nd International Conference on Machine
  Learning}, 2025.

\bibitem[Li et~al.(2017)Li, Guo, Ding, Liao, Liu, Sun, Wang, Xue, Zhang, and
  Zhu]{li2017aerosol}
Z.~Li, J.~Guo, A.~Ding, H.~Liao, J.~Liu, Y.~Sun, T.~Wang, H.~Xue, H.~Zhang, and
  B.~Zhu.
\newblock Aerosol and boundary-layer interactions and impact on air quality.
\newblock \emph{National Science Review}, 4\penalty0 (6):\penalty0 810--833,
  2017.

\bibitem[Lohse and Wahl(2025)]{lohse2025sortability}
C.~Lohse and J.~Wahl.
\newblock Sortability of time series data.
\newblock \emph{Transactions on Machine Learning Research}, 2025.

\bibitem[Malinsky and Spirtes(2018)]{malinsky2018svarfci}
D.~Malinsky and P.~Spirtes.
\newblock Causal structure learning from multivariate time series in settings
  with unmeasured confounding.
\newblock In T.~D. Le, K.~Zhang, E.~Kıcıman, A.~Hyvärinen, and L.~Liu,
  editors, \emph{Proceedings of 2018 ACM SIGKDD Workshop on Causal Disocvery},
  volume~92 of \emph{Proceedings of Machine Learning Research}, pages 23--47.
  PMLR, 20 Aug 2018.

\bibitem[Mansilla and Ninad(2026)]{mansilla2026learning}
I.~G.~C. Mansilla and U.~Ninad.
\newblock Learning causal structure of time series using best order score
  search, 2026.

\bibitem[Manten et~al.(2025)Manten, Casolo, Mogensen, and
  Kilbertus]{manten2025asymmetric}
G.~Manten, C.~Casolo, S.~W. Mogensen, and N.~Kilbertus.
\newblock An asymmetric independence model for causal discovery on path spaces.
\newblock In \emph{Proceedings of the Fourth Conference on Causal Learning and
  Reasoning (CleaR)}, volume 275 of \emph{PMLR}, pages 64--89, 2025.

\bibitem[Meek(1995)]{meek1995background}
C.~Meek.
\newblock Causal inference and causal explanation with background knowledge.
\newblock In \emph{Proceedings of the 11th Conference on Uncertainty in
  Artificial Intelligence (UAI)}, pages 403--410, 1995.

\bibitem[Meek(1997)]{Meek1997}
C.~Meek.
\newblock \emph{{Graphical Models: Selecting causal and statistical models}}.
\newblock PhD thesis, Carnegie Mellon University, 1997.

\bibitem[Meyn and Tweedie(2009)]{meyn2009markov}
S.~Meyn and R.~L. Tweedie.
\newblock \emph{{Markov Chains and Stochastic Stability}}.
\newblock Cambridge University Press, second edition, 2009.

\bibitem[Mogensen(2025)]{mogensen2025weak}
S.~W. Mogensen.
\newblock Weak equivalence of local independence graphs.
\newblock \emph{Bernoulli}, 31\penalty0 (4):\penalty0 2772--2798, 2025.

\bibitem[Mogensen and Hansen(2020)]{Mogensen:2020}
S.~W. Mogensen and N.~R. Hansen.
\newblock {Markov equivalence of marginalized local independence graphs}.
\newblock \emph{Annals of Statistics}, 48\penalty0 (1):\penalty0 539--559,
  2020.

\bibitem[Mogensen and Hansen(2022)]{mogensen2022correlated}
S.~W. Mogensen and N.~R. Hansen.
\newblock Graphical modeling of stochastic processes driven by correlated
  noise.
\newblock \emph{Bernoulli}, 28\penalty0 (4):\penalty0 3023--3050, 2022.

\bibitem[Mogensen et~al.(2018)Mogensen, Malinsky, and
  Hansen]{mogensen2018causal}
S.~W. Mogensen, D.~Malinsky, and N.~R. Hansen.
\newblock Causal learning for partially observed stochastic dynamical systems.
\newblock In \emph{Proceedings of the 34th Conference on Uncertainty in
  Artificial Intelligence (UAI)}, 2018.

\bibitem[Pamfil et~al.(2020)Pamfil, Sriwattanaworachai, Desai, Pilgerstorfer,
  Georgatzis, Beaumont, and Aragam]{pamfil2020dynotears}
R.~Pamfil, N.~Sriwattanaworachai, S.~Desai, P.~Pilgerstorfer, K.~Georgatzis,
  P.~Beaumont, and B.~Aragam.
\newblock {DYNOTEARS}: Structure learning from time-series data.
\newblock In \emph{Proceedings of the 23rd International Conference on
  Artificial Intelligence and Statistics}, volume 108 of \emph{Proceedings of
  Machine Learning Research}, pages 1595--1605, 2020.

\bibitem[Pet{\"a}j{\"a} et~al.(2016)Pet{\"a}j{\"a}, J{\"a}rvi, Kerminen, Ding,
  Sun, Nie, Kujansuu, Virkkula, Yang, Fu, Zilitinkevich, and
  Kulmala]{petaja2016enhanced}
T.~Pet{\"a}j{\"a}, L.~J{\"a}rvi, V.-M. Kerminen, A.~J. Ding, J.~N. Sun, W.~Nie,
  J.~Kujansuu, A.~Virkkula, X.~Yang, C.~B. Fu, S.~Zilitinkevich, and
  M.~Kulmala.
\newblock Enhanced air pollution via aerosol-boundary layer feedback in
  {C}hina.
\newblock \emph{Scientific Reports}, 6:\penalty0 18998, 2016.

\bibitem[Peters et~al.(2013)Peters, Janzing, and
  Sch{\"o}lkopf]{peters2013timino}
J.~Peters, D.~Janzing, and B.~Sch{\"o}lkopf.
\newblock Causal inference on time series using restricted structural equation
  models.
\newblock In \emph{Advances in Neural Information Processing Systems 26}, pages
  154--162, 2013.

\bibitem[Plis et~al.(2015)Plis, Danks, Freeman, and Calhoun]{plis2015rate}
S.~Plis, D.~Danks, C.~Freeman, and V.~Calhoun.
\newblock Rate-agnostic (causal) structure learning.
\newblock In \emph{Advances in Neural Information Processing Systems 28}, pages
  3303--3311, 2015.

\bibitem[Rantanen et~al.(2018)Rantanen, Hyttinen, and
  Järvisalo]{rantanen2018learning}
K.~Rantanen, A.~Hyttinen, and M.~Järvisalo.
\newblock Learning optimal causal graphs with exact search.
\newblock In \emph{International Conference on Probabilistic Graphical Models},
  pages 344--355. PMLR, 2018.

\bibitem[Rantanen et~al.(2020)Rantanen, Hyttinen, and
  Järvisalo]{rantanen2020discovering}
K.~Rantanen, A.~Hyttinen, and M.~Järvisalo.
\newblock Discovering causal graphs with cycles and latent confounders: An
  exact branch-and-bound approach.
\newblock \emph{International Journal of Approximate Reasoning}, 117:\penalty0
  29--49, 2020.

\bibitem[Reisach et~al.(2021)Reisach, Seiler, and
  Weichwald]{reisach2021varsort}
A.~Reisach, C.~Seiler, and S.~Weichwald.
\newblock {Beware of the Simulated DAG! Causal Discovery Benchmarks May Be Easy
  to Game}.
\newblock In M.~Ranzato, A.~Beygelzimer, Y.~Dauphin, P.~Liang, and J.~W.
  Vaughan, editors, \emph{Advances in Neural Information Processing Systems},
  volume~34, pages 27772--27784. Curran Associates, Inc., 2021.

\bibitem[Reisach et~al.(2023)Reisach, Tami, Seiler, Chambaz, and
  Weichwald]{reisach2023r2sort}
A.~Reisach, M.~Tami, C.~Seiler, A.~Chambaz, and S.~Weichwald.
\newblock A scale-invariant sorting criterion to find a causal order in
  additive noise models.
\newblock In A.~Oh, T.~Naumann, A.~Globerson, K.~Saenko, M.~Hardt, and
  S.~Levine, editors, \emph{Advances in Neural Information Processing Systems},
  volume~36, pages 785--807. Curran Associates, Inc., 2023.

\bibitem[Runge(2020)]{runge2020pcmciplus}
J.~Runge.
\newblock Discovering contemporaneous and lagged causal relations in
  autocorrelated nonlinear time series datasets.
\newblock In J.~Peters and D.~Sontag, editors, \emph{Proceedings of the 36th
  Conference on Uncertainty in Artificial Intelligence (UAI)}, volume 124 of
  \emph{Proceedings of Machine Learning Research}, pages 1388--1397. PMLR,
  03--06 Aug 2020.

\bibitem[Runge et~al.(2019{\natexlab{a}})Runge, Bathiany, Bollt, Camps-Valls,
  Coumou, Deyle, Glymour, Kretschmer, Mahecha, Mu{\~n}oz-Mar{\'i},
  et~al.]{runge2019inferring}
J.~Runge, S.~Bathiany, E.~Bollt, G.~Camps-Valls, D.~Coumou, E.~Deyle,
  C.~Glymour, M.~Kretschmer, M.~D. Mahecha, J.~Mu{\~n}oz-Mar{\'i}, et~al.
\newblock Inferring causation from time series in {E}arth system sciences.
\newblock \emph{Nature Communications}, 10:\penalty0 2553, 2019{\natexlab{a}}.

\bibitem[Runge et~al.(2019{\natexlab{b}})Runge, Nowack, Kretschmer, Flaxman,
  and Sejdinovic]{runge2019pcmci}
J.~Runge, P.~Nowack, M.~Kretschmer, S.~Flaxman, and D.~Sejdinovic.
\newblock Detecting and quantifying causal associations in large nonlinear time
  series datasets.
\newblock \emph{Science Advances}, 5\penalty0 (11):\penalty0 eaau4996,
  2019{\natexlab{b}}.

\bibitem[Schweder(1970)]{schweder1970composable}
T.~Schweder.
\newblock Composable {M}arkov processes.
\newblock \emph{Journal of Applied Probability}, 7\penalty0 (2):\penalty0
  400--410, 1970.

\bibitem[Shah and Peters(2020)]{shah2020hardness}
R.~D. Shah and J.~Peters.
\newblock {The Hardness of Conditional Independence Testing and the Generalised
  Covariance Measure}.
\newblock \emph{The Annals of Statistics}, 48\penalty0 (3):\penalty0
  1514--1538, 2020.

\bibitem[Shi and Shah(2026)]{shi2026conditional}
J.~Shi and R.~D. Shah.
\newblock Conditional independence testing in time series.
\newblock arXiv:2609.20772, 2026.

\bibitem[Silander and Myllymäki(2006)]{silander2006simple}
T.~Silander and P.~Myllymäki.
\newblock {A simple approach for finding the globally optimal Bayesian network
  structure}.
\newblock In \emph{Proceedings of the Twenty-Second Conference on Uncertainty
  in Artificial Intelligence}, UAI'06, pages 445--452, Arlington, Virginia,
  USA, 2006. AUAI Press.

\bibitem[Spirtes(2001)]{spirtes2001anytime}
P.~Spirtes.
\newblock An anytime algorithm for causal inference.
\newblock In \emph{International Workshop on Artificial Intelligence and
  Statistics}, pages 278--285. PMLR, 2001.

\bibitem[Spirtes and Glymour(1991)]{Spirtes1991}
P.~Spirtes and C.~Glymour.
\newblock An algorithm for fast recovery of sparse causal graphs.
\newblock \emph{Social Science Computer Review}, 9\penalty0 (1):\penalty0
  62--72, 1991.

\bibitem[Spirtes et~al.(2000)Spirtes, Glymour, and
  Scheines]{spirtes2000causation}
P.~Spirtes, C.~N. Glymour, and R.~Scheines.
\newblock \emph{{Causation, Prediction, and Search}}.
\newblock MIT press, 2000.

\bibitem[Studený and Haws(2014)]{studeny2014learning}
M.~Studený and D.~Haws.
\newblock {Learning Bayesian network structure: Towards the essential graph by
  integer linear programming tools}.
\newblock \emph{International Journal of Approximate Reasoning}, 55\penalty0
  (4):\penalty0 1043--1071, 2014.

\bibitem[van Beek and Hoffmann(2015)]{vanbeek2015constraint}
P.~van Beek and H.-F. Hoffmann.
\newblock Machine learning of {B}ayesian networks using constraint programming.
\newblock In \emph{Principles and Practice of Constraint Programming}, volume
  9255 of \emph{Lecture Notes in Computer Science}, pages 429--445, 2015.

\bibitem[Wieck-Sosa et~al.(2026)Wieck-Sosa, Haddad, and
  Ramdas]{wiecksosa2025dynamic}
M.~Wieck-Sosa, M.~F.~C. Haddad, and A.~Ramdas.
\newblock The dynamic generalized covariance measure for conditional
  independence testing with nonstationary time series.
\newblock \emph{Journal of Business \& Economic Statistics}, 2026.
\newblock Advance online publication.

\bibitem[Wienöbst et~al.(2025)Wienöbst, Henckel, and
  Weichwald]{wienobst2025embracing}
M.~Wienöbst, L.~Henckel, and S.~Weichwald.
\newblock Embracing discrete search: A reasonable approach to causal structure
  learning.
\newblock \emph{arXiv preprint arXiv:2510.04970}, 2025.

\bibitem[Yamaguchi et~al.(2019)Yamaguchi, Kanno, Chen, and
  Iwasaki]{yamaguchi2019cold}
J.~Yamaguchi, Y.~Kanno, G.~Chen, and T.~Iwasaki.
\newblock Cold air mass analysis of the record-breaking cold surge event over
  {East Asia} in {January} 2016.
\newblock \emph{Journal of the Meteorological Society of Japan}, 97\penalty0
  (1):\penalty0 275--293, 2019.

\bibitem[Yang and Chen(2025)]{yang2025inexact}
Y.~Yang and R.~Chen.
\newblock {Inexact Column Generation for Bayesian Network Structure Learning
  via Difference-of-Submodular Optimization}.
\newblock \emph{arXiv preprint arXiv:2505.11089}, 2025.

\bibitem[Yuan and Malone(2013)]{yuan2013shortest}
C.~Yuan and B.~Malone.
\newblock Learning optimal {B}ayesian networks: A shortest path perspective.
\newblock \emph{Journal of Artificial Intelligence Research}, 48:\penalty0
  23--65, 2013.

\bibitem[Zhang(2008)]{zhang2008completeness}
J.~Zhang.
\newblock On the completeness of orientation rules for causal discovery in the
  presence of latent confounders and selection bias.
\newblock \emph{Artificial Intelligence}, 172\penalty0 (16--17):\penalty0
  1873--1896, 2008.

\end{thebibliography}

\newpage

\begin{center}
{\LARGE Exact Learning of Time Series Graphs via Integer Programming\par}
\vspace{1ex}{\Large Supplementary Material\par}
\end{center}
\vspace{2ex}

\appendix

The appendix is structured as follows.
Appendices~\ref{app:e1}--\ref{app:e3} give the details and additional results
of the three experiments of Section~\ref{sec:experiments}.
Appendix~\ref{app:e1} (robustness to test errors) also contains the
definitions, recovery measures and computational settings shared by all
experiments (Appendix~\ref{app:setup}). Appendix~\ref{app:e2} (finite-sample
recovery) describes the data-generating process and the tests, checks the
calibration of the tests and the finite-history approximation, compares with a full-conditioning Granger baseline, considers nonlinear dynamics with a nonparametric test, and reports the experiment with small conditioning sets (weak learning).
Appendix~\ref{app:e3} (stability on air-quality data) describes the data,
windows and stability measures, the choice of the sparsest optimum among tied
optima, the results for one subset and for 50 random subsets of processes, the
drift relative to the graph learned on the full series, and the use of
background knowledge. Appendix~\ref{app:size} counts the variables and
constraints of the integer program and their growth with the number of
processes. Appendix~\ref{app:proofs} states the integer-programming encoding
in full and proves its correctness (Theorems~\ref{thm:lvar}
and~\ref{thm:IP}), including the constraints that make the solution the
greatest element of its equivalence class, and shows robustness to errors in the decisions and consistency (Appendix~\ref{app:robust}). Appendix~\ref{app:cut} gives a second
integer-programming encoding of the same problem, the cut encoding, and proves
that it is exact. Appendix~\ref{app:deciding}
recalls how $\mu$-separation is decided, and Appendix~\ref{app:ar-example}
gives an example of how autocorrelation and persistence affect the tests.

\section{Robustness to Test Errors}\label{app:e1}
\subsection{Common definitions and computation}\label{app:setup}

\paragraph{Queries and evidence} For processes $V$, $d=|V|$, a query
$q=(i,j,Z)$ with $i\neq j$ and $Z\subseteq V\setminus\{i,j\}$ asks whether $j$ is $\mu$-separated from $i$ given $Z\cup\{j\}$, that is, the triple
$(i,j,C)\in\mathbb{T}_d$ with $C=Z\cup\{j\}$ (Section~\ref{sec:background}).
Endpoints are ordered, and the full collection of tests $\mathcal Q$ contains
all $d(d-1)2^{d-2}$ queries with $|Z|\le d-2$. Each query has a $p$-value $p_q$;
its separation label is $b_q=\mathbf{1}\{p_q>\alpha\}$. \muGLIP{} minimizes
$\sum_{q\in\mathcal Q}w_q\,|s_G(q)-b_q|$ over all $G\in\mathfrak G_d$, where $s_G(q)$ is
the separation indicator of $q$ in $G$, with constant weights $w_q=1$ unless
stated otherwise, as in GLIP \citep{kook2026exact}. \muFCI{}, the three-step
learning procedure of \citet{mogensen2018causal}, learns from the same labels,
and its graph is \muGLIP{}'s starting solution; the true graph is never used as
a start.

\paragraph{LPCMCI} In the experiments on time series we also run LPCMCI
\citep{gerhardus2020lpcmci}, a constraint-based method for autocorrelated time
series with latent processes. It learns a lagged window graph from its own
partial-correlation tests of single lags, with lagged links only (no contemporaneous links, $\tau_{\min}=1$), maximal lag
equal to the largest lag of the F-tests, the same $\alpha$ and a time limit of
300 seconds. Each link points forward in time, so its later end is an arrowhead;
undecided marks at the earlier end become tails, as in the construction of a
maximal ancestral graph from a PAG \citep{zhang2008completeness}, and bidirected
links stay bidirected. The window graph is collapsed over lags ($i\to j$ if
$i_{t-\tau}\to j_t$ for some $\tau$, likewise for $\leftrightarrow$) and
replaced by the greatest element of its equivalence class, the target used for
the other methods. The window graph has $d(\tau_{\max}+1)$ nodes, one per
process and lag $0,\dots,\tau_{\max}$ (33--55 nodes in the simulations with
$d=3,4,5$ and $\tau_{\max}=10$, and 32 on the air-quality data with $d=4$ and
$\tau_{\max}=7$). A run that reaches the time limit returns no graph; in the
simulations it is scored with the \muFCI{} graph of the same series, which is
\muGLIP{}'s starting solution, and on the air-quality data the window is
excluded from comparisons with LPCMCI.

\paragraph{Recovery measures}
Structural error is measured against the greatest element $\Gstar$ of the
true graph's equivalence class (the target that both learners estimate),
not against the generating graph, as
\[
\SHD(\widehat G,\Gstar)=\sum_{i\neq j}\bigl|\widehat
M_{1,ij}-M^\star_{1,ij}\bigr|
+\sum_{i<j}\bigl|\widehat M_{2,ij}-M^\star_{2,ij}\bigr|,
\]
where $M_1$ and $M_2$ are the directed and bidirected adjacency matrices; a
reversed edge counts twice and self-loops are not scored. The separation error
is the share of queries on which the learned graph and the true graph disagree,
$\SEP(\widehat G,\Gstar)=|\mathcal Q|^{-1}\sum_{q}|s_{\widehat G}(q)-s_{\Gstar}(q)|$, which is the same for every member of the true class.
A graph is recovered exactly if $\SHD=0$. Under weak learning, where the class need not have a greatest element and SHD is not defined, a graph is recovered exactly if its restricted SEP, the separation error on the tested queries only, is zero (Appendix~\ref{app:e2-weak}).

\paragraph{Paired analysis} Within a setting of a simulation design, each of
the 50 graphs is one independent unit with a single realization of the
experiment, and every method is applied to the same realization. We report
method means, the mean paired difference \muGLIP{} minus \muFCI{} with its Monte
Carlo standard error (standard deviation of the 50 paired differences divided by
$\sqrt{50}$), and the numbers of graphs on which \muGLIP{} is better, equal or
worse. The same 50 graphs are used for every corruption rate, regime and sample size, so differences between these settings are paired comparisons on the same graphs, not further independent replications.

\paragraph{Computation} \muGLIP{} is solved with Gurobi 14.0
\citep{gurobi} through its \textsf{R} interface, with four threads unless stated
otherwise, and with a time limit of
300 seconds per fit; the solver stops when it certifies optimality; a fit that reaches
the limit is kept with its best incumbent, which is never worse than the
\muFCI{} start, and its optimality gap is reported. With constant weights the
objective is integer, so a solution is certified optimal when its value equals
the rounded-up lower bound. With constant weights the optimum need
not be unique. Several equivalence classes can attain the same loss, and the
solver returns one of them. The cut encoding (Appendix~\ref{app:cut}) searches
differently, and comparing the classes that the two encodings return gives a lower bound on how often this happens. Among the fits
certified by both encodings, they returned different classes with the same loss
in 636 of 6,012 fits of the robustness experiment and in 179 of 3,593 fits of
the finite-sample experiment. The SEP of the two choices differs by 0.08 on
average in these fits, and the mean SEP over all fits of an experiment changes
by at most 0.001. In the simulations we report the solver's choice; on the
air-quality data, ties are broken by the sparsest optimum
(Appendix~\ref{app:e3-ties}).

\subsection{Design}

For each dimension $d\in\{3,4,5\}$ we draw 50 DMGs with directed-edge
probability $0.3$ for every ordered pair of distinct processes, once without
bidirected edges (fully observed) and once with bidirected-edge probability
$0.3$ for every unordered pair (partially observed); the two designs are
analyzed separately. The evidence for a query is its oracle answer in the true
graph, encoded as $p_q=1$ for a separation and $p_q=0$ for a dependence, so that
$b_q$ is the same for every $\alpha\in(0,1)$. These are binary labels, not
calibrated $p$-values, so evidence-strength weights carry no information, and
\muGLIP{} uses constant weights throughout.

\subsection{Corruption}

Each query receives a uniform random number $U_q$, fixed per graph. At rate
$r\in\{0,0.05,\dots,0.30\}$ a query's label is flipped if $U_q<r$ and the query
is eligible. Only separations are eligible for type I errors (a separation reported as a dependence, a spurious dependence), only dependences for type II errors (a
dependence reported as a separation, as from a test with low power), and all
queries for mixed errors. The same $U_q$ are used for every rate and regime, so
a query flipped at rate $r$ is also flipped at every larger rate; thus the set of flipped queries grows with $r$, and the comparison across rates is paired. Flips
are applied to individual ordered queries, so the corrupted labels need not be
consistent with any graph. Conversely, they can be exactly the separation
model of another graph; returning that graph is then correct for the tests
given, and its $\SEP$ against the true graph overstates the error. This happened in
3.4\% of the corrupted sets of tests with at least one flip (151 of 4,426), two
thirds of them with $d=3$, where the set has 12 tests, and mostly after a single
flip. \muGLIP{} and \muFCI{} returned the same graph in all of them, and
excluding them changes the mean $\SEP$ by at most 0.016. There is one corruption
realization per graph, giving $3\times2\times3\times7\times50 =6{,}300$
corrupted sets of tests, each given to both methods.

\subsection{Solver status}

All 6,300 fits have a final result. \muGLIP{} is certified optimal in 6,012 of
them; the other 288 are $d=5$ fits that reached the 300-second limit (median
relative gap 0.23), mostly with mixed errors and, for partially observed graphs,
type II errors at rates of 0.2 and above. Their results are the best incumbents
found, never worse in loss than the \muFCI{} start; a longer search could change
them. The cut encoding (Appendix~\ref{app:cut}) certifies all 288; the
incumbent was optimal in 166 of them. The certified optima have on average a
0.004 lower SEP and a 0.58 lower SHD, so the reported results are, if anything,
slightly conservative for \muGLIP{}.

\subsection{Additional results}

\begin{figure}[htbp]\centering
\includegraphics[max width=\linewidth]{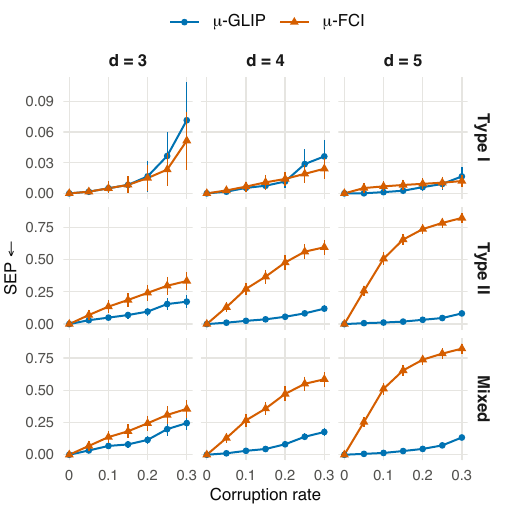}
\caption{Robustness to test errors, partially observed graphs (bidirected-edge probability 0.3): SEP
of \muGLIP{} and \muFCI{} against the corruption rate, by error type (rows) and
dimension (columns). Bars: $\pm1.96$ Monte Carlo standard errors over 50
graphs.}\label{fig:e1-sep-partial}
\end{figure}

\begin{figure}[htbp]\centering
\includegraphics[max width=\linewidth]{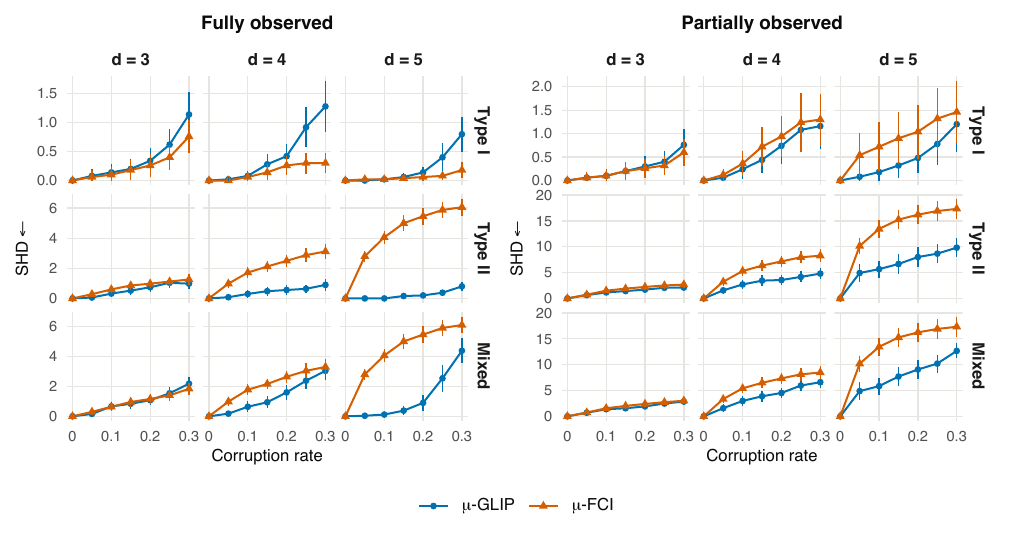}
\caption{Robustness to test errors: SHD to the greatest element of the true
class, for fully observed (left) and partially observed graphs (right),
by error type (rows) and dimension (columns); as in
Figure~\ref{fig:e1-sep-partial}.}\label{fig:e1-shd}
\end{figure}

Figures~\ref{fig:e1-sep-partial} and~\ref{fig:e1-shd} show the curves not shown
in the main text. In the partially observed design the pattern of
Figure~\ref{fig:e1-main} recurs. The methods are close under type I errors,
\muGLIP{} is much better under type II errors (SHD 9.8 against 17.3 at $d=5$,
$r=0.3$) and better under mixed errors. In most settings the SHD orders the
methods as the SEP does. The one setting where the methods are close under mixed
errors is $d=3$ with fully observed graphs; at $r=0.3$ the SEP is 0.272 against
0.288 (better on 14, equal on 24 and worse on 12 of the 50 graphs), while
\muGLIP{}'s SHD is higher (2.18 against 1.84).

\clearpage

\section{Finite-Sample Recovery}\label{app:e2}

\subsection{Data-generating process}

For each dimension $d$ we draw 50 DMGs with directed-edge probability $0.3$,
once without bidirected edges (fully observed) and once with bidirected-edge
probability $0.1$ (partially observed). Each bidirected edge is generated by a
latent process that affects both endpoints. On the graph augmented with these
latent processes, every edge, including each process's own lag, receives a
coefficient of magnitude uniform on $[0.2,0.8]$; own-lag coefficients are
positive and all others have a random sign. The coefficient matrix is then
scaled so that the VAR has spectral radius $0.95$, which makes the series
strongly persistent but stationary. For VAR($p$), $p=2,3,4$, each coefficient of
an observed process is divided by $p$ and used at every lag $1,\dots,p$, latent
processes keep their single lag, and the companion matrix is scaled to spectral
radius $0.95$. The coefficients of a graph are the same for all $p$ and $n$.
Innovations are standard normal, the initial state is drawn from the stationary
distribution, and the first 200 steps are discarded. We use
$n\in\{400,1600,6400\}$; one series per graph, shared by all methods. With
positive own lags the dominant eigenvalue is real and positive for about 80\% of
the graphs and complex otherwise, so some series show damped cycles.

Because all innovations have unit variance and the processes are strongly
persistent, variance accumulates along directed paths. A causal order exists
only for pairs $(i,j)$ in which $i$ is an ancestor of $j$ in the directed part
of the generating graph but not vice versa, that is, between different feedback
loops; pairs within a loop (57\% of all ancestor pairs) and pairs connected only
through latent processes have none, and 50 of the 300 graphs contain no ordered
pair. On the ordered pairs we computed, from the stationary covariance of each
process, varsortability and $R^2$-sortability
\citep{reisach2021varsort,reisach2023r2sort}, which measure the share of pairs in which the
cause has a smaller variance, or a smaller $R^2$ when regressed on the other
observed processes at the same time point, than its effect (0.5 means no
sortability). Varsortability is 0.84--0.96 in every setting (lag order, $d$ and
design; 0.87 pooled) and $R^2$-sortability 0.53--0.78 (0.72 pooled), lowest for
$d=3$.

\subsection{Tests and methods}

Each query is a linear-regression F-test of the ten lags of the source process
given the ten lags of the target and of the processes in $Z$, at $\alpha=0.01$.
Full learning uses all queries with $|Z|\le d-2$ for $d=3,4,5$. LPCMCI uses
$\tau_{\max}=10$ and a time limit of 300 seconds; runs that reach the limit are scored as in
Appendix~\ref{app:setup}, so all methods are compared on all 50 graphs. Weak learning uses the
queries with $|Z|\le1$ for $d=3,\dots,8$ (for $d=3$ this is the full set),
VAR(1) only, \muGLIP{} without maximality constraints, and is scored by the
separation error on these queries (restricted SEP); SHD is not defined there, as
the restricted model need not have a greatest element.

On the first ten graphs of each setting, the F-tests reject at most 3\% of the
separated queries. The share of missed dependences grows with the lag order at
$n=400$ (for $d=5$, fully observed: 0.18, 0.28, 0.38 and 0.46 for $p=1,\dots,4$)
and is at most 0.14 (fully observed) and 0.29 (partially observed) from $n=1600$
on.

\subsection{Calibration of the tests under persistence}\label{app:e2-calibration}

We chose the spectral radius $0.95$ because persistence affects the two kinds of
tests differently. The F-tests condition on ten lags of the target and of the
conditioning processes, whereas LPCMCI's partial-correlation test (the analytic
\texttt{ParCorr} test of tigramite) conditions on a few single lagged variables
and assumes independent observations. We computed both on the same series of the
fully observed VAR(1), $d=3,4$, all three $n$ and 50 graphs, for the
coefficients of an earlier design (all coefficients $0.2$, spectral radius
$0.2$--$0.56$) and for the present random coefficients scaled to spectral radius
$0.9$, $0.95$ and $0.99$. The partial-correlation tests are computed exactly as
in LPCMCI (same statistic, degrees of freedom and sample; the $p$-values agree
with tigramite's to $10^{-13}$), for all single lags $1,\dots,10$ and
conditioning sets of at most two lagged variables. Type I errors are evaluated
on exact nulls, queries whose population effect is zero, so the finite-history
approximation (Appendix~\ref{app:e2-history}) does not count as a test error.

\begin{figure}[htbp]\centering
\includegraphics[max width=\linewidth]{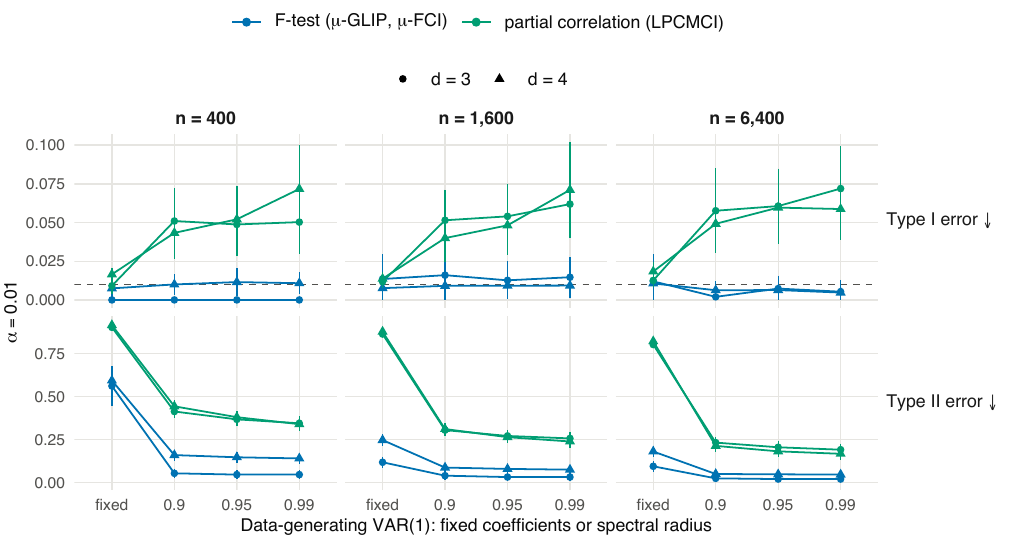}
\caption{Type I error on exact nulls (top; dashed: nominal level) and type II
error (bottom) at $\alpha=0.01$ of the F-tests used by \muGLIP{} and \muFCI{} and of
LPCMCI's partial-correlation test, fully observed VAR(1), against the
persistence of the data-generating process (fixed coefficients 0.2, or random
coefficients scaled to spectral radius 0.9, 0.95, 0.99), by series length.
Bars: $\pm1.96$ standard errors over 50 graphs.}\label{fig:pq-radius}
\end{figure}

Figure~\ref{fig:pq-radius} shows the result. The F-tests are calibrated in every
setting (type I error between 0 and 0.016 at $\alpha=0.01$). The
partial-correlation tests are calibrated for the weakly persistent series
(0.009--0.018) but reject 0.04--0.07 of the exact nulls at spectral radius
$0.9$--$0.99$, four to seven times the nominal level, without improvement for
larger $n$. This is what the example in Appendix~\ref{app:ar-example} predicts, since the asymptotic variance of the sample correlation of two independent AR(1)
processes with coefficients $\varphi_X,\varphi_Y$ is $(1+\varphi_X\varphi_Y)/(1-\varphi_X\varphi_Y)$ times that for independent
observations, so the inflation does not vanish with $n$ and grows with the
persistence. The F-tests include the lags of the target, which absorb this
autocorrelation. With independent-looking data, as in the earlier design, the
single-lag test is close to ideal; with persistent series it produces spurious
dependences. Both tests miss far fewer dependences in the persistent designs,
because their coefficients are larger.

\subsection{Finite-history approximation}\label{app:e2-history}

The target separations refer to the full past, whereas the tests condition on
ten lags. We computed, from the stationary covariance of each generating
process, the partial $R^2$ of every separated query when the regression
conditions on ten lags. Values above $10^{-4}$ occur for at most 1.2\% of the
separated queries (VAR(4); 0.1--0.2\% for VAR(1)), with a largest value of about
$0.01$; the share grows with the lag order $p$, as more of the dependence lies
beyond ten lags. This also occurs in the fully observed design, where under
strong persistence the processes outside the conditioning set act as latent
ones. At $n=6400$ an F-test can detect such a residual dependence, so a small
part of the apparent test errors at large $n$ reflects the finite history rather
than the test.

\subsection{Additional results}

\muGLIP{} is certified optimal in 897, 899, 900 and 897 of the 900 fits of the
VAR(1) to VAR(4) panels; the others reached the 300-second limit with a feasible
incumbent. LPCMCI finished 868, 718, 605 and 585 of its 900 runs; unlike in
weakly persistent data, its timeouts do not increase steadily with $n$, and for
VAR(3) and VAR(4) they are most frequent at $n=1600$. The median solver time of
\muGLIP{} is 0.01, 0.09 and 4.0 seconds for $d=3,4,5$ (90\% quantiles 0.01, 0.41
and 37 seconds); finished LPCMCI runs take a median of 1.0, 2.5 and 4.2 seconds
(90\% quantiles 10, 17 and 18 seconds). The times are not directly comparable, since those of \muGLIP{} exclude the F-tests and \muFCI{}, which are computed once and
shared by both DMG methods, whereas those of LPCMCI include its own tests.

\begin{figure}[htbp]\centering
\includegraphics[max width=\linewidth]{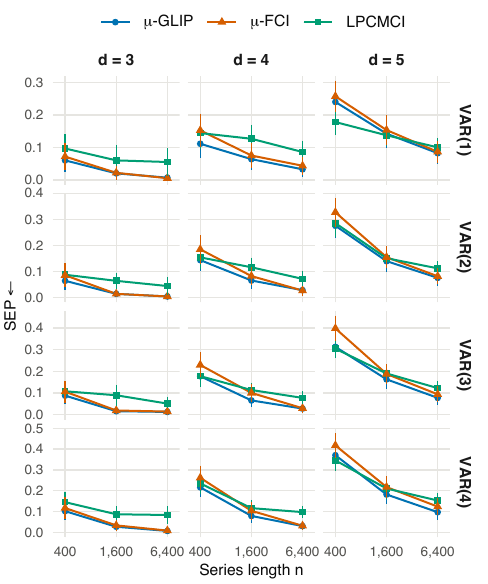}
\caption{Finite-sample recovery, partially observed graphs (bidirected-edge
probability 0.1): SEP, as in Figure~\ref{fig:e2-main}.}\label{fig:e2-sep-partial}
\end{figure}

\begin{figure}[htbp]\centering
\includegraphics[max width=\linewidth]{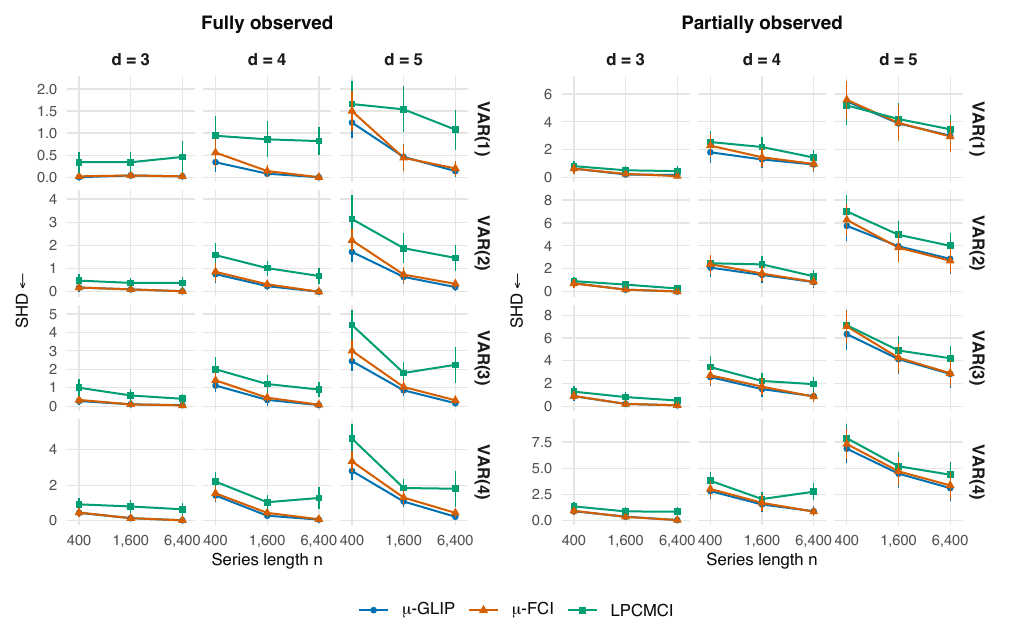}
\caption{Finite-sample recovery: SHD to the greatest element of the true
class, fully observed (left) and partially observed graphs (right),
by lag order (rows) and dimension (columns); LPCMCI timeouts scored as the
\muFCI{} graph.}\label{fig:e2-shd}
\end{figure}

\begin{figure}[htbp]\centering
\includegraphics[max width=\linewidth]{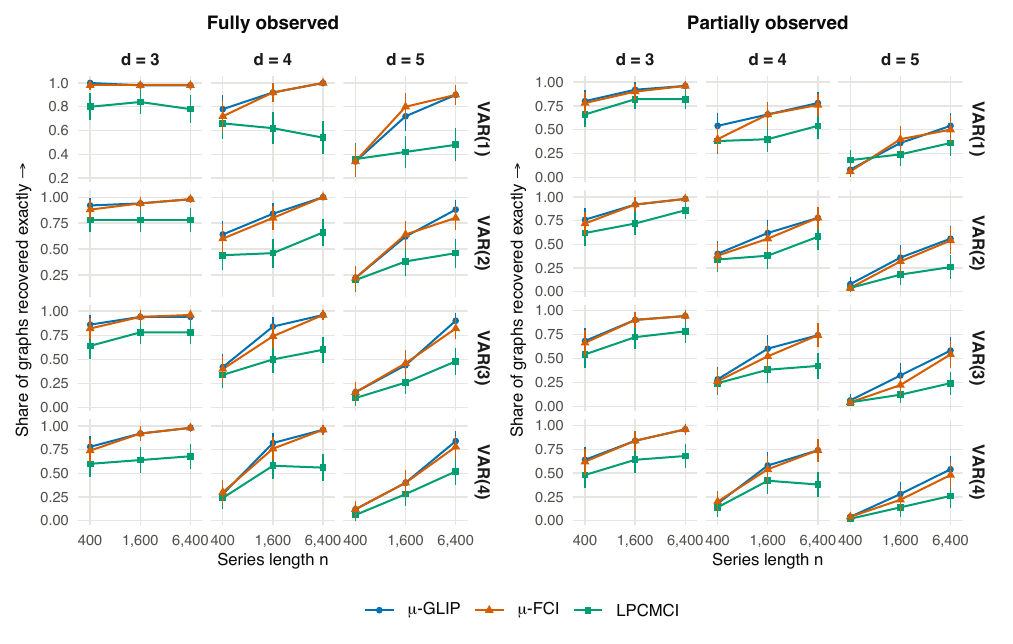}
\caption{Finite-sample recovery: share of graphs recovered exactly (learned
graph equal to the greatest element of the true class), fully observed
(left) and partially observed graphs (right), by lag order (rows) and
dimension (columns); higher is better. LPCMCI timeouts scored as the \muFCI{}
graph.}\label{fig:e2-exact}
\end{figure}

Figure~\ref{fig:e2-sep-partial} shows the SEP for partially observed graphs.
Errors are larger than in the fully observed design (Figure~\ref{fig:e2-main}),
and all methods improve with $n$; at $n=6400$ \muGLIP{}'s SEP is 0.003--0.097
against 0.043--0.153 for LPCMCI. At $n=400$ LPCMCI is closest to \muGLIP{} and
has the lowest SEP in three settings with $d=5$ (and in one more at
$n=1600$). In SHD to the greatest element of
the true class (Figure~\ref{fig:e2-shd}), \muGLIP{} is lower than \muFCI{}
in 46 of the 72 settings and higher in 10, by at most 0.16 edges and mostly in
the partially observed design; it is lower than LPCMCI in 71 settings. For
$d=5$, fully observed, at $n=6400$ \muGLIP{}'s SHD is 0.14--0.22 against
0.20--0.44 for \muFCI{} and 1.08--2.24 for LPCMCI. \muGLIP{} recovers the graph
exactly (Figure~\ref{fig:e2-exact}) at least as often as \muFCI{} in 65 of the
72 settings, and for $d=5$, fully observed, at $n=6400$ in 84--90\% of the
graphs (LPCMCI 46--52\%).

\subsection{A full-conditioning Granger baseline}\label{app:e2-granger}

A common alternative to learning a DMG is to test each ordered pair once,
given the pasts of all other processes, and to draw $i\to j$ if the test rejects
\citep{eichler2007granger,eichler2012graphical}. Without latent processes this
Granger graph estimates the directed edges of the true graph.
With latent processes it is not consistent in general
(Corollary~\ref{cor:granger}), although it can do well in some settings. It has no
bidirected edges and thus assumes causal sufficiency, which \muGLIP{} and
\muFCI{} do not. For scoring, the Granger graph is replaced by the greatest
element of its class, which may contain bidirected edges, like the graphs of \muGLIP{} and \muFCI{}, so SHD
compares greatest elements throughout. We computed it from the same F-tests at $\alpha=0.01$, the
queries with $C=V\setminus\{i\}$, for the VAR(1) panel and, to stress causal
insufficiency, for a VAR(1) panel with denser latent processes
(bidirected-edge probability 0.3, otherwise the same design), and for
graphs with one large district introduced below
(Table~\ref{tab:e2-granger}).

With $n=400$ the Granger graph has a lower SEP than \muGLIP{} with constant weights and \muFCI{} in all nine settings (tied with \muGLIP{} at zero in one), for instance 0.031 against 0.095 for \muGLIP{} and 0.108
for \muFCI{} with $d=5$ and fully observed graphs, and 0.293 against 0.370 and
0.408 with $d=5$ in the denser latent design. With more data the picture
changes. With $n=6400$ its SEP is higher than \muGLIP{}'s in six of the nine
settings, since each of its $d(d-1)$ tests can add a spurious edge, and its SHD
is the highest of the three methods in six of them. Since its tests ignore
latent processes, its structural error does not vanish. With the oracle decisions in place of the
tests, the Granger graph differs from the true class in 54\% of the graphs with
$d=5$ in the denser latent design, with an SHD of 3.9 to the greatest element.
\muGLIP{} and \muFCI{} are consistent for the true class (Corollary~\ref{cor:consistency} and \citealp{mogensen2018causal}); the Granger graph is not. Its SEP
stays low nevertheless, 0.024 with oracle decisions, because the oracle Granger graph contains every directed edge of the greatest element and has a separation model different from that of the true class only because of extra edges $i\to j$ such that $i$ has an edge into the district of $j$ and $j$ is $\mu$-separated from $i$ given some conditioning set (Proposition~\ref{prop:granger} and Corollary~\ref{cor:granger} below); this uses that every $\mu$-connection of the true graph is also one of the Granger graph, which the proof of Corollary~\ref{cor:granger}(b) shows without using the assumption of~(b). In these designs such edges change few separations (SEP of the oracle Granger graph at most 0.024, column ``Granger Oracle'' of Table~\ref{tab:e2-granger}).

The advantage at small $n$ comes from the tests. With $d=5$, $n=400$ and
fully observed graphs, the F-tests miss 3.6\% of the dependences when they
condition on all other processes, but 21--26\% with smaller conditioning sets,
where the dependence runs through processes outside the conditioning set.
This is not because tests with small conditioning sets are less powerful
as such. For a direct edge $i\to j$, the tests miss about 4\% of the dependences
for every size of the conditioning set, and the population partial $R^2$ of the
lags of $i$, computed from the stationary covariance, predicts the observed miss
rates closely. The difference lies in which queries are dependent. Given all
other processes, every dependence in a fully observed graph comes from a direct
edge, with a median partial $R^2$ of 0.24. With smaller conditioning sets,
30--54\% of the dependences are indirect, with a median partial $R^2$ between
0.02 and 0.07, and 36--61\% of these are missed.
\muGLIP{} weighs all 160 queries equally, so the less powerful tests dominate its
loss, whereas the Granger graph uses only the 20 most powerful ones. The
encoding allows other weights $w_q$, and we refitted \muGLIP{} with the weights
$w_q=-\log_2 p_q+0.1$ (column ``log'' in Table~\ref{tab:e2-granger}, three threads), which give
clearly rejected tests more weight than tests close to the threshold. With $d=5$
this lowers \muGLIP{}'s SEP in all nine settings and below that of the Granger
graph in six of them, for instance from 0.260 to 0.179 against 0.192 with
$n=1600$ in the denser latent design. With $d\le4$, however, the log weights
increase SEP in 11 of the 18 settings and SHD in 17 of them. Weights that
reflect the power of a test, for instance increasing with the size of the
conditioning set, are a natural refinement, which we leave for future work.
All but one of the 1,350 refits were certified optimal within 300 seconds.

\begin{table}[htbp]\centering\small
\begin{adjustbox}{max width=\linewidth}
\begin{tabular}{lrrrrrrrrrrr}
\toprule
 & & & \multicolumn{5}{c}{SEP $\downarrow$} & \multicolumn{4}{c}{SHD $\downarrow$} \\
\cmidrule(lr){4-8}\cmidrule(lr){9-12}
Design & $d$ & $n$ & \muGLIP{} & log & \muFCI{} & Granger & Granger Oracle & \muGLIP{} & log & \muFCI{} & Granger \\
\midrule
\multirow{9}{*}{random, fully} & 3 & 400 & \textbf{0.000} & \textbf{0.000} & 0.007 & \textbf{0.000} & 0.000 & \textbf{0.00} & \textbf{0.00} & 0.02 & \textbf{0.00} \\
 & 3 & 1,600 & \textbf{0.003} & 0.030 & \textbf{0.003} & 0.015 & 0.000 & \textbf{0.04} & 0.26 & \textbf{0.04} & 0.10 \\
 & 3 & 6,400 & \textbf{0.003} & 0.008 & \textbf{0.003} & 0.013 & 0.000 & \textbf{0.02} & 0.04 & \textbf{0.02} & 0.06 \\
 & 4 & 400 & 0.032 & 0.037 & 0.048 & \textbf{0.015} & 0.000 & 0.34 & 0.76 & 0.56 & \textbf{0.24} \\
 & 4 & 1,600 & 0.009 & 0.025 & 0.009 & \textbf{0.007} & 0.000 & \textbf{0.08} & 0.42 & 0.14 & \textbf{0.08} \\
 & 4 & 6,400 & \textbf{0.000} & 0.010 & \textbf{0.000} & 0.005 & 0.000 & \textbf{0.00} & 0.24 & \textbf{0.00} & 0.06 \\
 & 5 & 400 & 0.095 & 0.058 & 0.108 & \textbf{0.031} & 0.000 & 1.24 & 1.80 & 1.50 & \textbf{0.44} \\
 & 5 & 1,600 & 0.030 & 0.020 & 0.030 & \textbf{0.007} & 0.000 & 0.46 & 0.44 & 0.44 & \textbf{0.08} \\
 & 5 & 6,400 & 0.006 & \textbf{0.004} & 0.015 & 0.018 & 0.000 & 0.14 & \textbf{0.08} & 0.20 & 0.14 \\
\midrule
\multirow{9}{*}{random, 0.1} & 3 & 400 & 0.060 & 0.058 & 0.072 & \textbf{0.057} & 0.002 & 0.62 & 0.68 & 0.62 & \textbf{0.60} \\
 & 3 & 1,600 & \textbf{0.020} & 0.037 & 0.022 & 0.022 & 0.002 & \textbf{0.20} & 0.38 & 0.24 & \textbf{0.20} \\
 & 3 & 6,400 & 0.007 & 0.010 & \textbf{0.005} & 0.012 & 0.002 & 0.16 & 0.20 & \textbf{0.08} & \textbf{0.08} \\
 & 4 & 400 & 0.111 & 0.100 & 0.152 & \textbf{0.090} & 0.008 & \textbf{1.80} & 2.20 & 2.28 & \textbf{1.80} \\
 & 4 & 1,600 & \textbf{0.064} & 0.080 & 0.075 & 0.068 & 0.008 & \textbf{1.28} & 1.90 & 1.44 & 1.52 \\
 & 4 & 6,400 & \textbf{0.033} & 0.043 & 0.043 & 0.038 & 0.008 & \textbf{0.92} & 1.24 & 0.96 & 1.14 \\
 & 5 & 400 & 0.240 & \textbf{0.169} & 0.258 & 0.184 & 0.014 & 5.48 & 5.14 & 5.58 & \textbf{4.78} \\
 & 5 & 1,600 & 0.142 & \textbf{0.110} & 0.153 & 0.121 & 0.014 & 3.88 & 4.00 & 3.92 & \textbf{3.76} \\
 & 5 & 6,400 & 0.082 & \textbf{0.052} & 0.086 & 0.066 & 0.014 & 3.00 & \textbf{2.88} & 2.94 & 3.32 \\
\midrule
\multirow{9}{*}{random, 0.3} & 3 & 400 & 0.155 & 0.148 & 0.170 & \textbf{0.145} & 0.015 & \textbf{1.90} & 1.94 & 1.92 & 1.92 \\
 & 3 & 1,600 & \textbf{0.092} & 0.107 & 0.103 & 0.098 & 0.015 & 1.46 & 1.60 & 1.46 & \textbf{1.36} \\
 & 3 & 6,400 & \textbf{0.047} & 0.048 & 0.058 & 0.050 & 0.015 & 0.84 & 0.98 & \textbf{0.82} & 0.92 \\
 & 4 & 400 & 0.278 & 0.253 & 0.328 & \textbf{0.240} & 0.019 & 5.02 & 5.66 & 5.48 & \textbf{4.90} \\
 & 4 & 1,600 & 0.173 & 0.170 & 0.197 & \textbf{0.160} & 0.019 & \textbf{3.94} & 4.86 & 4.08 & 4.06 \\
 & 4 & 6,400 & 0.118 & 0.105 & 0.142 & \textbf{0.101} & 0.019 & 3.08 & 3.62 & 2.98 & \textbf{2.96} \\
 & 5 & 400 & 0.370 & 0.294 & 0.407 & \textbf{0.293} & 0.024 & 10.42 & 9.88 & 10.60 & \textbf{9.78} \\
 & 5 & 1,600 & 0.260 & \textbf{0.179} & 0.292 & 0.192 & 0.024 & 9.22 & \textbf{8.34} & 9.00 & 8.52 \\
 & 5 & 6,400 & 0.142 & \textbf{0.106} & 0.203 & 0.110 & 0.024 & \textbf{6.76} & 7.08 & 7.16 & 7.26 \\
\midrule
\multirow{12}{*}{district, $s=3$} & 3 & 400 & 0.587 & \textbf{0.538} & 0.627 & 0.560 & 0.115 & \textbf{4.26} & \textbf{4.26} & 4.30 & 4.40 \\
 & 3 & 1,600 & 0.387 & \textbf{0.352} & 0.483 & 0.375 & 0.115 & \textbf{3.26} & 3.94 & 3.62 & 4.42 \\
 & 3 & 6,400 & \textbf{0.193} & 0.197 & 0.268 & 0.255 & 0.115 & \textbf{1.86} & 3.06 & 2.26 & 4.26 \\
 & 3 & 25,600 & \textbf{0.038} & 0.067 & 0.050 & 0.150 & 0.115 & 0.82 & 1.34 & \textbf{0.76} & 3.90 \\
 & 4 & 400 & 0.356 & \textbf{0.349} & 0.378 & 0.353 & 0.078 & 4.52 & 5.16 & \textbf{4.50} & 4.70 \\
 & 4 & 1,600 & 0.223 & \textbf{0.219} & 0.277 & 0.223 & 0.078 & \textbf{3.40} & 4.30 & 3.70 & 4.24 \\
 & 4 & 6,400 & 0.124 & \textbf{0.123} & 0.142 & 0.159 & 0.078 & 2.20 & 2.78 & \textbf{2.12} & 4.30 \\
 & 4 & 25,600 & \textbf{0.046} & 0.059 & 0.080 & 0.117 & 0.078 & \textbf{0.98} & 1.66 & 1.32 & 4.70 \\
 & 5 & 400 & 0.325 & \textbf{0.254} & 0.342 & 0.276 & 0.058 & 5.22 & 5.30 & 5.16 & \textbf{4.92} \\
 & 5 & 1,600 & 0.202 & \textbf{0.172} & 0.226 & 0.180 & 0.058 & 3.96 & 4.76 & \textbf{3.88} & 5.10 \\
 & 5 & 6,400 & 0.111 & \textbf{0.093} & 0.148 & 0.128 & 0.058 & \textbf{2.58} & 3.56 & 2.86 & 5.30 \\
 & 5 & 25,600 & \textbf{0.041} & 0.044 & 0.061 & 0.087 & 0.058 & \textbf{1.12} & 2.00 & 1.70 & 5.02 \\
\midrule
\multirow{8}{*}{district, $s=d$} & 4 & 400 & 0.588 & \textbf{0.526} & 0.601 & 0.538 & 0.159 & \textbf{6.42} & 6.54 & \textbf{6.42} & 6.70 \\
 & 4 & 1,600 & 0.416 & \textbf{0.314} & 0.452 & 0.357 & 0.159 & \textbf{5.56} & 6.54 & 5.80 & 7.38 \\
 & 4 & 6,400 & \textbf{0.187} & 0.190 & 0.274 & 0.259 & 0.159 & \textbf{3.32} & 5.52 & 4.32 & 8.36 \\
 & 4 & 25,600 & \textbf{0.037} & 0.070 & 0.110 & 0.192 & 0.159 & \textbf{1.08} & 3.04 & 2.26 & 8.78 \\
 & 5 & 400 & 0.608 & \textbf{0.532} & 0.643 & 0.560 & 0.151 & \textbf{9.92} & 10.32 & 10.10 & 10.42 \\
 & 5 & 1,600 & 0.455 & \textbf{0.360} & 0.545 & 0.415 & 0.151 & \textbf{9.18} & 9.96 & 9.48 & 11.10 \\
 & 5 & 6,400 & 0.296 & \textbf{0.235} & 0.365 & 0.300 & 0.151 & \textbf{7.92} & 9.22 & 8.36 & 12.50 \\
 & 5 & 25,600 & 0.151 & \textbf{0.113} & 0.211 & 0.213 & 0.151 & \textbf{5.42} & 7.32 & 6.52 & 13.84 \\
\bottomrule
\end{tabular}
\end{adjustbox}
\caption{Full-conditioning Granger baseline on VAR(1) panels (spectral
radius 0.95): mean SEP and SHD over 50 graphs of \muGLIP{} with constant
weights, \muGLIP{} with log weights (log), \muFCI{} and the
Granger graph, which tests each pair given all other processes, has no
bidirected edges and is scored by the greatest element of its class, for random graphs that are fully observed or have
bidirected-edge probability 0.1 or 0.3, and for graphs with one district of $s$
processes and directed-edge probability 0.15 (district). The column ``Granger Oracle'' gives
the SEP of the Granger graph with oracle decisions. Best values per row and measure in bold.
}\label{tab:e2-granger}
\end{table}

\paragraph{When the Granger graph is wrong} The full-conditioning queries
have a simple graphical characterization. The district of a process $j$ is
the set of processes joined to $j$ by a path of bidirected edges, including $j$
itself. We call the DMG with all loops and a directed edge $i\to j$ for every $i\ne j$ such that $i$ is $\mu$-connected to $j$ given $V\setminus\{i\}$ the \emph{Granger graph} of $G$. It is the graph that the full-conditioning tests estimate.

\begin{proposition}\label{prop:granger}
Let $G$ be a DMG on $V$ and $i\ne j$. Then $i$ is $\mu$-connected to $j$
given $V\setminus\{i\}$ if and only if $G$ has an edge $i\to k$ or
$i\leftrightarrow k$ for some $k$ in the district of $j$.
\end{proposition}

\begin{proof}
Let $C=V\setminus\{i\}$. Suppose $G$ has such an edge, and take a path of
bidirected edges from $k$ to $j$. If the path visits $i$, replace $k$ by the
process that follows the last visit of $i$, which is joined to $i$ by a
bidirected edge. The walk that starts with the edge from $i$ to $k$ and then
follows the path has an arrowhead on both sides of every inner node, so every
inner node is a collider and lies in $C$. Since $i\notin C$ and the last edge has
an arrowhead at $j$, the walk is $\mu$-connecting given $C$. Conversely, take a
$\mu$-connecting walk from $i$ to $j$ given $C$. Its part after the last visit
of $i$ is again $\mu$-connecting given $C$, and all its inner nodes lie in $C$.
Since noncolliders must lie outside $C$, every inner node is a collider. Hence
the edges between inner nodes are bidirected. By
the definition of a $\mu$-connecting walk, the last edge has an arrowhead at $j$;
it also has one at the last inner node, which is a collider, so it is bidirected
as well. Finally, the first
edge has an arrowhead at the first inner node $k$, which therefore lies in the
district of $j$. A walk without inner nodes is an edge between $i$ and $j$ with an
arrowhead at $j$, that is, $i\to j$ or
$i\leftrightarrow j$.
\end{proof}

By Proposition~\ref{prop:granger}, the Granger graph has the edge $i\to j$
exactly when $i$ has an edge into the district of $j$.

\begin{corollary}\label{cor:granger}
Let $G$ be a DMG with all loops and let $N$ be the greatest element of its
Markov equivalence class. (a) If $G$ has no bidirected edges other than the
loops, its Granger graph equals $G$. (b) The Granger graph of $G$ is Markov
equivalent to $G$ if and only if each of its directed edges is an edge of $N$.
\end{corollary}

\begin{proof}
Write $H$ for the Granger graph of $G$. For (a), every district is a
single process, so by Proposition~\ref{prop:granger} $H$ has the edge $i\to j$
exactly when $G$ has it. For (b), suppose first that $H$ is Markov equivalent to
$G$. Then $H$ is a member of the class of $G$ and hence a subgraph of $N$.
Conversely, suppose that every directed edge of $H$ is an edge of $N$. Since $N$
has all loops, $H$ is a subgraph of $N$, so every $\mu$-connection in $H$ is one
in $N$. For the reverse inclusion, note that $N$ and $G$ have the same answers to
the full-conditioning queries, so $H$ is also the Granger graph of $N$. By
Proposition~\ref{prop:granger} applied to $N$, if $u$ has an edge into the
district of $b$ in $N$, then $H$, and hence $N$, contains $u\to b$. Take a
$\mu$-connecting walk from $i$ to $j$ given $C$ in $N$ whose colliders all lie
in $C$ (Lemma~\ref{lem:mu-muc}), and cut it at its endpoints and at its
noncolliders. Each piece runs from a cut point $u$ to the next cut point $w$
through colliders $c_1,\dots,c_r$. Two consecutive colliders are joined by a
bidirected edge, so $c_1,\dots,c_r$ lie in one district, and the edge from $u$
has an arrowhead at $c_1$. We replace each piece by edges of $H$. If $r=0$ and
the edge is $u\leftrightarrow w$, we take $u\to w$, and other pieces with $r=0$
stay unchanged. If $r\ge1$ and the last edge has an arrowhead at $w$, it is
$c_r\leftrightarrow w$, so $w$ lies in the same district, and we take $u\to w$.
Otherwise the last edge is $w\to c_r$, and we take $u\to c_r\leftarrow w$. By the
remark above, every new edge is an edge of $H$. Marks change only at the first
cut point $u$ of a piece, from an arrowhead to a tail, so every cut point remains
a noncollider or an endpoint. The only colliders of the new walk are some of the
$c_r$, which lie in $C$, the walk starts at $i\notin C$, and its last edge still
has an arrowhead at $j$. It is therefore a $\mu$-connecting walk from $i$ to $j$
given $C$ in $H$. Hence $H$ and $N$, and therefore $H$ and $G$, have the same
$\mu$-separations.
\end{proof}

Since the test decisions converge to the oracle decisions as $n$ grows,
part (a) is why the Granger graph is consistent without latent processes. With
latent processes it can be wrong. If some $i$ has an edge into the district of $j$ and $j$ is $\mu$-separated from $i$ given some $C$ with $i\notin C$, then $N$ lacks $i\to j$, since
this edge would connect $i$ to $j$ given every conditioning set, and by part (b)
the Granger graph is not in the true class. The simplest case is $i\to
k\leftrightarrow j$ without further edges among $i$, $k$ and $j$, where $j$ is $\mu$-separated from $i$ given $\{j\}$ and conditioning on $k$ opens the
collider. The Granger graph then does not converge to the true class, whereas
\muGLIP{} and \muFCI{} do (Corollary~\ref{cor:consistency} and \citealp{mogensen2018causal}).

\paragraph{Graphs with one large district} Such errors need bidirected
edges that join several processes and few directed edges, since otherwise the
greatest element of the true class contains $i\to j$ already. In the random
designs they change few separations. There the oracle Granger graph is wrong in up to 54\% of the graphs but has an SEP of at most 0.024 (column ``Granger Oracle''
in Table~\ref{tab:e2-granger}), so its inconsistency hardly shows. We therefore
also simulated graphs with this structure. Each ordered pair of the $d$
processes has a directed edge with probability 0.15, and a path of bidirected
edges runs through $s$ randomly chosen processes, so that one district contains
$s$ processes and the data-generating process has $s-1$ latent processes.
Coefficients, spectral radius, tests and solver settings are those of the
VAR(1) panel, with $n$ up to 25,600 and 50 graphs per setting (rows
``district''). With oracle decisions the Granger graph differs from the true
class in 78--94\% of these graphs, with an SEP between 0.058 and 0.159. With
$n=25{,}600$ and $s\le4$, \muGLIP{} with constant weights has an SEP of at most
0.046, against 0.087 to 0.192 for the Granger graph, and a lower SEP in 34 to 43
of the 50 graphs. With $d=s=5$ the log weights give 0.113 against 0.213. In this
setting the SHD of the Granger graph grows with $n$, from 10.4 to 13.8, as its
tests detect more of the spurious dependences, whereas that of \muGLIP{} falls
from 9.9 to 5.4. With the log weights, \muGLIP{}'s SEP is below that of the
Granger graph in all 20 district settings, including $n=400$, and with constant
weights in all ten with $n\ge6400$. Of the 2,000 fits, 1,989 were certified
optimal within 300 seconds. The Granger graph thus does well when its errors
are rare or weak, as in the random designs with comparatively many directed
edges and few, small districts, but not in general.

\subsection{Nonlinear dynamics and a nonparametric test}\label{app:e2-gcm}

The encoding uses only the test decisions, so any test of Granger
noncausality can be used. We illustrate this with a nonlinear VAR(1) on the
latent-augmented graph,
$X_{j,t}=0.5X_{j,t-1}+\sum_k\beta_{kj}\tanh(2X_{k,t-1})+\varepsilon_{j,t}$ for
the observed processes and $L_t=0.9L_{t-1}+\varepsilon_t$ for the latent ones,
with $|\beta_{kj}|\sim U[0.5,1]$, random signs and standard normal noise. Since the own-lag coefficient is 0.5, the link is bounded and the noise is Gaussian, the joint process of observed and latent processes satisfies a geometric drift condition and has a unique stationary distribution \citep{meyn2009markov}; we discard a burn-in of 200 steps. For $d\in\{3,4\}$,
$n\in\{1000,4000\}$ and the two designs (no bidirected edges, or
bidirected-edge probability 0.1) we draw 50 graphs with the seeds of
Section~\ref{sec:e2}. Each query is tested with the generalized covariance
measure (GCM) test with random-forest regressions on five lags
\citep{shah2020hardness,wiecksosa2025dynamic,shi2026conditional} and, for
comparison, with the F-test on the same lags, both at $\alpha=0.01$. \muGLIP{}
(all fits certified optimal, one thread and 60 seconds per fit) and \muFCI{} use the same decisions.

The GCM test targets the expected conditional covariance and thus detects
monotone effects such as $\tanh$. For a symmetric link such as $\sin(2x)$, which
we tried first, this covariance is close to zero and the test has almost no
power. Table~\ref{tab:e2-gcm} shows that the GCM test is approximately
calibrated (type~I error 0.006--0.022), whereas the misspecified F-test rejects
too often at $n=4000$ (0.016--0.047). With the GCM decisions, \muGLIP{} has a
lower SEP than \muFCI{} in five of the eight settings, the same in two (both
exact) and a higher one in one (0.005 against 0.002, fully observed, $d=4$,
$n=4000$). The advantage is largest with latent processes and $d=4$ (0.083
against 0.125 at $n=1000$ and 0.020 against 0.037 at $n=4000$). The joint fit
thus helps with a nonparametric test as it does with F-tests. The GCM test with
random forests is slower; the tests of one series took 21\,s in the median and
at most 2\,min.

\begin{table}[htbp]\centering\small
\begin{adjustbox}{max width=\linewidth}
\begin{tabular}{lrrrrrrrrrr}
\toprule
 & & & \multicolumn{4}{c}{GCM test} & \multicolumn{4}{c}{F-test} \\
\cmidrule(lr){4-7}\cmidrule(lr){8-11}
 & & & \multicolumn{2}{c}{Error rate $\downarrow$} & \multicolumn{2}{c}{SEP $\downarrow$} & \multicolumn{2}{c}{Error rate $\downarrow$} & \multicolumn{2}{c}{SEP $\downarrow$} \\
\cmidrule(lr){4-5}\cmidrule(lr){6-7}\cmidrule(lr){8-9}\cmidrule(lr){10-11}
Design & $d$ & $n$ & I & II & \muGLIP{} & \muFCI{} & I & II & \muGLIP{} & \muFCI{} \\
\midrule
\multirow{4}{*}{fully} & 3 & 1,000 & 0.016 & 0.031 & \textbf{0.003} & 0.010 & 0.016 & 0.035 & 0.005 & 0.005 \\
 & 3 & 4,000 & 0.006 & 0.003 & 0.000 & 0.000 & 0.016 & 0.000 & 0.002 & 0.002 \\
 & 4 & 1,000 & 0.008 & 0.084 & \textbf{0.011} & 0.018 & 0.008 & 0.091 & 0.023 & \textbf{0.017} \\
 & 4 & 4,000 & 0.008 & 0.040 & 0.005 & \textbf{0.002} & 0.022 & 0.027 & 0.007 & 0.007 \\
\midrule
\multirow{4}{*}{partially} & 3 & 1,000 & 0.015 & 0.073 & \textbf{0.028} & 0.043 & 0.015 & 0.059 & \textbf{0.022} & 0.025 \\
 & 3 & 4,000 & 0.007 & 0.008 & 0.000 & 0.000 & 0.026 & 0.005 & 0.013 & 0.013 \\
 & 4 & 1,000 & 0.008 & 0.165 & \textbf{0.083} & 0.125 & 0.011 & 0.169 & \textbf{0.084} & 0.108 \\
 & 4 & 4,000 & 0.022 & 0.076 & \textbf{0.020} & 0.037 & 0.047 & 0.053 & \textbf{0.014} & 0.030 \\
\bottomrule
\end{tabular}
\end{adjustbox}
\caption{Nonlinear VAR(1) with link $\tanh(2x)$: mean type~I and type~II
error rates of the tests (over the graphs on which they are defined) and SEP of
\muGLIP{} and \muFCI{} given the decisions of the GCM test and of the F-test,
over 50 graphs. The better SEP of the two methods per test in bold.}\label{tab:e2-gcm}
\end{table}

\subsection{Weak learning}\label{app:e2-weak}

With tests restricted to $|Z|\le1$, both methods see the same $d(d-1)^2$ tests;
\muGLIP{} starts from the graph of \muFCI{} and is fitted without maximality
constraints. Data and graphs are those of the VAR(1) panel, extended to
$d=3,\dots,8$; for $d=3$ the restricted set is the full set of tests. \muGLIP{}
is certified optimal in all fits for $d=3,4$ and in 236, 34, 13 and 5 of the 300
fits for $d=5,\dots,8$; the others reached the 300-second limit with a feasible
incumbent. These are not stuck at the start. For $d\ge6$, 735 of the 848
uncertified fits have a lower loss than the \muFCI{} graph they start from, and
their mean loss is 38\%, 31\% and 21\% lower for $d=6,7,8$. The cut encoding
certifies most of them for $d=6$ and continues to improve on \muFCI{} for
$d\le12$ (Appendix~\ref{app:cut}).

\begin{figure}[t]
\centering
\begin{tikzpicture}[>=stealth, node distance=1.6cm, every node/.style={circle, draw, minimum size=6mm, inner sep=0pt}]
\node (n1) at (0,2) {1};
\node (n2) at (3,2) {2};
\node (n3) at (0,0) {3};
\node (n4) at (3,0) {4};
\draw[->] (n1) -- (n3);
\draw[->] (n4) -- (n3);
\draw[<->] (n1) -- (n4);
\draw[<->] (n2) -- (n4);
\draw[->, dashed] (n1) to[bend left=40] (n4);
\draw[->, dashed] (n2) to[bend left=45] (n4);
\draw[<->, dashed] (n2) -- (n3);
\end{tikzpicture}
\caption{The graph $G$ of Example~\ref{ex:weak-greatest} (solid edges, loops omitted) and the three edges that can each be added alone without changing the answers to the queries with $|Z|\le1$ (dashed).}\label{fig:weak-greatest}
\end{figure}
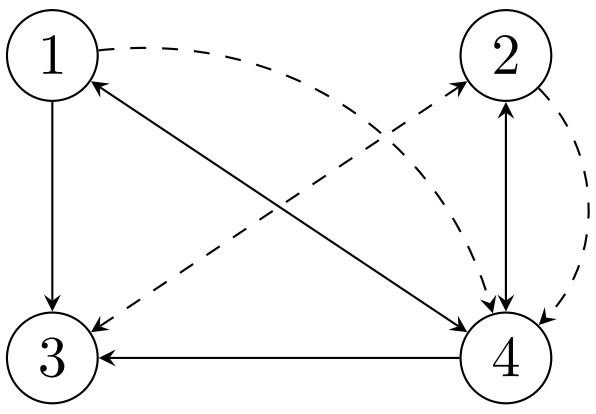

The maximality constraints are omitted because the restricted class need
not have a greatest element, as the following example shows.
\begin{example}[No greatest element under weak learning]\label{ex:weak-greatest}
Let $d=4$ and let $\mathcal Q$ consist of the 36 queries with $|Z|\le1$. Let $G$ (Figure~\ref{fig:weak-greatest}) have all loops, the directed edges $1\to3$ and $4\to3$, and the bidirected
edges $1\leftrightarrow4$ and $2\leftrightarrow4$. Adding any one of the edges
$1\to4$, $2\to4$ and $2\leftrightarrow3$ to $G$ leaves the answers to all 36
queries unchanged, so each of the three supergraphs lies in the restricted class
of $G$, and a greatest element of this class would contain all three edges. With
both $2\leftrightarrow3$ and $2\to4$ added, however, the walk
$3\leftrightarrow2\to4$ is $\mu$-connecting from $3$ to $4$ given $\{1,4\}$,
since its noncollider $2$ is not in the conditioning set and it ends with an
arrowhead at $4$. Extended by $4\leftrightarrow1$, with the collider $4$ in the
conditioning set, it connects $3$ to $1$ given $\{1,4\}$. Both queries have
$|Z|=1$ and are separations in $G$. A $\mu$-connecting walk remains
$\mu$-connecting in every supergraph, so every graph containing the three edges
answers these two queries differently from $G$, and the class has no greatest
element. Adding an isolated fifth process gives the same for $d=5$ and the 80
queries with $|Z|\le1$.
\end{example}

\citet{mogensen2025weak} studies weak equivalence classes and conditions on the
tested family under which they have a greatest element. The example shows that
for the family used here, with the target in the conditioning set and
$|Z|\le1$, a greatest element need not exist. Hence we fit weak learning
without maximality constraints and report the restricted SEP, but no SHD. This does not contradict \citet{mogensen2025weak}, whose greatest-element result is for homogeneous families, in which every pair of processes is tested given every conditioning set of a collection. Our family is not homogeneous, since the conditioning set must contain the target $j$.

\begin{figure}[htbp]\centering
\includegraphics[max width=\linewidth]{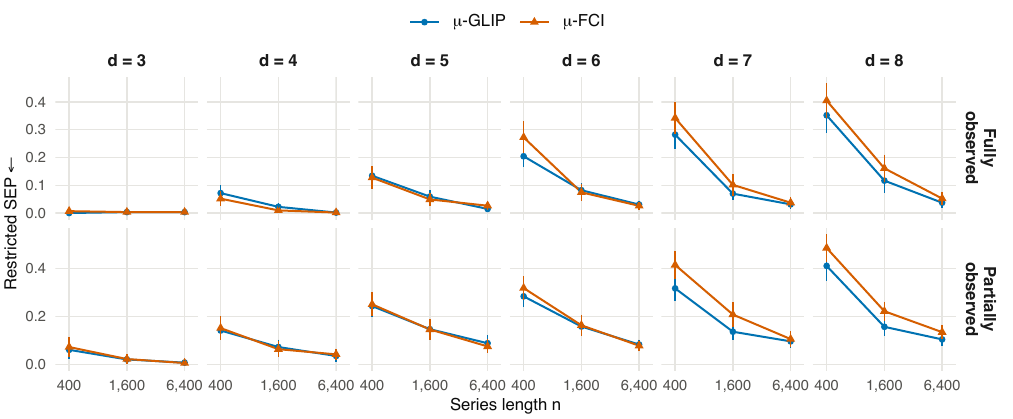}
\caption{Weak learning ($|Z|\le1$, VAR(1), spectral radius 0.95): restricted
SEP of \muGLIP{} and \muFCI{} against the series length, by design (rows) and
dimension (columns); lower is better. Bars: $\pm1.96$ standard errors over 50
graphs.}\label{fig:e2-weak}
\end{figure}

Figure~\ref{fig:e2-weak} shows the restricted SEP. For $d\ge7$, \muGLIP{} is
lower than \muFCI{} in all twelve settings, by up to 0.098 (partially observed,
$d=7$, $n=400$: 0.316 against 0.414), and for $d=6$ at $n=400$ (0.204 against
0.273, fully observed). For $d\le5$ the two are close; over all 36 settings
\muGLIP{} is lower in 22, higher in 11 and equal in 3; all nine differences
larger than two Monte Carlo standard errors favor \muGLIP{} and occur for
$d\ge6$, while the largest difference in favor of \muFCI{} is 0.020 ($d=4$,
fully observed, $n=400$: 0.072 against 0.052). In exact recovery of the restricted separations \muFCI{} is ahead in 20 of the 36 settings (e.g.\ $d=7$, fully observed, $n=6400$, with 0.50 against 0.30 for \muGLIP{}) and \muGLIP{} in 9.

The difference for small $d$ is not a solver effect. Whenever the two graphs fit
the tests differently (1,026 of the 1,800 cases), \muGLIP{}'s fit is better, as
it must be, yet its restricted SEP is lower in only 554 of these cases and
higher in 451; among fits certified optimal for $d=4,5$ it is higher more often
than lower (129 against 83). With few tests per pair of processes, there is
little redundancy to overrule a test error, and at $n=400$ the tests disagree
with the true separations in 8--26\% of the queries for $d=4,5$, so a closer fit
to the tests can also reproduce their errors.

\section{Stability on Air-Quality Data}\label{app:e3}

\subsection{Data and windows}

We use the Tiantan station of the Beijing Multi-Site Air Quality data
\citep{chen2017beijing}, which contain hourly measurements from 1 March 2013 to 28 February
2017 (1,461 days). Unless stated otherwise, we use the four processes PM$_{2.5}$, NO$_2$, temperature and wind speed, chosen at random (the \emph{single subset}); Appendix~\ref{app:e3-subsets} repeats the analysis for 49 further subsets of four processes. For each process we take daily means of the available hourly
values, log-transform the pollutants and leave the meteorological variables
unchanged. Windows cover 12 consecutive months (37 windows, primary) or 24 consecutive months (25 windows, window-length sensitivity) and start on the first day of a month.
Preprocessing is done within each window. Interior gaps of at most three days
are interpolated linearly on the transformed scale, using only observations of
that window, and dates are never dropped. One-year windows have 358--359 usable
rows after lagging, two-year windows 723--724.

\subsection{Tests and methods}

Each query is tested using a linear-regression F-test of whether the seven daily lags of the
source process improve the prediction of the target at time $t$, given an
intercept and the lags 1--7 of the target and of the processes in $Z$. With four
processes and $|Z|\le2$, we use 48 queries per window. \muGLIP{} and \muFCI{} use the same $p$-values. \muGLIP{} is fitted with three specifications: constant weights at $\alpha=0.01$ (primary) and $\alpha=0.001$, and weights $w_q=-\log_2 p_q+0.1$ at $\alpha=0.01$. \muFCI{} uses only the decisions, so it is fitted at $\alpha=0.01$ and $\alpha=0.001$, and its graphs for the log-weight specification are those at $\alpha=0.01$. LPCMCI (Appendix~\ref{app:setup}) is run on
the one-year windows only, with lags 1--7; instead of the shared tests of Granger noncausality of whole processes, it uses its own partial-correlation tests of conditional independence of single lagged variables, $X_{t-\tau}\perp Y_t\mid S$.

\subsection{Stability measures}

For each method, an edge is \emph{stable} if it is present in at most 10\% or at
least 90\% of the windows. Between adjacent windows (one month apart) we report
whether the graph is unchanged, the graph distance (SHD between the two graphs)
and the \emph{SEP change}, the share of the 48 queries whose separation differs
between the two graphs. One should note that windows overlap and that the subsets share processes. Stability combines
estimation variability with genuine change in the dependence structure, and for this data
there is no reference graph.

\subsection{Computation and the sparsest optimum}\label{app:e3-ties}

With constant weights the loss of \muGLIP{} is the number of queries whose test
decision disagrees with the separation model, an integer. Two different
equivalence classes can disagree with the tests on different queries but on
equally many, so the optimum need not be unique; the greatest element is unique
within a class, but not across the optimal classes. Which optimal class the
solver returns then depends on its search path. On the same tests, the graphs computed on a different machine and with a different number of threads
had the same certified loss in every window but differed in 594 of the 3,100
windows of the variable subsets (by 2 to 12 of the 48 queries in the single
subset). Ties are also resolved towards the warm start, the \muFCI{} graph, which the solver returns in all 21 one-year windows of the single subset in which it is optimal. In this
experiment, the sparsest optimal solution is therefore chosen to break ties
among equivalence classes that score equally well. To this end, a penalty $\varepsilon$ for
every edge is added to the objective, with
$\varepsilon=1/(2E)$ and $E=d(d-1)+d(d-1)/2$ the number of possible edges
($\varepsilon=1/36$ for $d=4$). The total penalty is below one, so the optimal
loss is unchanged, and among the optimal classes the one whose greatest element
has the fewest edges is returned. Classes with the same loss and the same
number of edges are not separated further. The sparsest optimum is used for
the constant-weight specifications; with log weights the losses are not integers and ties do not occur in practice, so that specification is fitted without the penalty.

The sparsest optimum has the certified optimal loss in all windows and differs
from the solver's original choice in 800 of the 3,100 windows (2.9 against 3.2
edges on average). It makes \muGLIP{} slightly more stable in one-year windows (SEP change 0.098 against
0.104 without it, lower in 31 and higher in 10 of the 50 subsets; unchanged
adjacent graphs 47\% against 45\%) and leaves two-year windows essentially
unchanged (SEP change 0.117 with and without it). Ties thus explain only a small part
of the difference to \muFCI{}. All \muGLIP{} results for this experiment,
including Figure~\ref{fig:e3-main}, report the sparsest optimum; \muFCI{} and
LPCMCI are unaffected.

Every \muGLIP{} fit (186 for the single subset, 3,100 over the subsets, with
and without the edge penalty) is certified optimal. The fits over the subsets, the fits with the edge penalty and the full-series fits use one thread. LPCMCI finished in 35 of the 37
one-year windows at $\alpha=0.01$ and in all at $\alpha=0.001$ for the single subset, and in 1,809 of 1,850 runs over the subsets; comparisons involving
LPCMCI use the windows where it finished.

\subsection{Single subset}

\begin{figure}[htbp]\centering
\includegraphics[max width=\linewidth]{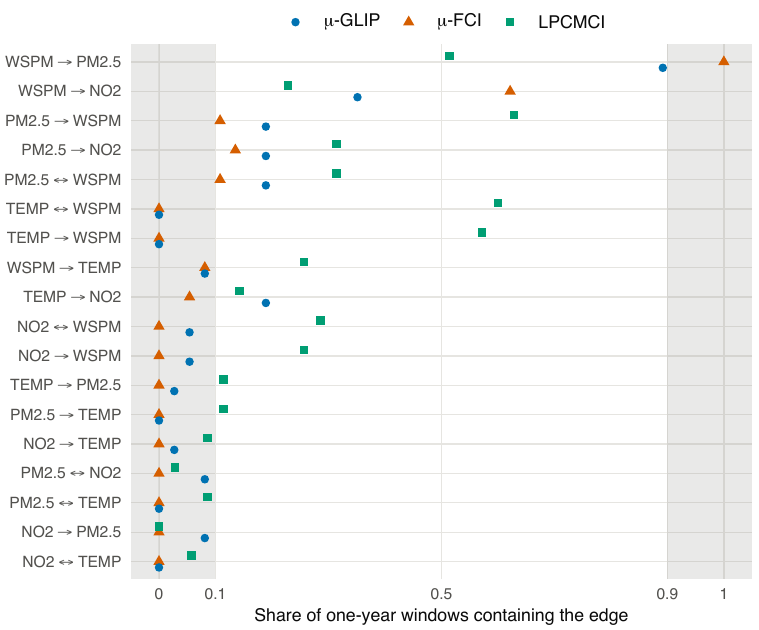}
\caption{Single subset, one-year windows, primary specification: share of
windows containing each possible edge. Grey: stable (at most 10\% or at least
90\% of the windows); white: unstable.}\label{fig:e3-persistence}
\end{figure}

Table~\ref{tab:e3-default} summarizes the analysis for the single subset for
both window lengths and all specifications, and Figure~\ref{fig:e3-persistence} shows
how often each edge is present. The two DMG learners share frequent edges; for example, wind speed $\to$ PM$_{2.5}$ is present in all \muFCI{} and 89\% of \muGLIP{} windows,
wind speed $\to$ NO$_2$ in 62\% and 35\%. \muGLIP{} more often includes edges
from PM$_{2.5}$ to NO$_2$ and to wind speed and from temperature to NO$_2$
(19\% of the windows each), and occasional bidirected edges. LPCMCI often
includes edges into wind speed and temperature that the DMG learners rarely
select, and contains wind speed $\to$ PM$_{2.5}$ in only half of its windows. At
$\alpha=0.001$ the DMG graphs are sparser and more stable; \muGLIP{}'s are now
sparser than \muFCI{}'s (1.1 against 1.5 directed edges) and almost as stable
(69\% against 78\% unchanged pairs). With log weights \muGLIP{} fits denser and
less stable graphs, while \muFCI{}, which does not use weights, is unchanged.
Two-year windows give denser graphs; \muFCI{} remains the more stable method.

\begin{table}[htbp]
\centering\small
\caption{Single subset: mean numbers of directed and bidirected edges per
window, and over adjacent windows the share of unchanged graphs, the mean
graph distance and the mean SEP change; arrows point towards greater
stability. With constant weights, \muGLIP{}
reports the sparsest optimum (Appendix~\ref{app:e3-ties}). LPCMCI is run on one-year windows
only; it does not use weights, so its log-weight row repeats the $\alpha=0.01$
graphs.}
\label{tab:e3-default}
\begin{adjustbox}{max width=\linewidth}
\begin{tabular}{lll rrrrr}\toprule
Windows & Specification & Method & Directed & Bidirected & Unchanged $\uparrow$ & Distance $\downarrow$ & SEP change $\downarrow$\\\midrule
One-year & const., $\alpha=0.01$ & \muGLIP{} & 2.08 & 0.32 & 0.33 & 1.92 & 0.133\\
 & & \muFCI{} & 2.00 & 0.11 & 0.64 & 0.75 & 0.076\\
 & & LPCMCI & 3.23 & 1.37 & 0.18 & 3.48 & 0.221\\
 & const., $\alpha=0.001$ & \muGLIP{} & 1.14 & 0.00 & 0.69 & 0.36 & 0.039\\
 & & \muFCI{} & 1.51 & 0.00 & 0.78 & 0.22 & 0.030\\
 & & LPCMCI & 2.46 & 0.81 & 0.17 & 3.19 & 0.265\\
 & log, $\alpha=0.01$ & \muGLIP{} & 3.86 & 0.54 & 0.25 & 2.83 & 0.192\\
 & & \muFCI{} & 2.00 & 0.11 & 0.64 & 0.75 & 0.076\\
 & & LPCMCI & 3.23 & 1.37 & 0.18 & 3.48 & 0.221\\\midrule
Two-year & const., $\alpha=0.01$ & \muGLIP{} & 3.80 & 0.52 & 0.38 & 1.67 & 0.144\\
 & & \muFCI{} & 3.44 & 0.40 & 0.75 & 0.42 & 0.041\\
 & const., $\alpha=0.001$ & \muGLIP{} & 2.88 & 0.44 & 0.62 & 0.96 & 0.071\\
 & & \muFCI{} & 2.72 & 0.28 & 0.83 & 0.25 & 0.020\\
 & log, $\alpha=0.01$ & \muGLIP{} & 4.88 & 0.72 & 0.29 & 2.88 & 0.141\\
 & & \muFCI{} & 3.44 & 0.40 & 0.75 & 0.42 & 0.041\\
\bottomrule\end{tabular}
\end{adjustbox}
\end{table}

\subsection{Variable subsets}\label{app:e3-subsets}

\begin{figure}[htbp]\centering
\includegraphics[max width=\linewidth]{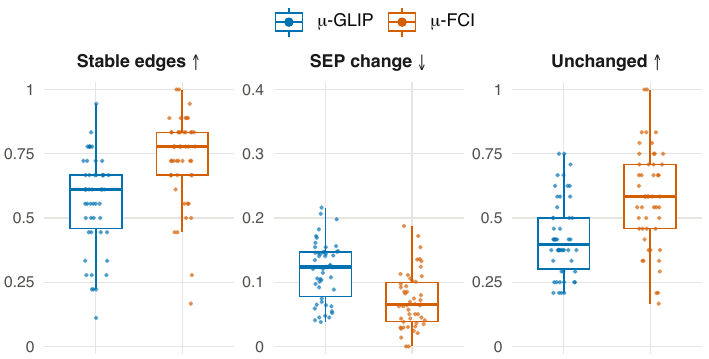}
\caption{Air-quality data, two-year windows: per-subset stability of \muGLIP{}
and \muFCI{} (50 subsets), as in
Figure~\ref{fig:e3-main}.}\label{fig:e3-subsets-twoyear}
\end{figure}

The nine candidate processes are PM$_{2.5}$, PM$_{10}$, NO$_2$, CO and O$_3$
(log-transformed) and temperature, pressure, dew point and wind speed. SO$_2$ is
excluded because an 18-day gap in its record exceeds the interpolation limit;
rain (zero on most days) and the categorical wind direction are excluded as
well. Besides the single subset from above, 49 of the other 125 four-process
subsets are drawn uniformly without replacement; each process occurs in 18 to 28
of the 50 subsets. On the 49 further subsets, all methods are fitted only at $\alpha=0.01$, and \muGLIP{} only with constant weights. Two-year windows
(Figure~\ref{fig:e3-subsets-twoyear}) give the same ordering of \muGLIP{} and
\muFCI{} as one-year windows, with a larger gap (stable edges 0.56 against 0.73 and SEP change 0.117 against 0.072); \muFCI{} has more stable edges in 43 of the
50 subsets (two ties). Stability is mostly stable absence; in one-year windows
about 1\% of the edges, pooled over the 50 subsets (900 possible edges, 18 per subset), are present in at least 90\% of the windows. The spread
over subsets is wide (share of stable edges 0.50--1.00 in one-year and
0.11--0.94 in two-year windows for \muGLIP{}). Subsets whose graphs change a lot under one method tend to change a lot under the other as well, so stability differs more between subsets than between methods. We therefore compare the methods within each subset, as in the counts above. The single subset is typical in its stable-edge share and SEP change, which
lie between the 20th and the 75th percentile of the subsets; its \muGLIP{}
graphs change by more edges than in most subsets (one-year graph distance at
the 94th percentile).

\subsection{Drift relative to the full-series graph}\label{app:e3-drift}

\begin{figure}[htbp]\centering
\includegraphics[max width=\linewidth]{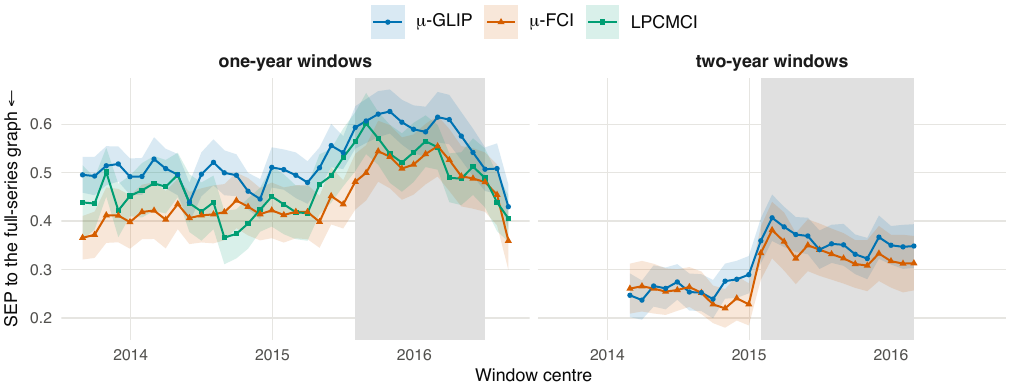}
\caption{Air-quality data: SEP between each window's graph and the same method's graph on
the full series, mean over the 50 subsets ($\pm1.96$ standard errors, a
descriptive band), against the window center. Grey: windows that contain
January 2016.}\label{fig:e3-drift}
\end{figure}

Adjacent windows differ little, but small changes can accumulate. We therefore
also fit each method to the full series of each subset and compare every
window's graph with it (Figure~\ref{fig:e3-drift}). The full-series graphs are
denser (\muGLIP{} 6.6 edges on average against 1.9 in one-year windows), as the
tests have four times more data, so only the course over time is informative. In
one-year windows the disagreement rises for windows that contain the winter
2015/16 (\muGLIP{} from about 0.50 to 0.63) and falls back to 0.43 once that
winter leaves the window; two-year windows cannot come back down, since all
later windows contain it. The windows containing that winter have fewer edges
(\muGLIP{} about 2.2 before, 0.9 during and 2.7 after), mainly because fewer
tests between pressure and the pollutants reject. January 2016 was exceptionally
cold and dry in Beijing (mean temperature $-4.5$\,$^\circ$C against
$-0.2$\,$^\circ$C in January 2014, with a record cold surge;
\citealp{yamaguchi2019cold}) and less polluted (mean PM$_{2.5}$ 72 against
99\,$\mu$g/m$^3$). All three methods show the same pattern, so it reflects the
data rather than a method.

\subsection{Background knowledge}\label{app:bk}

\paragraph{Encoding} Background knowledge enters the integer program as hard
constraints on the edge variables. A forbidden or required directed edge
$i\to j$ fixes $\xdir{i}{j}$ to zero or one, and likewise $\xbidir{i}{j}$ for
bidirected edges. That $i$ is not an ancestor of $j$ is encoded with
reachability variables $r_k\in[0,1]$ for the source $i$, with $r_i=1$,
$r_l\ge r_k+\xdir{k}{l}-1$ for all $k\ne l$, and $r_j=0$; the least solution of
these inequalities is the indicator of the processes reachable from $i$ by a
directed path, so they are feasible if and only if there is no such path from
$i$ to $j$. These reachability variables are separate from the encoding of $\mu$-separation, with one set of $d$ variables for every source $i$ that has a forbidden ancestral relation. That $i$ is an ancestor of $j$ is encoded as a unit flow from $i$ to
$j$ with capacities $\xdir{k}{l}$ on the directed edges, which exists if and
only if there is a directed path from $i$ to $j$. More general knowledge can be
written as linear constraints $\sum_{i\ne j}a_{ij}\xdir{i}{j}+\sum_{i<j}
b_{ij}\xbidir{i}{j}\le c$, for example at most one parent of a process. These
constraints add, per ancestral constraint, a number of variables and rows that grows as $O(d^2)$, and
one row per linear constraint, and leave the encoding of $\mu$-separation
unchanged.

The graphical implications of background knowledge are assumed to hold in the true graph, but need not hold in the greatest element of its class. For example, if $d=2$ and the true graph is $i\leftrightarrow j$, the greatest element also contains $i\to j$ and $j\to i$, so imposing that there is no edge $i\to j$ in the greatest element would rule out confounding between $i$ and $j$. With background knowledge, \muGLIP{} therefore drops the maximality constraints and searches over the graphs that satisfy the graphical implications of the background knowledge. It reports the greatest element of the class of an optimal graph, which has the same separation model and hence the same loss, but need not satisfy the graphical implications of the background knowledge. In the example, it contains $i\to j$.

\paragraph{An illustration on the air-quality data} As an example, we assume
that no pollutant (PM$_{2.5}$, PM$_{10}$, NO$_2$, CO, O$_3$) causes a
meteorological process (temperature, pressure, dew point, wind speed), that is,
all directed edges from a pollutant to a weather process are forbidden. This is
equivalent to no pollutant being an ancestor of a weather process, and it holds
in every marginal graph of a graph that satisfies it, so it applies to each
four-process subset. Edges from weather to pollution and bidirected edges
between them, for example through season or the height of the boundary layer,
remain allowed. The assumption is debatable, since aerosols reduce the solar
radiation reaching the ground, which cools the surface, stabilizes the boundary
layer and lowers the wind speed, and this feedback enhances haze episodes in
Beijing and other cities in northern China
\citep{petaja2016enhanced,ding2016enhanced,li2017aerosol}. The analysis is
therefore only illustrative of how knowledge enters \muGLIP{}, not a claim about
the causal structure of these data. The knowledge applies to 47 of the 50
subsets (three or four forbidden edges each); the other three subsets contain
only pollutants or only weather processes and are unaffected. We refit \muGLIP{}
with the knowledge, reporting the sparsest optimum (Appendix~\ref{app:e3-ties}), on the
same tests, in all windows and on the full series; all fits are certified
optimal.

\begin{table}[htbp]
\centering\small
\caption{Background knowledge on the air-quality data (47 subsets with
knowledge): mean over subsets of the share of stable edges, the SEP change
between adjacent windows and the share of unchanged adjacent graphs, and the
mean SEP between each window's graph and the same method's full-series graph;
arrows point towards greater stability. \muGLIP{} reports the sparsest optimum
in both rows.}
\label{tab:e3-bk}
\begin{adjustbox}{max width=\linewidth}
\begin{tabular}{ll rrrr}\toprule
Windows & Method & Stable edges $\uparrow$ & SEP change $\downarrow$ & Unchanged $\uparrow$ & SEP to full series $\downarrow$\\\midrule
One-year & \muFCI{} & 0.80 & 0.070 & 0.58 & 0.453\\
 & \muGLIP{} & 0.72 & 0.102 & 0.45 & 0.533\\
 & \muGLIP{} with knowledge & 0.71 & 0.095 & 0.50 & 0.527\\\midrule
Two-year & \muFCI{} & 0.72 & 0.074 & 0.57 & 0.293\\
 & \muGLIP{} & 0.55 & 0.119 & 0.42 & 0.312\\
 & \muGLIP{} with knowledge & 0.56 & 0.114 & 0.49 & 0.307\\
\bottomrule\end{tabular}
\end{adjustbox}
\end{table}

\paragraph{Results} The knowledge changes \muGLIP{}'s graph in 1,293 of the
2,914 windows of the 47 subsets (44\%). In 384 of them the loss is the same and
the knowledge selects among tied classes; in the other 909 (31\% of all
windows) it increases the loss, by 2.7 queries on average (0.85 per window over all
2,914 windows) and by at most eight. This happens more often in two-year windows (43\%) than in one-year
windows (23\%); with more data, the tests more often show dependences that no
graph without a directed edge from a pollutant to a weather process explains,
even when confounding is allowed. This is consistent with the feedback described
above, but it may also reflect dependence that the linear tests do not capture,
such as residual seasonality. With the knowledge, \muGLIP{}'s graphs change
somewhat less between adjacent windows (Table~\ref{tab:e3-bk}; SEP change lower
in 35 and higher in 11 of the 47 subsets for one-year windows, mean difference
$-0.007$ with standard error 0.003; two-year windows $-0.005$, standard error
0.005), but \muFCI{} remains the most stable method. The disagreement with the
full-series graph is essentially unchanged (SEP difference $-0.007$ and
$-0.005$, standard errors 0.011 and 0.009). Knowledge that conflicts with the
data thus shows up as an increase in the loss, which can be used to examine the
knowledge itself.

\section{Size of the Encoding}\label{app:size}

\subsection{Counting variables and constraints}\label{app:size-count}
The encoding is indexed by ordered pairs of processes $(i,j)$ and conditioning
sets $C\subseteq V$ with $|C|\le \condlim+1$, where $\condlim$ is the largest size $|Z|$ of
a conditioning set of a test ($C$ contains the target $j$); there are
$n_C=\sum_{\sumidx=0}^{\condlim+1}\binom d\sumidx$ such sets. A \emph{family} is the set of all variables, or of all
constraints, of one kind, with one member for each admissible index. The
encoding contains the following families.
\begin{itemize}
\item $d^2+d(d+1)/2$ binary edge variables (directed and bidirected, including
the fixed self-loops);
\item for each of the $d^2n_C$ triples $(i,j,C)$ a binary connection indicator
$z_{ij}^C$, an integer length variable $l_{ij}^C$, and a continuous variable for
the absolute deviation from the test label (created for every triple by the
implementation, but only those of tested queries enter the objective);
\item auxiliary integer variables that enter the expressions in the
characterization of $\mu$-connection and of maximality, indexed by an
additional intermediate process $k$ or pair of processes $(k,\vmid)$ and restricted
by whether $k$ and $\vmid$ belong to $C$; the two largest families are indexed by
four processes and a conditioning set, $(i,j,k,\vmid,C)$, with one of the four
outside and one inside $C$, and have exactly $d^2\,d(d-1)\sum_{\sumidx=0}^{\condlim}\binom{d-2}\sumidx=d^2|\mathcal Q|$ members each;
\item general constraints of the form $y=\min(x_1,\dots,x_r)$, one per triple
$(i,j,C)$ with $i\notin C$, and, for full learning, one per ordered pair of distinct processes and one per unordered pair of distinct processes for the maximality of the learned graph.
\end{itemize}
Linear constraints link these variables, each involving at most four of them.
Without maximality (weak learning, background knowledge), the auxiliary
variables of the maximality characterization are still created but not
constrained, which is why the variable counts in Table~\ref{tab:size} agree
for full and weak learning at $d=3$.
Table~\ref{tab:size} gives the exact numbers, computed in closed form from the
dimensions of the implementation; we built the models with the implementation for $d\le6$ (full learning) and $d\le8$ (weak learning), and their numbers of variables and constraints agree with the table; larger models were not built.

\subsection{Growth with the number of processes}

\begin{figure}[htbp]\centering
\includegraphics[max width=\linewidth]{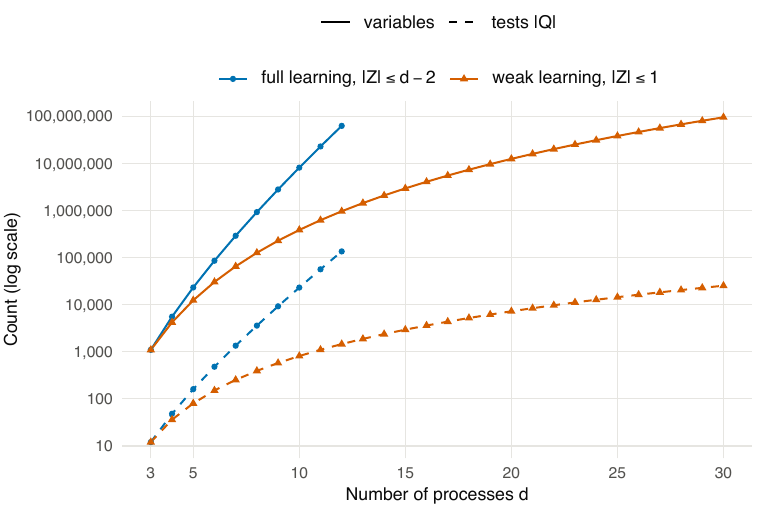}
\caption{Number of variables of \muGLIP{}'s encoding (solid) and number of tests
(dashed) against the number of processes, for full and weak learning (log
scale).}\label{fig:size}
\end{figure}

Each count is the number of admissible indices of a family, and the totals
add these counts over all families (Appendix~\ref{app:size-count}). For a family
indexed by $(i,j,k,\vmid,C)$ with one of the four processes inside and one
outside $C$, the process inside $C$, the process outside and the rest of $C$
range exactly as the target, the source and $Z$ of a query, which gives
$|\mathcal Q|$ choices, and the remaining two processes are free, which gives
$d^2$. The two largest families are of this kind and have exactly
$d^2|\mathcal Q|$ members each, and no family grows faster than $d^2|\mathcal Q|$,
so the numbers of variables and of linear constraints grow as
$\Theta(d^2|\mathcal Q|)$ when $\mathcal Q$ contains all queries with $|Z|\le\condlim$. The limit of the
ratio to $d^2|\mathcal Q|$ depends on four further families, indexed by three
processes and a set $C$ with $|C|\le\condlim+1$. Under full learning they are
smaller than $d^2|\mathcal Q|$ by a factor of order $d$, so the ratio tends to two,
but slowly (3.2 at $d=12$ and 2.3 at $d=40$). With $|Z|\le1$ each of them has
about $d^5/2$ members, the same order as $d^2|\mathcal Q|=d^3(d-1)^2$, so
together they add about $2d^2|\mathcal Q|$ and the ratio tends to four (4.2 at
$d=30$; Table~\ref{tab:size}). The size of the encoding is thus determined by the
represented conditioning sets, and for a smaller, arbitrary collection of tests
it is not smaller than for all tests with the same conditioning sets. Leaving out
tests does not remove variables, because the connection and length variables of
$(i,j,C)$ are defined through those of $(i,k,C)$ and $(k,j,C)$, with the same
$C$, for every intermediate process $k$, so all $d^2$ ordered pairs must be
represented for each $C\in\mathbb C$. A single test with conditioning set $C$
thus costs as much as all tests that share $C$. For full learning,
$|\mathcal Q|=d(d-1)2^{d-2}$ and the encoding grows as $\Theta(d^42^d)$,
exponentially in $d$, at the same rate as the set of tests up to the factor
$d^2$. For weak learning with $|Z|\le1$, $|\mathcal Q|=d(d-1)^2$, and the
encoding grows polynomially, as $\Theta(d^5)$; more generally, for a fixed
conditioning limit $\condlim$ it grows as $\Theta(d^{\condlim+4})$, since $|\mathcal Q|=d(d-1)\sum_{\sumidx=0}^{\condlim}\binom{d-2}\sumidx$ is a polynomial of degree $\condlim+2$ in $d$ (Figure~\ref{fig:size}).

The number of binary edge variables, which determine the graph, grows only as
$\Theta(d^2)$, but the separation indicators are binary as well, so the search
space of a branch-and-bound solver is not reduced to the edges. The counts
describe which models can be written down and held in memory; how long a solver
needs to certify an optimum depends on the instance and is not quantified here.

\begin{table}[htbp]
\centering\small
\caption{Size of \muGLIP{}'s encoding for full learning ($|Z|\le d-2$, with
maximality constraints) and weak learning ($|Z|\le1$): numbers of tests, binary
edge variables, all variables, linear constraints and general $\min$
constraints.}\label{tab:size}
\begin{adjustbox}{max width=\linewidth}
\begin{tabular}{lr rrrrr}\toprule
Learning & $d$ & Tests $|\mathcal Q|$ & Edge binaries & Variables & Linear constraints & Min constraints\\\midrule
Full & 3 & 12 & 15 & 1,095 & 1,212 & 45\\
 & 4 & 48 & 26 & 5,546 & 6,008 & 146\\
 & 5 & 160 & 40 & 23,190 & 24,710 & 430\\
 & 6 & 480 & 57 & 85,701 & 90,192 & 1,197\\
 & 8 & 3,584 & 100 & 924,068 & 956,624 & 8,276\\
 & 10 & 23,040 & 155 & 8,137,655 & 8,342,120 & 51,335\\
 & 12 & 135,168 & 222 & 62,810,862 & 63,990,024 & 295,110\\\midrule
Weak & 3 & 12 & 15 & 1,095 & 1,212 & 36\\
 & 5 & 80 & 40 & 12,365 & 13,135 & 275\\
 & 8 & 392 & 100 & 126,500 & 131,152 & 1,856\\
 & 10 & 810 & 155 & 385,955 & 397,020 & 4,600\\
 & 15 & 2,940 & 345 & 2,947,395 & 3,001,530 & 23,850\\
 & 20 & 7,220 & 610 & 12,485,810 & 12,654,040 & 76,400\\
 & 25 & 14,400 & 950 & 38,252,825 & 38,659,425 & 188,125\\
 & 30 & 25,230 & 1,365 & 95,462,565 & 96,300,060 & 392,400\\
\bottomrule\end{tabular}
\end{adjustbox}
\end{table}

\section{Proofs and Integer-Programming Encoding}\label{app:proofs}

We let $V=[d]$, where $d\geq1$, and let $\mathfrak G_d$ represent the
class of DMGs on $V$ containing both $i\to i$ and $i\leftrightarrow i$
for every $i\in V$ as dictated by \eqref{tag:C4}--\eqref{tag:C5}. Directed cycles are allowed, and between every pair of nodes there is a subset of the edges $\{i\leftarrow j, i \rightarrow j, i\leftrightarrow j \}$. Results explicitly stated for an arbitrary
DMG do not require the presence of all loops. All separation statements are ordered, and $i\perp_\mu j\mid C$ means that there is no $\mu$-connecting walk
\emph{from $i$ to $j$} given $C$.

The length arguments establish Theorem~\ref{thm:lvar}. Section~\ref{app:greatest} proves the edge-addition and greatest-element
characterizations used in Theorem~\ref{thm:IP}.

\subsection{Connecting walks and a finite length bound}

We write a \emph{walk} as
$\omega=(v_0,e_1,v_1,\ldots,e_m,v_m)$ and say that it has \emph{length} $m$, i.e., a walk is an alternating sequence of vertices and edges, in
which $e_r$ joins $v_{r-1}$ and $v_r$.
Vertices and edges may be repeated. For a directed loop, its orientation
along the walk specifies which occurrence receives its head.
An inner occurrence is a collider if its two incident edge marks
are heads, and is a noncollider otherwise. Endpoints are not classified
as colliders or noncolliders. By convention, every vertex is an ancestor of itself, so
$C\subseteq\operatorname{an}_G(C)$.

A nontrivial walk from $i$ to $j$ is $\mu$-connecting given $C$ if
$i\notin C$, every noncollider is outside $C$, every
collider is in $\operatorname{an}_G(C)$, and the final edge has a head
at $j$. It is $\mu_c$-connecting if, in addition, every
collider is in $C$. Thus the condition for an inner occurrence on
a $\mu_c$-connecting walk is that it is a collider exactly when its
vertex belongs to $C$. The definition of $\mu$-connection agrees with
\citet{Mogensen:2020}. They do not define $\mu_c$-connecting walks, but
Lemma~\ref{lem:mu-muc} below is a version of their Proposition~3.3, by
which the colliders of a connecting walk can be taken in $C$.

\paragraph{Composition at repeated vertices}
For $0<r<s<m$ with $v_r=v_s=v$, the $v$-composition at these
occurrences deletes the portion between them and joins
$\omega[0:r]$ to $\omega[s:m]$, where
$\omega[a:b]=(v_a,e_{a+1},v_{a+1},\ldots,e_b,v_b)$ denotes the subwalk between
the occurrences $a$ and $b$. It is \emph{noncolliding} if $e_r$
has a tail at $v_r$ or $e_{s+1}$ has a tail at $v_s$. For example, the walk
\[
 i\to v\to k\leftrightarrow v\to j
\]
has two occurrences of $v$, and the $v$-composition at them gives
$i\to v\to j$. The retained occurrence of $v$ is entered by a head and left by
a tail, so the composition is noncolliding.
Equivalently, the retained occurrence is a noncollider.
Endpoint truncations are treated separately below.

\begin{lem}[Shortening connecting walks]\label{lem:compositions}
Let $\omega$ be a $\mu_c$-connecting walk from $i$ to $j$ given $C$.
An inner $v$-composition is a strictly shorter $\mu_c$-connecting
walk whenever either $v\in C$ or the composition is noncolliding.
Moreover, a suffix beginning at an inner occurrence of $i$ is
$\mu_c$-connecting from $i$ to $j$, and a prefix ending at an inner
occurrence of $j$ entered by a head is $\mu_c$-connecting from $i$ to $j$.
\end{lem}
\begin{proof}
Only the retained occurrence changes its collider status in an inner
composition. If $v\in C$, both original inner occurrences are
colliders, so the retained occurrence has two heads. In a noncolliding
composition, at least one of the original occurrences is a noncollider,
so $v\notin C$. The new occurrence is therefore permitted in both
cases. All other inner occurrences and the endpoint marks are
unchanged, and at least one edge is deleted.

For the suffix, the starting vertex remains $i\notin C$ and the final
head is unchanged. For the prefix, the starting vertex remains outside
$C$ and its final mark is a head by assumption. The retained inner
occurrences keep their original status. Both truncations are nontrivial
and strictly shorter.
\end{proof}

\begin{lem}[Colliders can be moved into the conditioning set]
\label{lem:mu-muc}
In any DMG, a $\mu$-connecting walk from $i$ to $j$ given $C$ exists
if and only if a $\mu_c$-connecting walk does.
\end{lem}
\begin{proof}
The reverse implication follows from $C\subseteq\operatorname{an}_G(C)$.
For the forward implication, take a $\mu$-connecting walk. At any
collider occurrence $v\notin C$, choose a directed path
$v=v_0\to v_1\to\cdots\to v_r=c\in C$ with no earlier vertex in $C$.
Replace this occurrence by the excursion along the path to $c$ and
back to $v$, retaining the original incident edges. The two occurrences
of $v$ at the joins are noncolliders; the turning occurrence of $c$
is a collider; and the other inserted occurrences are noncolliders
outside $C$. Thus the number of collider occurrences outside $C$
decreases by one and no new such occurrence is introduced. Repeating
this operation gives a $\mu_c$-connecting walk with the same
endpoints and final head.
\end{proof}

\begin{lem}[Finite length bound]\label{lem:ntilde}
Set
\[
\tilde d=\begin{cases}d,&d<4,\\2d-3,&d\geq4.\end{cases}
\]
For distinct $i,j$ in an arbitrary DMG on $[d]$, $\mu$-connection
from $i$ to $j$ given $C$ implies the existence of a
$\mu_c$-connecting walk of length at most $\tilde d$.
For $G\in\mathfrak G_d$, the same conclusion holds also when $i=j$.
\end{lem}
\begin{proof}
For $i\ne j$, take a shortest $\mu_c$-connecting walk, which exists
by Lemma~\ref{lem:mu-muc}. The source $i$ occurs only once, since
otherwise a proper suffix is connecting. An inner occurrence of
$j$ cannot be entered by a head, since otherwise a proper prefix is
connecting. Consequently, $j$ occurs at most twice because two inner
occurrences would admit a noncolliding composition, and the final
occurrence accounts for at most one additional occurrence.

Every inner occurrence of a vertex in $C$ must be a collider, and therefore such a vertex occurs at most once as an inner occurrence, because two inner occurrences
would admit a shortening composition.
Assume that a vertex appears as a noncollider, and that it appears at least three times. Each occurrence is a noncollider. If the incoming
mark at the middle occurrence is a tail, concatenate the middle and last occurrences; if its
outgoing mark is a tail, concatenate the first and middle occurrences.
Either operation contradicts minimality, and therefore a vertex that appears as a noncollider may appear at most twice.

Suppose first that the walk has no colliders. No vertex other than
$j$ can occur twice. To see this, two inner occurrences admitting
no shortening composition must have marks head--tail at the first
and tail--head at the second. Starting with the outgoing tail at the
first occurrence, absence of colliders forces every edge up to the
second occurrence to point forward. The second occurrence is then
entered by a head, a contradiction. Thus there are at most $d+1$
vertex occurrences and at most $d$ edges.

Suppose instead that there is a collider. Its vertex $c\in C$ is
distinct from $i$ and $j$: the source is outside $C$, and an inner
collider at $j$ would admit a shorter prefix. By the above, the vertices $i$ and
$c$ each occur once and all remaining vertices occur at most twice.
There are therefore at most $2+2(d-2)=2d-2$ vertex occurrences,
and at most $2d-3$ edges. The two cases give
$\max\{d,2d-3\}=\tilde d$.

Finally, if $i=j$ and $G\in\mathfrak G_d$, connection requires
$i\notin C$, and the prescribed loop $i\to i$ is itself a
$\mu_c$-connecting walk of length one.
\end{proof}

\begin{lem}[Loop normalization for the tested queries]
\label{lem:loop-normalization}
For an arbitrary DMG $G$, let $G^+$ be obtained by adding both loops
at every vertex. For every $(i,j,C)\in\mathbb T_d$, $i\perp_\mu j\mid C$
holds in $G$ if and only if it holds in $G^+$.
\end{lem}
\begin{proof}
Adding edges cannot remove a connecting walk. Conversely, take a
shortest $\mu_c$-connecting walk from $i$ to $j$ given $C$ in $G^+$.
Here $i\notin C$ and $j\in C$, so $i\ne j$. Since $j\in C$, an inner
occurrence of $j$ would be a collider, hence entered by a head. By
Lemma~\ref{lem:compositions}, neither endpoint can occur as an inner vertex.
If the walk traverses a loop, its two consecutive occurrences are
therefore inner. At a vertex in $C$, both are colliders and deleting
the loop retains a collider. At a vertex outside $C$, both are
noncolliders. Deleting the loop could create a collider only if both
external marks were heads; but then both marks of the loop would have
to be tails to make the original occurrences noncolliders. No such
edge exists in a DMG. Thus deleting the loop preserves connection,
contradicting minimality. The shortest walk contains no loops and is
therefore already a walk in $G$. Apply Lemma~\ref{lem:mu-muc}.
\end{proof}

One should note that loop normalization need not preserve the full $\mu$-separation model.
The preceding lemma concerns only $\mathbb T_d$.

\subsection{Length variables and their constraints}

Let $\mathbb C\subseteq2^V$ be a collection of conditioning sets.
For each $C\in\mathbb C$, introduce $l_{ij}^C$ and $z_{ij}^C$ for
\emph{all} ordered pairs $i,j\in V$, including $i=j$ and $i\in C$.
Thus $\mathcal L=\{l_{ij}^C:i,j\in V,C\in\mathbb C\}$.
The domains are
\[
 l_{ij}^C\in\{1,\ldots,\tilde d+1\},\qquad z_{ij}^C\in\{0,1\},
 \qquad \xdir{i}{j}\in\{0,1\},\qquad \xbidir{i}{j}\in\{0,1\}.
\]
There is one bidirected variable per unordered pair, and
$\xbidir{i}{j}=\xbidir{j}{i}$ denotes this same variable.
For $G\in\mathfrak G_d$, define
\[
\delta_G(i,j\mid C)=
\begin{cases}
\min\{|\omega|:\omega\text{ is $\mu_c$-connecting from $i$ to $j$
 given $C$ in $G$}\},&\text{if one exists},\\
\tilde d+1,&\text{otherwise}.
\end{cases}
\]
Lemma~\ref{lem:ntilde} bounds every finite connecting-walk distance by
$\tilde d$. In particular, $\delta_G(i,j\mid C)=\tilde d+1$ when
$i\in C$. In Theorem~\ref{thm:lvar}, which concerns the length variables alone, without the indicators $\mathbf z$, we
explicitly impose this same convention on $l_{ij}^C$ for $i\in C$.
In the full integer program it follows from (C1)--(C3).

\subsubsection{Consistency constraints}

All unspecified vertices below range over $V$, and $C$ ranges over
$\mathbb C$.
\begin{align}
 \zvar{i}{j}{C}&=0 &&(i\in C),\tag{C1}\label{tag:C1}\\
 \zvar{i}{j}{C}&\leq\tilde d+1-\lvar{i}{j}{C},
   \tag{C2}\label{tag:C2}\\
 \tilde d+1-\lvar{i}{j}{C}&\leq\tilde d\zvar{i}{j}{C},
   \tag{C3}\label{tag:C3}\\
 \xdir{i}{i}&=1,\tag{C4}\label{tag:C4}\\
 \xbidir{i}{i}&=1.\tag{C5}\label{tag:C5}
\end{align}

\begin{lem}[Consistency of the connection indicators]
\label{lem:indicator-consistency}
Under the stated variable domains and (C2)--(C3),
$z_{ij}^C=0$ if and only if $l_{ij}^C=\tilde d+1$.
Consequently, (C1)--(C3) force $l_{ij}^C=\tilde d+1$ whenever $i\in C$.
\end{lem}
\begin{proof}
If $z_{ij}^C=0$, (C3) and the upper bound on $l_{ij}^C$ force
$l_{ij}^C=\tilde d+1$. Conversely, this length value and (C2) force
$z_{ij}^C\leq0$, hence $z_{ij}^C=0$. The last claim follows from (C1).
\end{proof}

\subsubsection{Length constraints}

The following right-hand sides define the auxiliary expressions
$\mvar{ij1}{C},\ldots,\mvar{ijk6}{C}$. This means that $\mvar{ij1}{C},\ldots,\mvar{ijk6}{C}$ are not free variables.
\begin{align}
\lvar{i}{j}{C}
 &\leq1+\tilde d(1-\xdir{i}{j})=:\mvar{ij1}{C}
 &&(i\notin C),\tag{L1}\label{tag:L1}\\
\lvar{i}{j}{C}
 &\leq1+\lvar{i}{k}{C}+(\tilde d-1)(1-\xdir{k}{j})
   =:\mvar{ijk2}{C}
 &&(k\notin C),\tag{L2}\label{tag:L2}\\
\lvar{i}{j}{C}
 &\leq1+\lvar{i}{\vmid}{C}+\lvar{k}{j}{C}
       +(\tilde d-2)(1-\xdir{k}{\vmid})=:\mvar{ijk\vmid3}{C}
 &&\left({k\notin C,g \in C}\right),\tag{L3}\label{tag:L3}\\
\lvar{i}{j}{C}
 &\leq1+\lvar{k}{j}{C}+(\tilde d-1)(1-\xdir{k}{i})
   =:\mvar{ijk4}{C}
 &&(i,k\notin C),\tag{L4}\label{tag:L4}\\
\lvar{i}{j}{C}
 &\leq1+\tilde d(1-\xbidir{i}{j})=:\mvar{ij5}{C}
 &&(i\notin C),\tag{L5}\label{tag:L5}\\
\lvar{i}{j}{C}
 &\leq1+\lvar{i}{k}{C}+(\tilde d-1)(1-\xbidir{j}{k})
   =:\mvar{ijk6}{C}
 &&(k\in C).\tag{L6}\label{tag:L6}
\end{align}
For fixed $i,j,C$ with $i\notin C$, let $\mathcal M_{ij}^C$ contain
all the right-hand sides in (L1)--(L6), with $k,\vmid$ ranging only over
their displayed admissible values. The recursion is
\begin{equation}
 \lvar{i}{j}{C}=\min\mathcal M_{ij}^C
 \qquad(i\notin C).\tag{\lentag}\label{tag:M1}
\end{equation}

For a source $i\notin C$, (\lentag) implies each of
(L1)--(L6), since a minimum is at most each of its arguments. (\lentag) is not
imposed for a source $i\in C$, whose length is fixed to $\tilde d+1$. The index
restrictions of (L2), (L3) and (L6) do not exclude such a source, but these
inequalities then hold automatically, because their right-hand sides contain a
length with the same source $i\in C$, which equals $\tilde d+1$, so they are at
least $\tilde d+2$.

\paragraph{Big-$M$ constants}
Each expression in (L1)--(L6) contains exactly one edge variable $x$,
the edge that it adds to a walk or uses to join two walks ($\xdir{i}{j}$ in
(L1), $\xdir{k}{j}$ in (L2), $\xdir{k}{\vmid}$ in (L3), $\xdir{k}{i}$ in (L4),
$\xbidir{i}{j}$ in (L5) and $\xbidir{j}{k}$ in (L6)). If this edge is present,
the term with $1-x$ vanishes. If the length variables in the expression take values that are strictly less than $\tilde{d}+1$, then the value of the expression is the length of the walk
that the edge creates when concatenated with the walks that correspond to the length variables. If the edge is absent, the
coefficient of $1-x$ makes the expression at least $\tilde d+1$, the value that
stands for no connection. Since every length is at least one, (L1) and (L5) are
then at least $1+\tilde d$, (L2), (L4) and (L6) at least $1+1+(\tilde d-1)$,
and (L3) at least $1+1+1+(\tilde d-2)$. Hence an expression whose edge is absent
can never attain a value at most $\tilde d$ in the minimum (\lentag), that is,
it never certifies a connecting walk through an absent edge. If, say, $i\to j$ is absent, (L1) equals
$\tilde d+1$, but $l_{ij}^C$ can still be at most $\tilde d$ through another
expression whose edge is present, which corresponds to a connecting walk from
$i$ to $j$ that does not use the edge $i\to j$.

\subsubsection{Linear realization of minimum equalities}

For a finite nonempty collection of affine expressions
$\{a_t:t\in T\}$, the equality $y=\min_{t\in T}a_t$ is represented by
\begin{equation}\label{eq:minimum-linearization}
\begin{aligned}
 y&\leq a_t &&(t\in T),\\
 y&\geq a_t-K(1-h_t) &&(t\in T),\\
 \sum_{t\in T}h_t&=1,\qquad h_t\in\{0,1\} &&(t\in T).
\end{aligned}
\end{equation}
Here $K$ bounds $a_t-y$ above on the variable domains. A selected
expression equals $y$, while all expressions are at least $y$;
conversely, select an expression attaining the minimum. For (\lentag),
all candidate expressions lie between $1$ and $3\tilde d+1$, so
$K=3\tilde d$ is valid. This gives an explicit linear mixed-integer
formulation of the recursion.

\subsection{Correctness of the length encoding}

\begin{lem}[Decomposition of connecting walks]\label{lem:walk-decomposition}
Fix $C\subseteq V$ in an arbitrary DMG. Every $\mu_c$-connecting walk
is obtained by one of the following six constructions, where each
$\omega_{ab}$ denotes a nontrivial $\mu_c$-connecting walk from $a$
to $b$ given $C$ (a \emph{premise walk}):
\begin{enumerate}
\item The edge $i\to j$, where $i\notin C$.
\item $\omega_{ik}$ followed by $k\to j$, where $k\notin C$.
\item $\omega_{i\vmid}$ followed by $\vmid\leftarrow k$ and then
      $\omega_{kj}$, where $\vmid\in C$ and $k\notin C$.
\item $i\leftarrow k$ followed by $\omega_{kj}$,
      where $i,k\notin C$.
\item The edge $i\leftrightarrow j$, where $i\notin C$.
\item $\omega_{ik}$ followed by $k\leftrightarrow j$,
      where $k\in C$.
\end{enumerate}
Each displayed construction is $\mu_c$-connecting. In constructions
2, 3, 4, and 6, every premise walk is strictly shorter than the
resulting walk. The resulting length is one plus the sum of the
premise lengths.
\end{lem}
\begin{proof}
Constructions 1 and 5 have the required final head and no inner
vertices. In construction 2 the join at $k$ is a noncollider outside
$C$. In construction 3 the join at $\vmid$ has two heads and belongs to
$C$, while the join at $k$ has a tail and lies outside $C$. In
construction 4 the join at $k$ has a tail and lies outside $C$.
In construction 6 the join at $k$ has two heads and belongs to $C$.
All remaining inner occurrences keep their status, and each
construction has a final head. The length assertions follow directly.
These arguments concern occurrences, so they also cover repeated
vertex labels and loops.

To prove exhaustiveness, let $\omega$ have length $m$. If $m=1$,
its final head gives construction 1 or 5. Suppose $m>1$, and let
$k$ be its penultimate occurrence. If $k$ is a collider, the final
edge has heads at both $k$ and $j$, hence is bidirected. Its prefix
ending at $k$ is $\mu_c$-connecting and $k\in C$, giving construction 6.

Otherwise $k\notin C$. If the prefix ending at $k$ is entered by a
head, it is $\mu_c$-connecting and the final edge must be $k\to j$,
giving construction 2. If that prefix ends in a tail, its last edge
points backward. Trace the prefix backward from $k$: at each
noncollider, a head on the edge toward $k$ forces a tail on the
preceding edge. Thus all edges back to the last collider, or to the
source if no collider occurs, point backward.

If no collider occurs in the prefix, its first edge is $i\leftarrow u$.
The occurrence $u$ is a noncollider outside $C$, and the suffix from
$u$ to $j$ is $\mu_c$-connecting. This is construction 4.
If a collider occurs, let $\vmid$ be the last such occurrence and let
$u$ immediately follow it. Then $\vmid\leftarrow u$, $\vmid\in C$, and
$u\notin C$. The prefix from $i$ to $\vmid$ and suffix from $u$ to $j$
are both $\mu_c$-connecting. This is construction 3 with $k=u$.
\end{proof}

\begin{lem}[Lengths bound walk lengths]\label{lem:length-soundness}
Suppose the length variables satisfy (L1)--(L6) for $G_{\mathbf x}$.
If a $\mu_c$-connecting walk from $i$ to $j$ given $C\in\mathbb C$
has length $m$, then $l_{ij}^C\leq m$.
\end{lem}
\begin{proof}
We use strong induction on $m$, simultaneously for all ordered endpoints.
For $m=1$, construction 1 or 5 of
Lemma~\ref{lem:walk-decomposition} and (L1) or (L5) give the claim.
For $m>1$, apply the decomposition lemma. In construction
$r\in\{2,3,4,6\}$, the edge is present and the index restrictions
of (L$r$) hold. By induction, each premise length variable is at
most the length of its premise walk. Consequently (L$r$) bounds
$l_{ij}^C$ by one plus the sum of those lengths, which is $m$.
\end{proof}

\begin{lem}[Walks attain the lengths]
\label{lem:length-completeness}
Suppose the length variables satisfy (\lentag). For $C\in\mathbb C$ and
$i\notin C$, if $l_{ij}^C=m\leq\tilde d$, then there is a
$\mu_c$-connecting walk from $i$ to $j$ given $C$ of length $m$.
\end{lem}
\begin{proof}
We use strong induction on $m$, simultaneously for all ordered endpoints.
Choose a right-hand side attaining the minimum in (\lentag). Its edge
must be present, since an absent-edge expression is at least
$\tilde d+1$. For $m=1$, only (L1) or (L5) can attain the minimum, since the other expressions contain one or two positive premise lengths.
The corresponding edge is the required walk.

For $m>1$, a present-edge expression from (L1) or (L5) equals one
and cannot attain $m$. The selected expression is therefore from
(L2), (L3), (L4), or (L6). It equals one plus one or two positive
premise lengths, each strictly smaller than $m$. Their source vertices
are outside $C$ by the index restrictions, so induction provides
premise walks of exactly those lengths. The corresponding construction
in Lemma~\ref{lem:walk-decomposition} gives a $\mu_c$-connecting
walk of length exactly $m$.
\end{proof}

\begin{proposition}[Exact characterization of the length variables]
\label{prop:length-characterization}
Fix $G_{\mathbf x}\in\mathfrak G_d$ and impose
$l_{ij}^C=\tilde d+1$ for $i\in C$.
Then the unique length vector satisfying (\lentag) is
\[
 l_{ij}^C=\delta_{G_{\mathbf x}}(i,j\mid C)
 \qquad(i,j\in V,\ C\in\mathbb C).
\]
With (C1)--(C3), it also satisfies
\[
 z_{ij}^C=\mathbf1\{i\not\perp_\mu j\mid C\ [G_{\mathbf x}]\}.
\]
\end{proposition}
\begin{proof}
We first identify any solution. A value of at most $\tilde d$ gives
an actual walk of that length by Lemma~\ref{lem:length-completeness}.
Lemma~\ref{lem:length-soundness} bounds it
above by the length of every connecting walk, hence it is the
shortest length. If a connecting walk exists, the bound in
Lemma~\ref{lem:ntilde} and Lemma~\ref{lem:length-soundness} exclude the
value $\tilde d+1$.
If none exists, Lemma~\ref{lem:length-completeness} excludes every
value below $\tilde d+1$.
The source-in-$C$ coordinates are fixed by convention.

It remains to prove existence of a solution, rather than just uniqueness.
Assign the true distances. Every candidate expression in (\lentag) is
at least the assigned distance. Indeed, an absent edge gives a value
at least $\tilde d+1$. A premise length equal to $\tilde d+1$ gives a value greater than
$\tilde d+1$ when the edge is present. Otherwise the edge and shortest
premise walks give a connecting walk whose length is the candidate
expression, by Lemma~\ref{lem:walk-decomposition}.

If there is no connection, (L1) and (L5) each have right-hand side
$\tilde d+1$, so the minimum equals $\tilde d+1$. If there is a
connection, we can decompose a shortest walk. For a one-edge walk, (L1) or
(L5) gives equality. Otherwise, we can use shortest premise walks in its
construction; the corresponding candidate is no larger than the
original walk length. Since every candidate was already shown to
be at least the true distance, equality follows. Thus the true
distances satisfy (\lentag).

The indicator statement follows from Lemmas~\ref{lem:indicator-consistency}
and~\ref{lem:mu-muc}.
\end{proof}

\subsection{Independence constraints and greatest elements}\label{app:greatest}

For any DMG $G$, let $Z_G(i,j\mid C)$ indicate $\mu$-connection
from $i$ to $j$ given $C$. Write $\mathcal I_{\mathbb C}(G)$ for
the set of separated triples with conditioning sets in
$\mathbb C$,
\[
 \mathcal I_{\mathbb C}(G)=\{(i,j,C):i,j\in V,\ C\in\mathbb C,\
 i\perp_\mu j\mid C\ [G]\},
\]
which, unlike $\mathbb T_d$, includes triples with $j\notin C$ or $i=j$. For $\mathbb C=2^V$ it contains the separation model
$\mathcal I(G)$ of Section~\ref{sec:background}. Equality of the singleton
models is equivalent to equality of all set-valued separation statements, and
$\mu$-Markov equivalence means equality of $\mathcal I_{2^V}(G)$.

The following affine expressions define the $\eta$- and $\nu$-quantities.
All free vertices range over $V$ and $C$ ranges over $\mathbb C$.
\begin{align}
\xdir{i}{j}&\leq\zvar{i}{j}{C}=: \wvar{ij1}{C}
 &&(i\notin C),\tag{I1}\label{tag:I1}\\
\xdir{i}{j}&\leq1-\zvar{k}{i}{C}+\zvar{k}{j}{C}=: \wvar{ijk2}{C}
 &&(i\notin C),\tag{I2}\label{tag:I2}\\
\xdir{i}{j}&\leq2-\zvar{k}{j}{C}-\zvar{i}{\vmid}{C}+\zvar{k}{\vmid}{C}
 =:\wvar{ijk\vmid3}{C}
 &&(i\notin C,j\in C),\tag{I3}\label{tag:I3}\\
\xdir{i}{j}&\leq1-\zvar{i}{k}{C}+\zvar{j}{k}{C}=: \wvar{ijk4}{C}
 &&(i,j\notin C),\tag{I4}\label{tag:I4}\\
\xbidir{i}{j}&\leq\zvar{i}{j}{C}=: \vvar{ij1}{C}
 &&(i\notin C),\tag{I5}\label{tag:I5}\\
\xbidir{i}{j}&\leq\zvar{j}{i}{C}=: \vvar{ij2}{C}
 &&(j\notin C),\tag{I6}\label{tag:I6}\\
\xbidir{i}{j}&\leq1-\zvar{k}{j}{C}+\zvar{k}{i}{C}=: \vvar{ijk3}{C}
 &&(j\in C),\tag{I7}\label{tag:I7}\\
\xbidir{i}{j}&\leq1-\zvar{k}{i}{C}+\zvar{k}{j}{C}=: \vvar{ijk4}{C}
 &&(i\in C).\tag{I8}\label{tag:I8}
\end{align}

\begin{lem}[Validity and Boolean closure]\label{lem:implied-independence}
 (a) \emph{Validity}. For any DMG $G$, its edge indicators and $z_{ij}^C=Z_G(i,j\mid C)$
satisfy (I1)--(I8). (b) \emph{Boolean closure}. Fix a DMG $H$ and binary values
$z_{ij}^C$ satisfying (C1) and (I1)--(I8) with the edge indicators
of $H$. Every $\mu$-connection in $H$ with $C\in\mathbb C$
has $z_{ij}^C=1$.
\end{lem}

\begin{proof}
For validity, a constraint with an absent edge is automatic because
its right-hand side is nonnegative. For a present directed edge,
(I1) follows from the edge itself. For (I2), append $i\to j$ to a
connecting walk from $k$ to $i$; its join is a noncollider outside $C$.
For (I3), join walks from $k$ to $j$ and from $i$ to $\vmid$ using
$j\leftarrow i$. The join at $j\in C$ is a collider and the join
at $i\notin C$ is a noncollider. For (I4), prepend $j\leftarrow i$
to a walk from $i$ to $k$, with $i,j\notin C$.

For a present bidirected edge, (I5) and (I6) follow by traversing it
in the indicated direction. For (I7), append $j\leftrightarrow i$
to a walk from $k$ to $j$, making a collider at $j\in C$.
For (I8), append $i\leftrightarrow j$ to a walk from $k$ to $i$,
making a collider at $i\in C$. In each case where a premise connection
is absent the inequality is automatic. When present, choose its
$\mu_c$-connecting representative using Lemma~\ref{lem:mu-muc};
the displayed construction is $\mu_c$-connecting.

For Boolean closure, we use strong induction on the length of a
$\mu_c$-connecting walk in $H$. The base constructions 1 and 5
force $z_{ij}^C=1$ by (I1) and (I5). For construction 2, induction
gives $z_{ik}^C=1$ and (I2) for $k\to j$ forces $z_{ij}^C=1$.
For construction 3, induction gives $z_{i\vmid}^C=z_{kj}^C=1$ and
(I3) for $k\to\vmid$ forces $z_{ij}^C=1$. For construction 4,
induction gives $z_{kj}^C=1$ and (I4) for $k\to i$ forces
$z_{ij}^C=1$. For construction 6, induction gives $z_{ik}^C=1$
and (I8) for $k\leftrightarrow j$, with $k\in C$, forces
$z_{ij}^C=1$. Lemma~\ref{lem:mu-muc} extends the conclusion to
all $\mu$-connections.
\end{proof}

\begin{lem}[Exact edge-addition criterion]\label{lem:edge-addition}
Let $e$ be a missing directed or bidirected edge of a DMG $G$.
Evaluate the right-hand sides of (I1)--(I8) at $z=Z_G$.
It holds that
\[
 \mathcal I_{\mathbb C}(G+e)=\mathcal I_{\mathbb C}(G)
\]
if and only if every inequality associated with $e$ is satisfied
when its edge indicator is set to one. For a directed edge these
are (I1)--(I4), and for a bidirected edge they are (I5)--(I8).
\end{lem}
\begin{proof}
If the models agree, $Z_{G+e}=Z_G$ on the represented triples, and
validity in Lemma~\ref{lem:implied-independence}(a) gives necessity.
Conversely, $Z_G$ satisfies the inequalities for every existing
edge by validity, and for $e$ by assumption. It therefore satisfies
all the inequalities with the edge indicators of $G+e$.
Boolean closure (Lemma~\ref{lem:implied-independence}(b)) shows that every connection in $G+e$ was already
present in $G$. The opposite inclusion follows because adding an
edge cannot remove a connecting walk.
\end{proof}

\paragraph{Maximality equalities}
For the remainder of this section take $\mathbb C=2^V$.
The set $C=V$ may be omitted in an implementation as all its connection
indicators are zero and its inequalities add no restrictions.
For fixed, distinct $i,j$, let $\mathcal W_{ij}$ be the collection
of all admissible right-hand sides in (I1)--(I4), and let
$\mathcal V_{ij}$ be the collection from (I5)--(I8).
Only $C,k,\vmid$ vary in $\mathcal W_{ij}$, and only $C,k$ vary in
$\mathcal V_{ij}$, and the endpoints $i,j$ remain fixed.
The maximality constraints are
\begin{align}
 \xdir{i}{j}&=\min\mathcal W_{ij} &&(i\ne j),
 \tag{J1}\label{tag:J1}\\
 \xbidir{i}{j}&=\min\mathcal V_{ij} &&(i<j).
 \tag{J2}\label{tag:J2}
\end{align}
Both minima are binary as all entries are nonnegative integers, and
(I1) or (I5) with $C=\emptyset$ supplies a value of at most one.
The expressions are at most three, so
\eqref{eq:minimum-linearization} with $K=3$ also linearizes (J1)--(J2).

\begin{proposition}[Greatest-element characterization]
\label{prop:maximality-sufficient}
Let $G\in\mathfrak G_d$ and set $z=Z_G$ for every conditioning set.
Construct $N$ by retaining the prescribed loops and including each
off-diagonal directed or bidirected edge precisely when its
corresponding minimum in (J1) or (J2) equals one. The graph $N$ is
$\mu$-Markov equivalent to $G$ and is a supergraph of every DMG that is
$\mu$-Markov equivalent to $G$. In particular, the following are
equivalent:
\begin{enumerate}
\item The edge indicators of $G$, together with $Z_G$, satisfy (J1)--(J2).
\item $G$ is the greatest element of its $\mu$-Markov equivalence class.
\item No missing edge can be added to $G$ without changing its full
      $\mu$-separation model.
\end{enumerate}
The same characterization applies to a feasible length encoding by
Proposition~\ref{prop:length-characterization}.
\end{proposition}
\begin{proof}
Validity (Lemma~\ref{lem:implied-independence}(a)) implies that every edge of $G$ is included in $N$.
Every edge of $N$ satisfies its inequalities when evaluated at $Z_G$,
by construction; the prescribed loops do so because they are already
in $G$. Boolean closure (Lemma~\ref{lem:implied-independence}(b)) therefore shows that all connections in $N$
are already connections in $G$. Since $G\subseteq N$, the models
are equal.

Now let $H$ be any DMG with $\mathcal I_{2^V}(H)=\mathcal I_{2^V}(G)$.
Every off-diagonal edge of $H$ satisfies its inequalities at
$Z_H=Z_G$, so it belongs to $N$. Every loop of $H$ also belongs
to $N$, which has both loops at every vertex. Hence $H\subseteq N$,
proving that $N$ is the greatest element, including when equivalence
is taken over DMGs not required to have the prescribed loops.

The equalities (J1)--(J2) say exactly that $G=N$, proving the
equivalence of 1 and 2. A greatest element cannot have a missing
edge whose addition preserves its model, so 2 implies 3. If $G\ne N$,
choose $e\in E(N)\setminus E(G)$. Since
$G\subseteq G+e\subseteq N$ and $G,N$ have the same connection
model, $G+e$ has that same model. Thus 3 implies 2.
\end{proof}

Proposition~\ref{prop:maximality-sufficient} recovers the greatest
element of \citet[Theorem~5.9]{Mogensen:2020} and characterizes it by the
inequalities (J1)--(J2) of the encoding.

\subsection{Proof of Theorem~\ref{thm:lvar}}\label{app:proof-lvar}

\begin{proof}
Proposition~\ref{prop:length-characterization} proves both that any
solution has the stated values and that the true distances satisfy
the recursion \eqref{tag:M1}. Lemmas~\ref{lem:mu-muc} and~\ref{lem:ntilde} show that the value $\tilde d+1$, which
stands for the absence of a $\mu_c$-connecting walk, occurs exactly when
$i\perp_\mu j\mid C$. The indicator statement follows
from Lemma~\ref{lem:indicator-consistency}. Constraints \eqref{tag:C4}--\eqref{tag:C5} fix
the loops, so that $G_{\mathbf x}\in\mathfrak G_d$ as assumed.
\end{proof}

\subsection{Proof of Theorem~\ref{thm:IP}}\label{app:proof-ip}

\begin{proof}
By Theorem~\ref{thm:lvar}, every feasible IP solution satisfies
$1-z_{ij}^C=s_{G_{\mathbf x}}(i,j,C)$ on the tested queries.
Its deviation constraints therefore give
\[
 \sum_{q\in\mathcal Q}w_q\Delta_q\geq F(G_{\mathbf x}).
\]
Conversely, for every $G\in\mathfrak G_d$, assign its edge
indicators, its true distances, its connection indicators, and
$\Delta_q=|s_G(q)-b_q|$. Theorem~\ref{thm:lvar} gives feasibility of
the distance and consistency constraints. For each minimum equality, set the selector $h_t$ of one expression that attains the minimum to one and the other selectors to zero; this extends the assignment to the linearized formulation \eqref{eq:minimum-linearization}. This feasible IP solution has objective
exactly $F(G)$.

This proves equality of optimal values. Since
the graph class is finite and every graph has a feasible extension,
an optimum exists. At an IP optimum every deviation variable equals
its absolute disagreement, because its weight is positive and it
appears in no other constraint. It follows that every optimal IP
solution yields an optimal graph, and the canonical extension of
every optimal graph is an optimal IP solution.

The augmented program adds (J1)--(J2) to \eqref{eq:IP}. Being a restriction of \eqref{eq:IP}, its optimal value is at least that of \eqref{eq:IP}. Conversely, let $G$ be an optimal graph and $N$ the greatest element of its equivalence class. $N$ contains the prescribed loops because it contains $G$, and it has the same tested separation indicators, so $F(N)=F(G)$. By Proposition~\ref{prop:maximality-sufficient}, the canonical extension of $N$ satisfies (J1)--(J2) and their linearizations, so it is feasible for the augmented program and attains the optimal value of \eqref{eq:IP}. Hence both optimal values are equal. By the same proposition, every feasible solution of the augmented program encodes the greatest element of its class, so its optimal solutions encode exactly the greatest elements of the optimal classes.
\end{proof}

\subsection{Robustness and consistency}\label{app:robust}

Let $\mathcal Q\subseteq\mathbb T_d$ have weights $w_q>0$ and decisions
$b_q$, let $\Gstar$ be the greatest element of the true equivalence class, and
let
\[
E=\sum_{q\in\mathcal Q}w_q\,|s_{\Gstar}(q)-b_q|=F(\Gstar),\qquad
D=\min_{G}\sum_{q\in\mathcal Q}w_q\,|s_{\Gstar}(q)-s_G(q)|,
\]
where the minimum is over all $G\in\mathfrak G_d$ with $s_G\neq s_{\Gstar}$ on
$\mathcal Q$. Such a $G$ exists whenever $\mathcal Q$ is nonempty, since the graph with only the loops and the complete graph differ on every query of $\mathbb T_d$, so at least one of them differs from $\Gstar$ on $\mathcal Q$.

\begin{proposition}[Robustness]\label{prop:robust}
If $E<D/2$, every optimal graph $G$ of \eqref{eq:graph-opt} has $s_G=s_{\Gstar}$
on $\mathcal Q$. If moreover $\mathcal Q=\mathbb T_d$, every optimal solution of
\eqref{eq:IP} with the maximality constraints (J1)--(J2) encodes $\Gstar$.
\end{proposition}

\begin{proof}
Let $G\in\mathfrak G_d$ with $s_G\neq s_{\Gstar}$ on $\mathcal Q$. Summing the
weighted triangle inequalities
$|s_{\Gstar}(q)-s_G(q)|\le|s_{\Gstar}(q)-b_q|+|b_q-s_G(q)|$ over
$q\in\mathcal Q$ gives $D\le E+F(G)$, so $F(G)\ge D-E>E=F(\Gstar)$, and $G$ is
not optimal. If $\mathcal Q=\mathbb T_d$, every optimal graph therefore has the
separation model of $\Gstar$ and is Markov equivalent to it
(Section~\ref{sec:background}). By Theorem~\ref{thm:IP}, the optimal solutions
of the augmented program encode greatest elements of optimal classes, and the
only optimal class has the greatest element $\Gstar$.
\end{proof}

\begin{corollary}[Consistency]\label{cor:consistency}
Let $\mathcal Q=\mathbb T_d$ with fixed weights, and let $b^{(n)}_q$ be the
decision of a test of $q$ from a series of length $n$. If
$P\bigl(b^{(n)}_q\neq s_{\Gstar}(q)\bigr)\to0$ as $n\to\infty$ for every
$q\in\mathbb T_d$, that is, if the probabilities of a type~I error under
separation and of a type~II error under connection both tend to zero, then the
probability that every optimal solution of \eqref{eq:IP} with (J1)--(J2)
encodes $\Gstar$ tends to one.
\end{corollary}

\begin{proof}
The probability that some decision is wrong is at most
$\sum_{q\in\mathbb T_d}P\bigl(b^{(n)}_q\neq s_{\Gstar}(q)\bigr)$, a finite sum
that tends to zero. If all decisions are correct, then $E=0<D/2$, since
$D\ge\min_q w_q>0$, and Proposition~\ref{prop:robust} applies.
\end{proof}

The condition of the corollary concerns the separation model of the true graph,
that is, Granger noncausality given the full past, under the Markov and
faithfulness assumptions of Section~\ref{sec:background}. A test at a fixed level
$\alpha$ errs under separation with probability about $\alpha$, so the level
must tend to zero, slowly enough that the power still tends to one. A test that
uses a fixed number of lags is consistent for this target when that number of
lags suffices, as for a fully observed VAR($p$) tested with at least $p$ lags.
With latent processes, the observed process is in general not a VAR of finite
order, and such a test targets Granger noncausality given a finite history,
which can differ from the full-past statement; the lag order then has to grow
with $n$. Appendix~\ref{app:e2} quantifies this difference in our simulations.

\paragraph{The size of $D$ in the robustness experiment} With constant weights,
$D$ is the smallest number of queries on which the separation model of another
graph differs from that of $\Gstar$. For $d=3,4$ we computed it exactly by
enumerating all $2^9$ and $2^{18}$ DMGs with loops, which have 85 and 7,669
separation models on the 12 and 48 queries of $\mathbb T_d$. For the 200 true
graphs of Section~\ref{sec:e1} with $d\le4$, $D$ is 1 for 93, 2 for 78 and
between 3 and 5 for 29. The bound therefore covers only corrupted sets of tests
with one flip on graphs with $D\ge3$ or two flips on graphs with $D\ge5$. These are 59 of the 2,737
corrupted fits with $d\le4$, and in all of them \muGLIP{} recovers the
separation model exactly.
\muGLIP{} also recovers it in 1,226 of the remaining 2,678 fits (46\%). Its
robustness in Section~\ref{sec:e1} thus goes well beyond the worst case, since
it depends on which decisions are wrong, not only on how many. The opposite extreme
are corrupted sets of tests that equal the separation model of another graph
(Appendix~\ref{app:e1}), in which no method can recover $\Gstar$.

\section{The Cut Encoding}\label{app:cut}

The integer program \eqref{eq:IP} ties $\mu$-connection to the edge variables
through the lengths of shortest connecting walks. \citet{kook2026reachability}
give a second formulation of GLIP for $d$-, $m$- and $c$-separation, the \emph{cut
encoding}, in which connection is reachability in a graph of states and
dependences are enforced by cut inequalities that are generated when needed.
The construction carries over to $\mu$-separation in DMGs. This
appendix states the cut encoding for DMGs and shows that it solves the same
graph optimization problem \eqref{eq:graph-opt}. For solving by branch and
cut, the separation of the cut inequalities, and the strength of the linear
relaxation we refer to \citet{kook2026reachability}, whose reachability, cut
and subset consistency inequalities we use unchanged.

\paragraph{State graph} Whether a $\mu_c$-connecting walk may pass a node
depends only on the mark with which it arrives, the mark with which it leaves
and whether the node is in $C$. We follow walks in a graph of states that
records the arrival mark. To distinguish the two types of graphs, \emph{edges} belong to
a DMG and \emph{arcs} to a state graph.

\begin{definition}[State graph for $\mu$-connection]\label{def:states}
For $i\in V$ and $C\subseteq V$ with $i\notin C$, the state graph
$\mathcal H_{i,C}$ has the states $\stS$ (the start at $i$) and $(v,\hd)$,
$(v,\tl)$ for $v\in V$, meaning that a walk arrived at $v$ with an arrowhead or
with a tail at $v$. Each arc carries one possible edge $e(a)$ of a DMG on $V$,
loops included. For every $u\in V$, three arcs leave $\stS$, namely $\stS\to(u,\hd)$ via $i\to u$, a second arc $\stS\to(u,\hd)$ via $i\leftrightarrow u$, and $\stS\to(u,\tl)$ via $u\to i$. For every state
$(v,m)$ and every $u\in V$,
\begin{align*}
  (v,m)&\to(u,\hd)\ \text{via}\ v\to u, && \text{if } v\notin C,\\
  (v,m)&\to(u,\tl)\ \text{via}\ u\to v, && \text{if } \mathrm{ok}(v,m),\\
  (v,m)&\to(u,\hd)\ \text{via}\ v\leftrightarrow u, && \text{if } \mathrm{ok}(v,m),
\end{align*}
where $\mathrm{ok}(v,m)$ holds if $m=\hd$ and $v\in C$, or if $m=\tl$ and
$v\notin C$. For a DMG $G$, $\mathcal H_{i,C}[G]$ is the subgraph of
$\mathcal H_{i,C}$ with the same states and only the arcs whose edge is in $G$.
\end{definition}

Leaving $v$ along an edge with a tail at $v$ makes $v$ a noncollider, which
requires $v\notin C$. Leaving along an edge with an arrowhead at $v$ makes $v$
a collider if the walk arrived with an arrowhead, which requires $v\in C$, and
a noncollider if it arrived with a tail, which requires $v\notin C$. The state
graph does not depend on $G$. It has $2d+1$ states and $O(d^2)$ arcs, and each
arc carries exactly one edge, while one edge can enable several arcs. Since
every $G\in\mathfrak G_d$ contains all loops, the arcs via loops are always
present in $\mathcal H_{i,C}[G]$.

\begin{lem}[Reachability]\label{lem:reach}
Let $G\in\mathfrak G_d$ and $(i,j,C)\in\mathbb T_d$. Then there is a $\mu$-connecting walk from $i$ to $j$ given $C$ in $G$ if and only if $(j,\hd)$ is reachable
from $\stS$ in $\mathcal H_{i,C}[G]$.
\end{lem}
\begin{proof}
By Lemma~\ref{lem:mu-muc} it suffices to consider $\mu_c$-connecting walks. A
walk $(v_0,e_1,v_1,\dots,e_L,v_L)$ in $G$ from $i=v_0$ to $j=v_L$ corresponds to
the sequence of
states $\stS,(v_1,m_1),\dots,(v_L,m_L)$, where $m_l$ is the mark of $e_l$ at
$v_l$. The first step is an arc of $\mathcal H_{i,C}[G]$ for every edge at $i$,
since the endpoint $i$ is neither a collider nor a noncollider and $i\notin C$
holds for queries in $\mathbb T_d$. For $l\geq2$, the step from
$(v_{l-1},m_{l-1})$ via $e_l$ is an arc of $\mathcal H_{i,C}[G]$ if and only
if the occurrence $v_{l-1}$ is a collider in $C$ or a noncollider outside $C$,
by the case distinction after Definition~\ref{def:states}. The last edge has an
arrowhead at $j$ if and only if the final state is $(j,\hd)$. Hence the walk is
$\mu_c$-connecting if and only if its state sequence is a walk from $\stS$ to $(j,\hd)$ in $\mathcal H_{i,C}[G]$, and every such walk represents a walk in $G$. A state is reachable along a walk if and only if it is reachable along a path.
\end{proof}

Every arc is enabled by the presence of one edge, and no arc requires the
absence of an edge. Hence adding edges to $G$ only adds arcs to
$\mathcal H_{i,C}[G]$, which is the statement of Section~\ref{sec:background}
that adding an edge never removes a connecting walk. The cut inequalities below
use this monotonicity.

\paragraph{Integer program} Group the queries into blocks $\beta=(i,C)$. All
queries of a block share the state graph $\mathcal H_\beta=\mathcal H_{i,C}$
and differ only in the target state $(j,\hd)$. Let
$\mathcal Q_1=\{q\in\mathcal Q:b_q=1\}$ be the queries whose test does not
reject Granger noncausality (separated decisions) and
$\mathcal Q_0=\mathcal Q\setminus\mathcal Q_1$ those whose test rejects
(dependent decisions). The off-diagonal edge variables $\xdir{i}{j}$ and
$\xbidir{i}{j}$ are binary as in Section~\ref{sec:encoding}, and the variables
of the loops are fixed to one. A separated decision is violated if the target
is reachable, so for it the deviation $\Delta_q$ only needs to be forced up by
reachability. A dependent decision is violated if the target is not reachable,
so for it the deviation only needs to be forced up by the absence of a
connection.

For every block with a query in $\mathcal Q_1$, introduce variables
$u^\beta_\sigma\in[0,1]$ for the states $\sigma$ of $\mathcal H_\beta$ and the
closure inequalities
\begin{equation}\label{eq:closure}
\begin{aligned}
  u^\beta_\tau&\ge x_{e(a)} && \text{for arcs } a=\stS\to\tau,\\
  u^\beta_\tau&\ge u^\beta_\sigma+x_{e(a)}-1 && \text{for arcs } a=\sigma\to\tau,\ \sigma\neq\stS,
\end{aligned}
\end{equation}
where $x_{e(a)}$ is the edge variable of the edge of arc $a$. For
$q=(i,j,C)\in\mathcal Q_1$ in block $\beta$, the deviation satisfies
$\Delta_q\ge u^\beta_{(j,\hd)}$. For $q\in\mathcal Q_0$, introduce
$y_q\in[0,1]$ with $\Delta_q\ge1-y_q$ and the cut inequalities
\begin{equation}\label{eq:cut}
  y_q\le\sum_{f\in E(\delta^+(S))}x_f
\end{equation}
for every set $S$ of states of $\mathcal H_\beta$ with $\stS\in S$ and
$(j,\hd)\notin S$, where $E(\delta^+(S))$ is the set of edges of the arcs
leaving $S$, each edge counted once. The cut encoding is
\begin{equation}\label{eq:CUT}
\text{(CUT)}\qquad
  \min_{\mathbf x,\mathbf u,\mathbf y,\boldsymbol\Delta}\ \sum_{q\in\mathcal Q}w_q \Delta_q
  \quad\text{subject to \eqref{eq:closure}, \eqref{eq:cut} and the bounds on
  } \Delta_q \text{ above}.
\end{equation}
It has no length variables, no big-$M$ constants and no general $\min$
constraints.

\begin{thm}[Exactness of the cut encoding]\label{thm:cut}
Suppose $\mathcal Q\subseteq\mathbb T_d$ and $w_q>0$. For every edge encoding
$\mathbf x$ of a graph $G_{\mathbf x}\in\mathfrak G_d$, the minimum of
\eqref{eq:CUT} over $(\mathbf u,\mathbf y,\boldsymbol\Delta)$ equals $F(G_{\mathbf x})$.
Hence \eqref{eq:CUT} and \eqref{eq:graph-opt} have the same optimal value,
every optimal solution of \eqref{eq:CUT} encodes an optimal graph, and every
optimal graph in $\mathfrak G_d$ extends to an optimal solution of
\eqref{eq:CUT}.
\end{thm}
\begin{proof}
Fix $\mathbf x$ and write $G=G_{\mathbf x}$. Let $\rho^\beta_\sigma=1$ if
$\sigma$ is reachable from $\stS$ in $\mathcal H_\beta[G]$ and
$\rho^\beta_\sigma=0$ otherwise. Applying \eqref{eq:closure} to each arc, in order, of a path of
$\mathcal H_\beta[G]$ from $\stS$ to $\sigma$ gives $u^\beta_\sigma\ge1$, so
every feasible $\mathbf u$ satisfies $\mathbf u\ge\rho$. Conversely, $\rho$
satisfies \eqref{eq:closure}; indeed, if $\tau$ is not reachable, every arc into
$\tau$ starts at an unreachable state or carries an absent edge, so every
right-hand side is at most zero. For $q=(i,j,C)\in\mathcal Q_1$, the smallest
feasible deviation is therefore $\rho^\beta_{(j,\hd)}$, which by
Lemma~\ref{lem:reach} equals $1-s_G(q)=|s_G(q)-b_q|$.

For $q\in\mathcal Q_0$, suppose first that $(j,\hd)$ is reachable. Every set
$S$ in \eqref{eq:cut} contains $\stS$ but not $(j,\hd)$, so it is left by an
arc of a path from $\stS$ to $(j,\hd)$ in $\mathcal H_\beta[G]$, whose edge is
in $G$. Every right-hand side of \eqref{eq:cut} is thus at least one, $y_q=1$
is feasible and the smallest deviation is $0=|s_G(q)-b_q|$. If $(j,\hd)$ is
not reachable, let $S$ be the set of reachable states. Every arc leaving $S$
carries an absent edge, so \eqref{eq:cut} gives $y_q\le0$ and the smallest
deviation is $1=|s_G(q)-b_q|$. Both bounds are attained simultaneously for all
queries, so the minimum over $(\mathbf u,\mathbf y,\boldsymbol\Delta)$ is
$\sum_q w_q|s_G(q)-b_q|=F(G)$. The remaining statements follow by minimizing
over $\mathbf x$.
\end{proof}

Unlike Theorem~\ref{thm:IP}, Theorem~\ref{thm:cut} needs no set $\mathbb C$ of
represented conditioning sets, since the variables are introduced only for the
blocks of tested queries. The conditioning sets enter only through the state graphs, one for each source $i$ and conditioning set $C$ of a tested query, whereas \eqref{eq:IP} represents all $d^2$ ordered pairs for every $C\in\mathbb C$, because the length of $(i,j,C)$ is defined through those of $(i,k,C)$ and $(k,j,C)$.

\paragraph{Greatest element and background knowledge} The program
\eqref{eq:CUT} has no maximality constraints and returns some graph of an
optimal equivalence class. The loss depends on $G$ only through its
separations, so the greatest element of that class is optimal as well. Under
full learning we compute it from the solution by
Proposition~\ref{prop:maximality-sufficient}, with the connection indicators
$Z_G$ obtained by one breadth-first search in $\mathcal H_{i,C}[G]$ for every
$i$ and $C$ (Lemma~\ref{lem:reach}). Under weak learning we report the graph
found, as for \eqref{eq:IP} without (J1)--(J2). Background knowledge enters as
in Section~\ref{sec:encoding} and Appendix~\ref{app:bk}. Edge constraints are bounds on the edge variables, so the search is restricted to graphs that satisfy these constraints. Afterwards, we compute the greatest element of the class of an optimal graph, which need not satisfy the constraints (Appendix~\ref{app:bk}).

\paragraph{Valid inequalities} Two families of inequalities tighten the
linear relaxation without changing the optimal value
\citep{kook2026reachability}. Every feasible $\mathbf u$ dominates
reachability and every feasible $y_q$ is dominated by reachability (proof of
Theorem~\ref{thm:cut}), so the \emph{joint cut}
$y_q\le u^\beta_{(j,\hd)}$ is valid for $q\in\mathcal Q_0$ whenever its block
has closure variables. Claiming a dependence then raises, through
\eqref{eq:closure}, the reachability of every state reachable from
$(j,\hd)$, including the targets of separated decisions, so a dependence pays
for the separations it destroys. More generally, the term $x_f$ of an arc in
\eqref{eq:cut} may be replaced by the closure variable of the head of the arc
(lifted cuts). This is valid because a dependence $y_q=1$ requires a path from $\stS$ to $(j,\hd)$; its first arc that leaves $S$ is present and its head is reachable, so for that arc both $x_f$ and the closure variable of its head are one. As for the joint cut, a dependence then also raises the reachability of the states it passes through.

The \emph{subset consistency cuts} use that the separations among three
processes cannot be arbitrary. For a set $S$ of three nodes, let $\mathbb T_S$
be the twelve queries $(i,j,C)\in\mathbb T_d$ with $i,j\in S$ and
$C\subseteq S$, and let $\mathcal Q_S=\mathcal Q\cap\mathbb T_S$. Let $\mathbb M_3$ be the set of restrictions to $\mathbb T_S$ of the separation models of the DMGs on the three nodes of $S$ with all loops, each a vector in $\{0,1\}^{\mathbb T_S}$, and write $M_q$ for the entry of $M\in\mathbb M_3$ at the query $q$.

\begin{lem}[Local models]\label{lem:local}
For every $G\in\mathfrak G_d$ and every set $S$ of three nodes, the vector
$(s_G(q))_{q\in\mathbb T_S}$ is one of the $85$ vectors in $\mathbb M_3$.
\end{lem}
\begin{proof}
The latent projection of $G$ onto $S$ is a DMG on $S$ with the same
$\mu$-separations among the nodes of $S$
\citep{mogensen2018causal,Mogensen:2020}. By
Lemma~\ref{lem:loop-normalization}, adding the missing loops does not change
its separations in $\mathbb T_S$. Enumerating the $2^9=512$ DMGs on three
nodes with all loops gives $85$ distinct vectors.
\end{proof}

At every feasible point, $\Delta_q$ is at least the mismatch $|s_{G_{\mathbf
x}}(q)-b_q|$ (proof of Theorem~\ref{thm:cut}). Hence for every set $S$ of three
nodes and all $\theta_q\ge0$, $q\in\mathcal Q_S$,
\begin{equation}\label{eq:subset}
  \sum_{q\in\mathcal Q_S}\theta_q \Delta_q\ \ge\
  \min_{M\in\mathbb M_3}\sum_{q\in\mathcal Q_S}\theta_q\,|M_q-b_q|
\end{equation}
is valid. With $\theta_q=w_q$ it states that the decisions among three
processes contribute at least their smallest loss over all DMGs on three
nodes. These inequalities exclude combinations of decisions that no graph
satisfies.

\paragraph{Solving} We solve \eqref{eq:CUT} by branch and cut as in \citet{kook2026reachability}. The initial program contains the closure
inequalities, the joint cuts, one cut \eqref{eq:cut} per dependent decision
with $S$ the states reachable from $\stS$ through loops alone, and
\eqref{eq:subset} with $\theta_q=w_q$ for all $\binom d3$ sets of three
nodes. At every integer solution, each $q\in\mathcal Q_0$ with $y_q>0$ is
checked by a breadth-first search in $\mathcal H_\beta[G_{\mathbf x}]$; if
$(j,\hd)$ is not reachable, \eqref{eq:cut} with $S$ the reachable set is
added. This check is exact, so no dependence is accepted that the graph does
not have. At the root node, minimum cuts between $\stS$ and $(j,\hd)$ with arc
capacities $x_{e(a)}$ (or the lifted capacities) and the most violated
coefficients $\theta$ in \eqref{eq:subset}, found by a small linear program per
set of three nodes, add further inequalities. As for \eqref{eq:IP}, the solver
is warm-started from the \muFCI{} graph, every incumbent is a graph and the gap
to the lower bound certifies optimality. Projected onto the edge variables,
the closure inequalities are the walk inequalities of $\mathcal H_\beta$ and
the cut inequalities the projection of a unit flow from $\stS$ to $(j,\hd)$
with arc capacities $x_{e(a)}$, so both remain informative for fractional
edges. \citet{kook2026reachability} compare the resulting bounds with those of
the min-length encoding.

\paragraph{Size} The cut encoding has the $d(d-1)+\binom d2$ off-diagonal
edge variables, at most two further variables per query, the closure
variables and $O(d^2)$ closure inequalities per block with a separated
decision, and $\binom d3$ subset inequalities; the cut inequalities are
generated when needed. Under full learning there are fewer than $d\,2^{d-1}$ blocks, so
the number of constraints of the initial program grows as $O(d^3 2^d)$, against $\Theta(d^2|\mathcal Q|)=\Theta(d^4 2^d)$ for the variables and constraints of
\eqref{eq:IP} (Section~\ref{sec:size} and Appendix~\ref{app:size}).

 Whenever both encodings certified a solution, the
optimal losses were equal.
On all 2{,}100 fits with $d=5$ of the robustness experiment
(Section~\ref{sec:e1}), the cut encoding certified an optimal solution within
60\,s on one thread (Gurobi 13.0 through its Python interface), including the 288 fits that \eqref{eq:IP} left
uncertified at 300\,s. In 122 of these, the incumbent of \eqref{eq:IP} was
not optimal. All results in the main text use \eqref{eq:IP}.

\paragraph{Weak learning} The cut encoding also certifies far more fits
under weak learning. On the 300 fits per dimension of
Appendix~\ref{app:e2-weak}, it certifies 300, 269, 60 and 10 for $d=5,\dots,8$
within 60\,s on one thread, against 236, 34, 13 and 5 for \eqref{eq:IP} within
300\,s, and the losses agree whenever both certify. In a pilot with $d=9,10,12$,
using the same design with five graphs per setting (30 fits per dimension),
the cut encoding improved on the loss of the \muFCI{} start in 27, 26 and 17
of the 30 fits within 60\,s (mean loss 73.6 against 108.8, 117.4 against 178.6
and 371.7 against 430.5) but certified only one fit. Its restricted SEP (the SEP on the queries with $|Z|\le1$) was lower than \muFCI{}'s for $d=10$ (0.125 against 0.259) and $d=12$ (0.292
against 0.397) and slightly higher for $d=9$ (0.233 against 0.220).

\section{Deciding \texorpdfstring{$\mu$}{mu}-separation}\label{app:deciding}

We follow the approach in \cite{Mogensen:2020}. We use it to compute the oracle decisions of Section~\ref{sec:e1} and the SEP in all experiments. Let $G=(V,E)$ be a DMG on
$V=[d]$, let $B\subseteq V$ be nonempty, and let
$o:B\to\{d+1,\ldots,d+|B|\}$ be a bijection. The \emph{$B$-history graph}
$G(B)$ is the DMG on $[d+|B|]$ whose restriction to $V$ is $G$ and which, for
$i\in V$ and $j\in B$, has $i\leftrightarrow o(j)$ if and only if
$i\leftrightarrow j$ in $G$, and $i\to o(j)$ if and only if $i\to j$ in $G$.

Two nodes of a DMG $H$ are \emph{collider-connected} if there is a walk between
them on which every inner node is a collider. The \emph{augmented graph}
$H^a$ of a DMG $H$ is the undirected graph without loops on the nodes of $H$ in
which two distinct nodes are adjacent if and only if they are collider-connected
in $H$.

\citet{Mogensen:2020} proved that there is no $\mu$-connecting walk from any
node in $A$ to any node in $B$ given $C$, written $A\perp_\mu B\mid C$, if and
only if $A\setminus C$ and $o(B)$ are separated by $C$ in the undirected graph
$(G(B)_{\operatorname{an}_{G(B)}(A\cup o(B)\cup C)})^a$ (Proposition D.4 in
their supplementary material).

\section{Example: Autocorrelation and Persistence}\label{app:ar-example}

\begin{example}[Sample correlation of two independent AR(1) processes]
We give an example showing that conventional correlation tests
need not have the correct level when applied to time series data
\citep{bartlett1935timecorrelation}.
In particular, the asymptotic variance of the test statistic
depends on the temporal dependence in the processes and may
increase as the spectral radius approaches one.
Since marginal correlation is a special case of partial
correlation (with an empty conditioning set), this example
also illustrates why conventional partial correlation tests
need not have the correct level for time series data.

Consider two independent stationary AR(1) processes,
\[
X_t = \varphi_X X_{t-1}+\varepsilon_t,
\qquad
Y_t = \varphi_Y Y_{t-1}+\xi_t,
\]
where $|\varphi_X|,|\varphi_Y|<1$, and $(\varepsilon_t)$ and $(\xi_t)$
are mutually independent sequences of i.i.d.\ centered
Gaussian random variables with positive variance. Let $\hat\rho_n$ denote the sample Pearson correlation
between $X_t$ and $Y_t$, for $t=1,\ldots,n$.

The bivariate process $W_t=(X_t,Y_t)^\top$ is a stationary
VAR(1) with coefficient matrix
\[
\Phi=
\begin{pmatrix}
\varphi_X & 0\\
0 & \varphi_Y
\end{pmatrix}.
\]
Since it admits an MA($\infty$) representation, the
asymptotic theory in Theorem 11.2.2 of
\citet{brockwellDavis2006} implies that
\[
\sqrt{n}\,\hat\rho_n
\xrightarrow{d}
N\left(
0,\sum_{i=-\infty}^{\infty}
\rho_{XX}(i)\rho_{YY}(i)
\right),
\]
where $\rho_{XX}$ and $\rho_{YY}$ denote the
autocorrelation functions of the two processes.

For a stationary VAR(1) process
$W_t=\Phi W_{t-1}+(\varepsilon_t,\xi_t)^\top$, the autocovariance
matrices satisfy
\[
\Gamma(i)=\Phi^i\Gamma(0),\qquad i\geq 0.
\]
In our example, this gives
\[
\gamma_{XX}(i)=\varphi_X^{|i|}\sigma_X^2,
\qquad
\gamma_{YY}(i)=\varphi_Y^{|i|}\sigma_Y^2,
\qquad i\in\mathbb Z,
\]
where $\sigma_X^2=\operatorname{Var}(X_t)$ and
$\sigma_Y^2=\operatorname{Var}(Y_t)$.
Consequently,
\[
\rho_{XX}(i)=\varphi_X^{|i|},
\qquad
\rho_{YY}(i)=\varphi_Y^{|i|}.
\]
Therefore,
\begin{align*}
\sum_{i=-\infty}^{\infty}
\rho_{XX}(i)\rho_{YY}(i)
&=\sum_{i=-\infty}^{\infty}(\varphi_X\varphi_Y)^{|i|}\\
&=1+2\sum_{i=1}^{\infty}(\varphi_X\varphi_Y)^i\\
&=1+\frac{2\varphi_X\varphi_Y}{1-\varphi_X\varphi_Y}\\
&=\frac{1+\varphi_X\varphi_Y}{1-\varphi_X\varphi_Y}.
\end{align*}
Thus,
\[
\sqrt{n}\,\hat\rho_n
\xrightarrow{d}
N\left(0,\frac{1+\varphi_X\varphi_Y}{1-\varphi_X\varphi_Y}\right).
\]

We see that the asymptotic variance of the sample
correlation depends on the autoregressive coefficients
of both processes. In particular, it is an increasing
function of $\varphi_X\varphi_Y$. The spectral radius of the bivariate
VAR(1) process is $\max(|\varphi_X|,|\varphi_Y|)$. If $\varphi_X=\varphi_Y=r>0$,
the asymptotic variance becomes
\[
\frac{1+r^2}{1-r^2},
\]
which diverges as the spectral radius $r$ approaches one.
\end{example}

\end{document}